\documentclass[letterpaper,twocolumn,10pt]{article}
\usepackage{usenix2019_v3}
\usepackage{titling}
\date{}

\usepackage{amsmath}
\usepackage{amsthm}
\usepackage{amsfonts}
\usepackage{enumitem}
\usepackage{verbatim}
\usepackage{setspace}
\usepackage{booktabs}
\usepackage{multirow}
\usepackage{csquotes}
\usepackage{graphicx}
\usepackage{algorithm}
\usepackage[noend]{algpseudocode}
\usepackage{cprotect}
\usepackage{listings}
\usepackage{caption}
\let\paperdefaulttt\ttdefault
\usepackage{inconsolata}
\let\ttdefault\paperdefaulttt
\usepackage{xcolor}
\usepackage[normalem]{ulem}
\usepackage{float}
\usepackage{adjustbox}
\usepackage{colortbl}
\usepackage{tikz}
\usepackage{xspace}
\usetikzlibrary{decorations.pathreplacing,arrows.meta,positioning}
\usepackage[most]{tcolorbox}

\graphicspath{{figures/}}

  \newcommand{\knobTitleSize}{\fontsize{13.6}{16.5}\selectfont}
  \pretitle{\begin{center}\knobTitleSize\bfseries}
  \preauthor{\begin{center}\normalsize\lineskip .4em\begin{tabular}[t]{c}}
  \newcommand{\knobTitleDrop}{-1.05cm}
  \newcommand{\knobTitleToAuthor}{-0.85em}
  \newcommand{\knobAuthorToBody}{-1.0em}
  \posttitle{\par\end{center}\vskip\knobTitleToAuthor}
  \postauthor{\end{tabular}\par\end{center}\vskip\knobAuthorToBody}
  \predate{}\postdate{}

  \newlength{\knobSecBefore}       
  \newlength{\knobSecAfter}        
  \newlength{\knobSubsecBefore}    
  \newlength{\knobSubsecAfter}     
  \newlength{\knobSubsubsecBefore} 
  \newlength{\knobSubsubsecAfter}  
  \makeatletter
  \renewcommand\section{\@startsection{section}{1}{\z@}%
    {-\knobSecBefore}{\knobSecAfter}{\reset@font\large\bfseries}}
  \renewcommand\subsection{\@startsection{subsection}{2}{\z@}%
    {-\knobSubsecBefore}{\knobSubsecAfter}{\normalfont\large\bfseries}}
  \renewcommand\subsubsection{\@startsection{subsubsection}{3}{\z@}%
    {-\knobSubsubsecBefore}{\knobSubsubsecAfter}{\normalfont\normalsize\bfseries}}
  \makeatother

\newlength{\knobFigCaptionSkip} 
\newlength{\knobEqSkip}           
\newlength{\knobEqShortSkipAbove} 
\newlength{\knobEqShortSkipBelow} 
\makeatletter
\g@addto@macro\normalsize{%
  \setlength{\abovedisplayskip}{\knobEqSkip}%
  \setlength{\belowdisplayskip}{\knobEqSkip}%
  \setlength{\abovedisplayshortskip}{\knobEqShortSkipAbove}%
  \setlength{\belowdisplayshortskip}{\knobEqShortSkipBelow}}
\makeatother

\newlength{\knobTabCaptionSkip} 
\AtBeginDocument{%
  \let\knobCaptionOrig\caption
  \renewcommand{\caption}{\ifhmode\unskip\par\fi\knobCaptionOrig}}

\setlist[itemize]{topsep=1.5pt, itemsep=1.5pt, parsep=0pt, partopsep=0pt, leftmargin=*}
\setlist[enumerate]{topsep=1.5pt, itemsep=1.5pt, parsep=0pt, partopsep=0pt, leftmargin=*}
\definecolor{nodeyellow}{HTML}{F2C572}
\definecolor{dkgreen}{rgb}{0,0.6,0}
\definecolor{gray}{rgb}{0.5,0.5,0.5}
\definecolor{mauve}{rgb}{0.58,0,0.82}
\definecolor{pfgreen}{HTML}{91E701}
\definecolor{framegray}{HTML}{9A9A9A}
\definecolor{codetext}{HTML}{000000}
\definecolor{codekeyword}{HTML}{0000FF}
\definecolor{codefunction}{HTML}{795E26}
\definecolor{codetype}{HTML}{267F99}
\definecolor{codestring}{HTML}{A31515}
\definecolor{codecomment}{HTML}{008000}
\definecolor{P3blue}{HTML}{0F41A6}
\definecolor{P3orange}{HTML}{E75A02}
\definecolor{P3green}{HTML}{63A623}
\definecolor{P3yellow}{HTML}{F6C664}

\definecolor{explbg}{HTML}{D4F0DC}
\definecolor{explbd}{HTML}{7BC490}
\definecolor{guardbg}{HTML}{FEF4B8}
\definecolor{guardbd}{HTML}{DFC456}
\definecolor{unwitbg}{HTML}{FDD9BA}
\definecolor{unwitbd}{HTML}{E89E68}
\definecolor{zerobg}{HTML}{EAECF0}
\definecolor{zerobd}{HTML}{BFC4CC}
\definecolor{expltx}{HTML}{116A2B}
\definecolor{guardtx}{HTML}{8A6500}
\definecolor{unwittx}{HTML}{C44500}

  \definecolor{linkbase}{rgb}{0,0,0.5}
  \colorlet{linknavy}{linkbase!75!white}
  \hypersetup{linkcolor=linknavy, citecolor=linknavy, urlcolor=linknavy}

\newcommand{\Sys}{\texorpdfstring{\textsc{Horos}}{Horos}\xspace}
\newcommand{\modelname}{RelAM\xspace}

\newcommand{\sref}[1]{\S\ref{#1}}

\DeclareRobustCommand{\smalltt}[1]{\ifmmode\texttt{#1}\else{\small\texttt{#1}}\fi}
\colorlet{figmarkcond}{P3green!50!black}
\colorlet{figmarkwit}{red!75!black}
\colorlet{figmarkcondfill}{P3green!30}
\colorlet{figmarkwitfill}{red!18}
\DeclareRobustCommand{\figmark}[2][figmarkcond]{%
  \smash{\tikz[baseline=(m.base)]{\node[circle, draw=#1, line width=0.55pt, fill=#1fill, text=#1,
    inner sep=0.3pt, minimum size=0.335cm,
    font=\fontfamily{qhv}\fontsize{8.4}{8.4}\selectfont\bfseries] (m) {#2};}}}
\newcommand{\myparagraph}[1]{\par\addvspace{0pt plus 1.5pt}\noindent\textbf{#1. }}
\newcommand{\mysubparagraph}[1]{\underline{#1.} }

\newcounter{mysubfig}[figure]

\definecolor{wftext}{HTML}{17212B}
\definecolor{wfsub}{HTML}{39434F}
\definecolor{wfretain}{HTML}{45A628}
\definecolor{wfrevert}{HTML}{DA1A29}
\definecolor{wfengine}{HTML}{606C80}
\definecolor{wfbrown}{HTML}{984807}
\definecolor{wfuser}{HTML}{632523}
\definecolor{wfreport}{HTML}{C273A0}
\definecolor{wfsql}{HTML}{7F7F7F}
\definecolor{wfgear}{HTML}{6D3B7C}
\definecolor{wftabA}{HTML}{F2A36E}
\definecolor{wftabB}{HTML}{1D9EFF}
\definecolor{wftabC}{HTML}{6AA343}
\definecolor{wfcardfill}{HTML}{F2F2F2}
\definecolor{wfcardline}{HTML}{D9D9D9}

\tikzset{pics/wf robot/.style 2 args={code={\begin{scope}[x=#1, y=#1]
  \path[fill=#2]
    (-0.0313,0.4931) .. controls (0.0473,0.4930) and (0.1109,0.4292) .. (0.1108,0.3506)
    .. controls (0.1108,0.3246) and (0.1036,0.2990) .. (0.0901,0.2768)
    .. controls (0.0729,0.2487) and (0.0464,0.2274) .. (0.0152,0.2166) -- (0.0151,0.1741)
    -- (0.1282,0.1741) .. controls (0.2546,0.1741) and (0.3675,0.0954) .. (0.4113,-0.0231)
    .. controls (0.4201,-0.0472) and (0.4078,-0.0739) .. (0.3838,-0.0829)
    .. controls (0.3597,-0.0916) and (0.3331,-0.0793) .. (0.3241,-0.0554)
    .. controls (0.2938,0.0266) and (0.2156,0.0811) .. (0.1282,0.0811) -- (-0.1907,0.0811)
    .. controls (-0.2461,0.0811) and (-0.2992,0.0592) .. (-0.3383,0.0201)
    .. controls (-0.3775,-0.0191) and (-0.3995,-0.0721) .. (-0.3995,-0.1275)
    -- (-0.3995,-0.1913)
    .. controls (-0.3995,-0.3065) and (-0.3060,-0.4000) .. (-0.1907,-0.4000) -- (0.1282,-0.4000)
    .. controls (0.1474,-0.3994) and (0.1650,-0.4106) .. (0.1726,-0.4283)
    .. controls (0.1826,-0.4518) and (0.1717,-0.4791) .. (0.1481,-0.4892)
    .. controls (0.1418,-0.4919) and (0.1350,-0.4931) .. (0.1282,-0.4929) -- (-0.1907,-0.4929)
    .. controls (-0.3573,-0.4928) and (-0.4923,-0.3578) .. (-0.4924,-0.1913)
    -- (-0.4924,-0.1275) .. controls (-0.4923,0.0390) and (-0.3573,0.1740) .. (-0.1907,0.1740)
    -- (-0.0777,0.1741) -- (-0.0777,0.2166)
    .. controls (-0.1519,0.2423) and (-0.1912,0.3234) .. (-0.1654,0.3975)
    .. controls (-0.1456,0.4546) and (-0.0918,0.4930) .. (-0.0313,0.4931)
    -- cycle (0.3228,-0.1561)
    .. controls (0.3317,-0.1576) and (0.3386,-0.1645) .. (0.3401,-0.1734)
    .. controls (0.3495,-0.2329) and (0.3935,-0.2811) .. (0.4520,-0.2957) -- (0.4651,-0.2983)
    .. controls (0.4765,-0.2999) and (0.4844,-0.3104) .. (0.4828,-0.3217)
    .. controls (0.4816,-0.3310) and (0.4743,-0.3382) .. (0.4650,-0.3394)
    .. controls (0.4055,-0.3488) and (0.3573,-0.3929) .. (0.3427,-0.4513) -- (0.3401,-0.4644)
    .. controls (0.3393,-0.4693) and (0.3369,-0.4738) .. (0.3332,-0.4771)
    .. controls (0.3253,-0.4838) and (0.3138,-0.4838) .. (0.3059,-0.4771)
    .. controls (0.3022,-0.4739) and (0.2997,-0.4693) .. (0.2989,-0.4644) -- (0.2968,-0.4536)
    .. controls (0.2840,-0.3987) and (0.2416,-0.3557) .. (0.1870,-0.3421) -- (0.1739,-0.3394)
    .. controls (0.1638,-0.3378) and (0.1563,-0.3291) .. (0.1563,-0.3188)
    .. controls (0.1563,-0.3085) and (0.1639,-0.2997) .. (0.1741,-0.2983)
    .. controls (0.2336,-0.2888) and (0.2817,-0.2448) .. (0.2963,-0.1864) -- (0.2989,-0.1733)
    .. controls (0.2999,-0.1679) and (0.3029,-0.1630) .. (0.3073,-0.1598)
    .. controls (0.3118,-0.1566) and (0.3174,-0.1553) .. (0.3228,-0.1561)
    -- cycle (-0.1909,-0.0605)
    .. controls (-0.1538,-0.0594) and (-0.1227,-0.0885) .. (-0.1216,-0.1257)
    .. controls (-0.1216,-0.1263) and (-0.1216,-0.1269) .. (-0.1216,-0.1275)
    .. controls (-0.1216,-0.1646) and (-0.1518,-0.1946) .. (-0.1889,-0.1945)
    .. controls (-0.1896,-0.1945) and (-0.1902,-0.1945) .. (-0.1909,-0.1945)
    .. controls (-0.2279,-0.1922) and (-0.2560,-0.1604) .. (-0.2538,-0.1234)
    .. controls (-0.2517,-0.0896) and (-0.2247,-0.0626) .. (-0.1909,-0.0605)
    -- cycle (0.1281,-0.0605)
    .. controls (0.1652,-0.0594) and (0.1961,-0.0886) .. (0.1972,-0.1257)
    .. controls (0.1972,-0.1263) and (0.1972,-0.1269) .. (0.1973,-0.1275)
    .. controls (0.1972,-0.1646) and (0.1670,-0.1946) .. (0.1299,-0.1945)
    .. controls (0.1293,-0.1945) and (0.1287,-0.1945) .. (0.1281,-0.1945)
    .. controls (0.0911,-0.1922) and (0.0629,-0.1604) .. (0.0652,-0.1234)
    .. controls (0.0672,-0.0896) and (0.0942,-0.0626) .. (0.1281,-0.0605)
    -- cycle (-0.0313,0.4001)
    .. controls (-0.0585,0.4001) and (-0.0806,0.3781) .. (-0.0806,0.3508)
    .. controls (-0.0806,0.3236) and (-0.0585,0.3016) .. (-0.0313,0.3016)
    .. controls (-0.0041,0.3016) and (0.0179,0.3236) .. (0.0179,0.3508)
    .. controls (0.0179,0.3780) and (-0.0041,0.4001) .. (-0.0313,0.4001) -- cycle;
\end{scope}}}}

\tikzset{pics/wf engine/.style 2 args={code={\begin{scope}[x=#1, y=#1]
  \path[fill=#2]
    (0.3222,-0.1030) .. controls (0.2910,-0.1019) and (0.2603,-0.0956) .. (0.2312,-0.0844)
    .. controls (0.2026,-0.0957) and (0.1723,-0.1020) .. (0.1416,-0.1030)
    .. controls (0.1083,-0.1018) and (0.0751,-0.0972) .. (0.0428,-0.0890)
    .. controls (0.0361,-0.1151) and (0.0330,-0.1420) .. (0.0334,-0.1690)
    .. controls (0.0334,-0.2924) and (0.0798,-0.3712) .. (0.1334,-0.4160)
    .. controls (0.1645,-0.4410) and (0.1970,-0.4641) .. (0.2308,-0.4854)
    .. controls (0.2308,-0.4854) and (0.3048,-0.4406) .. (0.3372,-0.4144)
    .. controls (0.3912,-0.3696) and (0.4314,-0.2924) .. (0.4314,-0.1674)
    .. controls (0.4307,-0.1408) and (0.4271,-0.1144) .. (0.4206,-0.0886)
    .. controls (0.3884,-0.0967) and (0.3554,-0.1015) .. (0.3222,-0.1030)
    -- cycle (0.3858,-0.2852) -- (0.2312,-0.2852) -- (0.2312,-0.4518)
    .. controls (0.2027,-0.4339) and (0.1753,-0.4144) .. (0.1492,-0.3932)
    .. controls (0.1160,-0.3645) and (0.0915,-0.3271) .. (0.0784,-0.2852) -- (0.2312,-0.2852)
    -- (0.2312,-0.1168) .. controls (0.2599,-0.1271) and (0.2901,-0.1328) .. (0.3206,-0.1338)
    .. controls (0.3466,-0.1333) and (0.3724,-0.1302) .. (0.3978,-0.1246)
    .. controls (0.4000,-0.1394) and (0.4010,-0.1544) .. (0.4010,-0.1694)
    .. controls (0.4015,-0.2085) and (0.3963,-0.2475) .. (0.3858,-0.2852) -- cycle
    (0.4116,-0.0214) .. controls (0.4350,-0.0397) and (0.4552,-0.0617) .. (0.4716,-0.0864)
    -- (0.4900,-0.1138) -- (0.4900,0.2550)
    .. controls (0.4900,0.2962) and (0.4680,0.3366) .. (0.4264,0.3716)
    .. controls (0.3400,0.4446) and (0.1766,0.4900) .. (0.0000,0.4900)
    .. controls (-0.1766,0.4900) and (-0.3400,0.4446) .. (-0.4264,0.3716)
    .. controls (-0.4680,0.3364) and (-0.4900,0.2962) .. (-0.4900,0.2550) -- (-0.4900,-0.2550)
    .. controls (-0.4900,-0.3846) and (-0.2700,-0.4900) .. (0.0000,-0.4900)
    .. controls (0.0260,-0.4900) and (0.0520,-0.4900) .. (0.0772,-0.4872) -- (0.1054,-0.4850)
    -- (0.0822,-0.4690) .. controls (0.0596,-0.4535) and (0.0394,-0.4349) .. (0.0222,-0.4136)
    -- (0.0200,-0.4098) -- (0.0152,-0.4098)
    .. controls (-0.0479,-0.4110) and (-0.1109,-0.4056) .. (-0.1728,-0.3936)
    .. controls (-0.2198,-0.3849) and (-0.2657,-0.3704) .. (-0.3092,-0.3506)
    .. controls (-0.3391,-0.3375) and (-0.3663,-0.3188) .. (-0.3892,-0.2956)
    .. controls (-0.4006,-0.2852) and (-0.4077,-0.2709) .. (-0.4092,-0.2556)
    -- (-0.4092,-0.1292)
    .. controls (-0.3292,-0.1880) and (-0.1954,-0.2266) .. (-0.0472,-0.2334)
    -- (-0.0372,-0.2334) -- (-0.0372,-0.2234)
    .. controls (-0.0361,-0.2041) and (-0.0330,-0.1849) .. (-0.0278,-0.1662)
    -- (-0.0244,-0.1540) -- (-0.0370,-0.1540)
    .. controls (-0.0826,-0.1524) and (-0.1280,-0.1472) .. (-0.1728,-0.1384)
    .. controls (-0.2198,-0.1296) and (-0.2656,-0.1152) .. (-0.3092,-0.0954)
    .. controls (-0.3392,-0.0825) and (-0.3664,-0.0638) .. (-0.3892,-0.0404)
    .. controls (-0.4005,-0.0300) and (-0.4076,-0.0157) .. (-0.4092,-0.0004) -- (-0.4092,0.1254)
    .. controls (-0.3200,0.0600) and (-0.1660,0.0200) .. (0.0000,0.0200)
    .. controls (0.1660,0.0200) and (0.3200,0.0600) .. (0.4100,0.1254)
    -- (0.4100,0.0000) (-0.4100,0.2550)
    .. controls (-0.4084,0.2703) and (-0.4013,0.2845) .. (-0.3900,0.2950)
    .. controls (-0.3671,0.3183) and (-0.3400,0.3370) .. (-0.3100,0.3500)
    .. controls (-0.2664,0.3697) and (-0.2206,0.3841) .. (-0.1736,0.3928)
    .. controls (-0.1164,0.4043) and (-0.0583,0.4100) .. (0.0000,0.4100)
    .. controls (0.0581,0.4102) and (0.1161,0.4047) .. (0.1732,0.3936)
    .. controls (0.2202,0.3849) and (0.2660,0.3705) .. (0.3096,0.3508)
    .. controls (0.3395,0.3377) and (0.3667,0.3190) .. (0.3896,0.2958)
    .. controls (0.4009,0.2853) and (0.4080,0.2711) .. (0.4096,0.2558)
    .. controls (0.4080,0.2405) and (0.4009,0.2262) .. (0.3896,0.2158)
    .. controls (0.3667,0.1925) and (0.3395,0.1738) .. (0.3096,0.1608)
    .. controls (0.2660,0.1411) and (0.2202,0.1267) .. (0.1732,0.1180)
    .. controls (0.1162,0.1063) and (0.0582,0.1003) .. (0.0000,0.1000)
    .. controls (-0.0581,0.0997) and (-0.1162,0.1052) .. (-0.1732,0.1164)
    .. controls (-0.2203,0.1254) and (-0.2661,0.1400) .. (-0.3096,0.1600)
    .. controls (-0.3395,0.1732) and (-0.3667,0.1919) .. (-0.3896,0.2152)
    .. controls (-0.4011,0.2255) and (-0.4084,0.2397) .. (-0.4100,0.2550) -- cycle;
\end{scope}}}}

\tikzset{pics/wf assumptions/.style 2 args={code={\begin{scope}[x=#1, y=#1]
  \path[fill=#2, draw=#2, line width={0.0113*#1}]
    (0.3949,-0.4422) -- (0.3828,-0.4422)
    .. controls (0.4180,-0.4192) and (0.4414,-0.3795) .. (0.4414,-0.3344)
    .. controls (0.4414,-0.2703) and (0.3942,-0.2172) .. (0.3327,-0.2076) -- (0.3327,0.2448)
    .. controls (0.3326,0.2473) and (0.3317,0.2496) .. (0.3300,0.2515)
    .. controls (0.3281,0.2534) and (0.1999,0.3816) .. (0.1214,0.4602)
    .. controls (0.1198,0.4617) and (0.1176,0.4627) .. (0.1154,0.4628)
    .. controls (0.1110,0.4631) and (0.1604,0.4628) .. (-0.2966,0.4629)
    .. controls (-0.3203,0.4629) and (-0.3395,0.4437) .. (-0.3396,0.4200) -- (-0.3396,-0.4200)
    .. controls (-0.3396,-0.4281) and (-0.3372,-0.4357) .. (-0.3332,-0.4421)
    -- (-0.4017,-0.4421)
    .. controls (-0.4069,-0.4421) and (-0.4112,-0.4464) .. (-0.4112,-0.4517)
    .. controls (-0.4112,-0.4569) and (-0.4069,-0.4612) .. (-0.4017,-0.4612)
    .. controls (0.3286,-0.4631) and (0.2281,-0.4639) .. (0.3949,-0.4612)
    .. controls (0.4001,-0.4612) and (0.4044,-0.4569) .. (0.4044,-0.4517)
    .. controls (0.4044,-0.4464) and (0.4001,-0.4421) .. (0.3949,-0.4421)
    -- cycle (0.4224,-0.3344)
    .. controls (0.4224,-0.4785) and (0.2034,-0.4795) .. (0.2034,-0.3344)
    .. controls (0.2034,-0.2740) and (0.2525,-0.2249) .. (0.3129,-0.2249)
    .. controls (0.3733,-0.2249) and (0.4224,-0.2740) .. (0.4224,-0.3344)
    -- cycle (0.3002,0.2543) -- (0.1482,0.2543)
    .. controls (0.1350,0.2543) and (0.1243,0.2650) .. (0.1243,0.2782) -- (0.1243,0.4304)
    -- (0.3002,0.2543) -- cycle (-0.3205,-0.4200) -- (-0.3205,0.4200)
    .. controls (-0.3205,0.4332) and (-0.3098,0.4439) .. (-0.2966,0.4439) -- (0.1052,0.4439)
    -- (0.1052,0.2782) .. controls (0.1053,0.2545) and (0.1245,0.2353) .. (0.1482,0.2353)
    -- (0.3137,0.2353) -- (0.3137,-0.2059)
    .. controls (0.3134,-0.2059) and (0.3131,-0.2058) .. (0.3129,-0.2058)
    .. controls (0.2420,-0.2058) and (0.1843,-0.2635) .. (0.1843,-0.3344)
    .. controls (0.1843,-0.3795) and (0.2077,-0.4192) .. (0.2429,-0.4422) -- (-0.3056,-0.4422)
    .. controls (-0.3146,-0.4385) and (-0.3205,-0.4298) .. (-0.3205,-0.4200)
    -- cycle (-0.4415,-0.4422) -- (-0.4568,-0.4422)
    .. controls (-0.4621,-0.4422) and (-0.4664,-0.4464) .. (-0.4664,-0.4517)
    .. controls (-0.4664,-0.4569) and (-0.4621,-0.4612) .. (-0.4568,-0.4612)
    -- (-0.4415,-0.4612)
    .. controls (-0.4362,-0.4612) and (-0.4319,-0.4569) .. (-0.4319,-0.4517)
    .. controls (-0.4319,-0.4464) and (-0.4362,-0.4422) .. (-0.4415,-0.4422)
    -- cycle (0.4568,-0.4422) -- (0.4323,-0.4422)
    .. controls (0.4270,-0.4422) and (0.4227,-0.4464) .. (0.4227,-0.4517)
    .. controls (0.4227,-0.4569) and (0.4270,-0.4612) .. (0.4323,-0.4612) -- (0.4568,-0.4612)
    .. controls (0.4621,-0.4612) and (0.4664,-0.4569) .. (0.4664,-0.4517)
    .. controls (0.4664,-0.4464) and (0.4621,-0.4422) .. (0.4568,-0.4422) -- cycle
    (0.0042,0.1403) .. controls (-0.0353,0.1423) and (-0.0728,0.1285) .. (-0.1013,0.1014)
    .. controls (-0.1679,0.0382) and (-0.1579,-0.0699) .. (-0.0820,-0.1203)
    .. controls (-0.0700,-0.1283) and (-0.0626,-0.1413) .. (-0.0614,-0.1558)
    .. controls (-0.0694,-0.1581) and (-0.0748,-0.1654) .. (-0.0749,-0.1737)
    -- (-0.0749,-0.2328)
    .. controls (-0.0749,-0.2431) and (-0.0664,-0.2516) .. (-0.0561,-0.2516)
    -- (-0.0486,-0.2516) -- (-0.0346,-0.2745)
    .. controls (-0.0307,-0.2809) and (-0.0237,-0.2849) .. (-0.0162,-0.2849) -- (0.0120,-0.2849)
    .. controls (0.0195,-0.2849) and (0.0266,-0.2809) .. (0.0305,-0.2745) -- (0.0445,-0.2516)
    -- (0.0493,-0.2516) .. controls (0.0596,-0.2516) and (0.0680,-0.2431) .. (0.0680,-0.2328)
    -- (0.0680,-0.1737) .. controls (0.0680,-0.1652) and (0.0624,-0.1581) .. (0.0546,-0.1558)
    .. controls (0.0558,-0.1413) and (0.0635,-0.1282) .. (0.0755,-0.1201)
    .. controls (0.1159,-0.0933) and (0.1397,-0.0477) .. (0.1388,0.0007)
    .. controls (0.1376,0.0751) and (0.0784,0.1364) .. (0.0042,0.1403) -- cycle (0.0142,-0.2646)
    .. controls (0.0137,-0.2654) and (0.0129,-0.2659) .. (0.0120,-0.2658) -- (-0.0162,-0.2658)
    .. controls (-0.0171,-0.2659) and (-0.0179,-0.2654) .. (-0.0184,-0.2646)
    -- (-0.0262,-0.2517) -- (0.0221,-0.2517) -- (0.0142,-0.2646) -- cycle (-0.0561,-0.1740)
    -- (0.0490,-0.1740) -- (0.0491,-0.1937) -- (-0.0560,-0.1937) -- (-0.0561,-0.1740)
    -- cycle (-0.0558,-0.2328) -- (-0.0559,-0.2128) -- (0.0492,-0.2128) -- (0.0493,-0.2325)
    .. controls (-0.1378,-0.2328) and (-0.0102,-0.2297) .. (-0.0558,-0.2328)
    -- cycle (0.0649,-0.1043)
    .. controls (0.0478,-0.1157) and (0.0369,-0.1344) .. (0.0355,-0.1549) -- (0.0061,-0.1549)
    -- (0.0061,-0.0344) -- (0.0206,-0.0439)
    .. controls (0.0237,-0.0460) and (0.0279,-0.0460) .. (0.0310,-0.0439) -- (0.0603,-0.0247)
    .. controls (0.0647,-0.0218) and (0.0659,-0.0159) .. (0.0630,-0.0115)
    .. controls (0.0601,-0.0071) and (0.0542,-0.0059) .. (0.0498,-0.0088) -- (0.0258,-0.0245)
    -- (0.0018,-0.0088) .. controls (-0.0014,-0.0067) and (-0.0055,-0.0067) .. (-0.0087,-0.0088)
    -- (-0.0327,-0.0245) -- (-0.0566,-0.0088)
    .. controls (-0.0610,-0.0059) and (-0.0669,-0.0071) .. (-0.0698,-0.0115)
    .. controls (-0.0727,-0.0159) and (-0.0715,-0.0218) .. (-0.0671,-0.0247)
    -- (-0.0379,-0.0439)
    .. controls (-0.0347,-0.0460) and (-0.0306,-0.0460) .. (-0.0274,-0.0439)
    -- (-0.0130,-0.0344) -- (-0.0129,-0.1549) -- (-0.0423,-0.1549)
    .. controls (-0.0436,-0.1345) and (-0.0544,-0.1158) .. (-0.0714,-0.1045)
    .. controls (-0.1371,-0.0608) and (-0.1459,0.0328) .. (-0.0882,0.0876)
    .. controls (-0.0637,0.1110) and (-0.0306,0.1232) .. (0.0032,0.1213)
    .. controls (0.0675,0.1179) and (0.1187,0.0648) .. (0.1198,0.0004)
    .. controls (0.1206,-0.0416) and (0.0999,-0.0810) .. (0.0649,-0.1043)
    -- cycle (-0.1992,0.1390)
    .. controls (-0.1940,0.1390) and (-0.1897,0.1433) .. (-0.1897,0.1485) -- (-0.1897,0.1712)
    -- (-0.1417,0.1232) .. controls (-0.1380,0.1194) and (-0.1320,0.1193) .. (-0.1282,0.1229)
    .. controls (-0.1244,0.1266) and (-0.1243,0.1326) .. (-0.1280,0.1364)
    .. controls (-0.1280,0.1365) and (-0.1281,0.1366) .. (-0.1282,0.1366) -- (-0.1762,0.1847)
    -- (-0.1535,0.1847) .. controls (-0.1483,0.1847) and (-0.1440,0.1889) .. (-0.1440,0.1942)
    .. controls (-0.1440,0.1995) and (-0.1483,0.2037) .. (-0.1535,0.2037) -- (-0.1992,0.2037)
    .. controls (-0.2044,0.2037) and (-0.2088,0.1995) .. (-0.2088,0.1942) -- (-0.2088,0.1485)
    .. controls (-0.2088,0.1433) and (-0.2045,0.1390) .. (-0.1992,0.1390)
    -- cycle (-0.2573,-0.0111) -- (-0.1894,-0.0111)
    .. controls (-0.1842,-0.0111) and (-0.1799,-0.0069) .. (-0.1799,-0.0016)
    .. controls (-0.1799,0.0036) and (-0.1842,0.0079) .. (-0.1894,0.0079) -- (-0.2573,0.0079)
    -- (-0.2413,0.0239) .. controls (-0.2375,0.0276) and (-0.2374,0.0336) .. (-0.2411,0.0374)
    .. controls (-0.2447,0.0412) and (-0.2507,0.0413) .. (-0.2545,0.0376)
    .. controls (-0.2546,0.0376) and (-0.2547,0.0375) .. (-0.2548,0.0374) -- (-0.2870,0.0051)
    .. controls (-0.2908,0.0014) and (-0.2908,-0.0046) .. (-0.2870,-0.0084) -- (-0.2548,-0.0407)
    .. controls (-0.2511,-0.0444) and (-0.2451,-0.0445) .. (-0.2413,-0.0409)
    .. controls (-0.2375,-0.0372) and (-0.2374,-0.0312) .. (-0.2411,-0.0274)
    .. controls (-0.2411,-0.0273) and (-0.2412,-0.0273) .. (-0.2413,-0.0272)
    -- (-0.2573,-0.0112) -- cycle (-0.1417,-0.1264) -- (-0.1897,-0.1745) -- (-0.1897,-0.1518)
    .. controls (-0.1897,-0.1465) and (-0.1940,-0.1422) .. (-0.1992,-0.1422)
    .. controls (-0.2045,-0.1422) and (-0.2088,-0.1465) .. (-0.2088,-0.1518)
    -- (-0.2088,-0.1974)
    .. controls (-0.2088,-0.2026) and (-0.2045,-0.2070) .. (-0.1992,-0.2070)
    -- (-0.1535,-0.2070)
    .. controls (-0.1483,-0.2070) and (-0.1440,-0.2027) .. (-0.1440,-0.1974)
    .. controls (-0.1440,-0.1922) and (-0.1483,-0.1879) .. (-0.1535,-0.1879)
    -- (-0.1762,-0.1879) -- (-0.1282,-0.1399)
    .. controls (-0.1244,-0.1362) and (-0.1243,-0.1302) .. (-0.1280,-0.1264)
    .. controls (-0.1316,-0.1226) and (-0.1376,-0.1225) .. (-0.1414,-0.1262)
    .. controls (-0.1415,-0.1263) and (-0.1416,-0.1263) .. (-0.1417,-0.1264)
    -- cycle (0.2019,-0.1974) -- (0.2019,-0.1518)
    .. controls (0.2019,-0.1465) and (0.1977,-0.1422) .. (0.1924,-0.1422)
    .. controls (0.1872,-0.1422) and (0.1829,-0.1465) .. (0.1829,-0.1518) -- (0.1829,-0.1745)
    -- (0.1349,-0.1264) .. controls (0.1312,-0.1226) and (0.1252,-0.1225) .. (0.1214,-0.1262)
    .. controls (0.1176,-0.1298) and (0.1175,-0.1359) .. (0.1212,-0.1397)
    .. controls (0.1212,-0.1397) and (0.1213,-0.1398) .. (0.1214,-0.1399) -- (0.1694,-0.1879)
    -- (0.1467,-0.1879) .. controls (0.1415,-0.1879) and (0.1372,-0.1922) .. (0.1372,-0.1974)
    .. controls (0.1372,-0.2027) and (0.1415,-0.2070) .. (0.1467,-0.2070) -- (0.1924,-0.2070)
    .. controls (0.1977,-0.2070) and (0.2019,-0.2027) .. (0.2019,-0.1974)
    -- cycle (0.2505,0.0079) -- (0.1826,0.0079)
    .. controls (0.1773,0.0079) and (0.1731,0.0036) .. (0.1731,-0.0016)
    .. controls (0.1731,-0.0069) and (0.1773,-0.0111) .. (0.1826,-0.0111) -- (0.2505,-0.0111)
    -- (0.2345,-0.0272) .. controls (0.2307,-0.0308) and (0.2306,-0.0369) .. (0.2343,-0.0407)
    .. controls (0.2379,-0.0444) and (0.2439,-0.0445) .. (0.2477,-0.0409)
    .. controls (0.2478,-0.0408) and (0.2479,-0.0407) .. (0.2480,-0.0407) -- (0.2802,-0.0084)
    .. controls (0.2840,-0.0046) and (0.2840,0.0014) .. (0.2802,0.0051) -- (0.2480,0.0374)
    .. controls (0.2443,0.0412) and (0.2383,0.0413) .. (0.2345,0.0376)
    .. controls (0.2307,0.0340) and (0.2306,0.0280) .. (0.2343,0.0242)
    .. controls (0.2343,0.0241) and (0.2344,0.0240) .. (0.2345,0.0239) -- (0.2505,0.0079)
    -- cycle (0.1349,0.1232) -- (0.1829,0.1712) -- (0.1829,0.1485)
    .. controls (0.1829,0.1433) and (0.1872,0.1390) .. (0.1924,0.1390)
    .. controls (0.1977,0.1390) and (0.2019,0.1433) .. (0.2019,0.1485) -- (0.2019,0.1942)
    .. controls (0.2019,0.1994) and (0.1977,0.2037) .. (0.1924,0.2037) -- (0.1467,0.2037)
    .. controls (0.1415,0.2037) and (0.1372,0.1995) .. (0.1372,0.1942)
    .. controls (0.1372,0.1889) and (0.1415,0.1847) .. (0.1467,0.1847) -- (0.1694,0.1847)
    -- (0.1214,0.1366) .. controls (0.1176,0.1330) and (0.1175,0.1270) .. (0.1212,0.1232)
    .. controls (0.1248,0.1194) and (0.1308,0.1193) .. (0.1346,0.1229)
    .. controls (0.1347,0.1230) and (0.1348,0.1231) .. (0.1349,0.1232) -- cycle (-0.0290,0.2363)
    -- (-0.0129,0.2523) -- (-0.0129,0.1844)
    .. controls (-0.0129,0.1791) and (-0.0087,0.1749) .. (-0.0034,0.1749)
    .. controls (0.0019,0.1749) and (0.0061,0.1791) .. (0.0061,0.1844) -- (0.0061,0.2523)
    -- (0.0222,0.2363) .. controls (0.0258,0.2325) and (0.0318,0.2324) .. (0.0356,0.2360)
    .. controls (0.0394,0.2397) and (0.0395,0.2457) .. (0.0359,0.2495)
    .. controls (0.0358,0.2496) and (0.0357,0.2497) .. (0.0356,0.2497) -- (0.0033,0.2820)
    .. controls (-0.0004,0.2857) and (-0.0064,0.2857) .. (-0.0102,0.2820) -- (-0.0424,0.2497)
    .. controls (-0.0462,0.2461) and (-0.0463,0.2401) .. (-0.0427,0.2363)
    .. controls (-0.0390,0.2325) and (-0.0330,0.2324) .. (-0.0292,0.2360)
    .. controls (-0.0291,0.2361) and (-0.0290,0.2362) .. (-0.0290,0.2363)
    -- cycle (0.2570,-0.3329)
    .. controls (0.2533,-0.3292) and (0.2473,-0.3291) .. (0.2435,-0.3327)
    .. controls (0.2397,-0.3364) and (0.2396,-0.3424) .. (0.2433,-0.3462)
    .. controls (0.2434,-0.3463) and (0.2434,-0.3463) .. (0.2435,-0.3464) -- (0.2818,-0.3846)
    .. controls (0.2855,-0.3883) and (0.2915,-0.3884) .. (0.2952,-0.3847)
    .. controls (0.2952,-0.3847) and (0.2952,-0.3846) .. (0.2952,-0.3846) -- (0.3822,-0.2977)
    .. controls (0.3860,-0.2940) and (0.3861,-0.2880) .. (0.3824,-0.2842)
    .. controls (0.3788,-0.2804) and (0.3728,-0.2803) .. (0.3690,-0.2840)
    .. controls (0.3689,-0.2840) and (0.3688,-0.2841) .. (0.3687,-0.2842) -- (0.2885,-0.3644)
    -- (0.2570,-0.3329) -- cycle;
\end{scope}}}}

\tikzset{pics/wf sql/.style 2 args={code={\begin{scope}[x=#1, y=#1]
  \path[fill=#2]
    (0.3125,-0.4375) -- (-0.3125,-0.4375) -- (-0.3125,0.4375) -- (0.0625,0.4375)
    -- (0.3125,0.1875) -- cycle (0.0625,0.3438) -- (0.0625,0.1875) -- (0.2188,0.1875)
    -- cycle (0.0000,0.1250) -- (0.0000,0.3750) -- (-0.2500,0.3750) -- (-0.2500,-0.3750)
    -- (0.2500,-0.3750) -- (0.2500,0.1250) -- cycle
    (0.1562,-0.2188) -- (0.1562,-0.0625) -- (0.1250,-0.0625) -- (0.1250,-0.2500)
    -- (0.2188,-0.2500) -- (0.2188,-0.2188) -- cycle (0.0875,-0.1575)
    .. controls (0.0859,-0.0959) and (0.0600,-0.0641) .. (0.0094,-0.0625)
    .. controls (-0.0416,-0.0644) and (-0.0678,-0.0959) .. (-0.0697,-0.1575)
    .. controls (-0.0687,-0.2147) and (-0.0453,-0.2453) .. (0.0000,-0.2500) -- (0.0003,-0.2500)
    .. controls (0.0034,-0.2503) and (0.0147,-0.2503) .. (0.0172,-0.2500) -- (0.0938,-0.2500)
    -- (0.0938,-0.2188) -- (0.0691,-0.2188)
    .. controls (0.0813,-0.2028) and (0.0875,-0.1825) .. (0.0875,-0.1575)
    -- cycle (0.0094,-0.2247)
    .. controls (-0.0184,-0.2253) and (-0.0325,-0.2028) .. (-0.0325,-0.1575)
    .. controls (-0.0319,-0.1134) and (-0.0181,-0.0913) .. (0.0094,-0.0913)
    .. controls (0.0363,-0.0913) and (0.0500,-0.1134) .. (0.0503,-0.1575)
    .. controls (0.0500,-0.2019) and (0.0363,-0.2241) .. (0.0094,-0.2247)
    -- cycle (-0.1562,-0.0938)
    .. controls (-0.1431,-0.0931) and (-0.1284,-0.1050) .. (-0.1250,-0.1250)
    -- (-0.0938,-0.1250)
    .. controls (-0.0997,-0.0887) and (-0.1209,-0.0625) .. (-0.1562,-0.0625)
    .. controls (-0.1906,-0.0644) and (-0.2103,-0.0819) .. (-0.2128,-0.1153)
    .. controls (-0.2137,-0.1419) and (-0.2006,-0.1594) .. (-0.1731,-0.1672)
    .. controls (-0.1619,-0.1703) and (-0.1528,-0.1734) .. (-0.1459,-0.1772)
    .. controls (-0.1375,-0.1809) and (-0.1331,-0.1872) .. (-0.1328,-0.1963)
    .. controls (-0.1334,-0.2078) and (-0.1437,-0.2181) .. (-0.1562,-0.2188)
    .. controls (-0.1725,-0.2188) and (-0.1841,-0.2125) .. (-0.1875,-0.1875)
    -- (-0.2188,-0.1875)
    .. controls (-0.2119,-0.2312) and (-0.1941,-0.2512) .. (-0.1562,-0.2500)
    .. controls (-0.1184,-0.2494) and (-0.0947,-0.2312) .. (-0.0938,-0.1953)
    .. controls (-0.0944,-0.1741) and (-0.1022,-0.1581) .. (-0.1181,-0.1472)
    .. controls (-0.1269,-0.1412) and (-0.1381,-0.1362) .. (-0.1519,-0.1325)
    .. controls (-0.1672,-0.1288) and (-0.1741,-0.1225) .. (-0.1731,-0.1134)
    .. controls (-0.1722,-0.1044) and (-0.1659,-0.0944) .. (-0.1562,-0.0938) -- cycle;
\end{scope}}}}

\tikzset{pics/wf user/.style 2 args={code={\begin{scope}[x=#1, y=#1]
  \path[fill=#2]
    (-0.0005,0.4370) .. controls (0.0839,0.4370) and (0.1412,0.4083) .. (0.1698,0.3517)
    .. controls (0.1938,0.3043) and (0.1938,0.2470) .. (0.1938,0.1965)
    .. controls (0.1938,0.1311) and (0.1607,0.0529) .. (0.1030,-0.0180) -- (0.0664,-0.0629)
    -- (0.1086,-0.1028) .. controls (0.1276,-0.1208) and (0.1691,-0.1430) .. (0.2438,-0.1804)
    .. controls (0.3138,-0.2154) and (0.3615,-0.2400) .. (0.3842,-0.2628)
    .. controls (0.4243,-0.3029) and (0.4360,-0.3779) .. (0.4365,-0.4159)
    .. controls (0.4366,-0.4215) and (0.4345,-0.4269) .. (0.4306,-0.4309)
    .. controls (0.4266,-0.4349) and (0.4213,-0.4371) .. (0.4157,-0.4371) -- (-0.4168,-0.4371)
    .. controls (-0.4223,-0.4371) and (-0.4277,-0.4348) .. (-0.4316,-0.4309)
    .. controls (-0.4354,-0.4269) and (-0.4376,-0.4215) .. (-0.4376,-0.4160)
    .. controls (-0.4374,-0.4055) and (-0.4345,-0.3121) .. (-0.3852,-0.2628)
    .. controls (-0.3625,-0.2401) and (-0.3149,-0.2155) .. (-0.2449,-0.1804)
    .. controls (-0.1701,-0.1431) and (-0.1287,-0.1208) .. (-0.1096,-0.1027)
    -- (-0.0675,-0.0629) -- (-0.1040,-0.0179)
    .. controls (-0.1617,0.0528) and (-0.1948,0.1310) .. (-0.1948,0.1966)
    .. controls (-0.1948,0.2470) and (-0.1948,0.3043) .. (-0.1709,0.3517)
    .. controls (-0.1422,0.4083) and (-0.0849,0.4370) .. (-0.0005,0.4370) (-0.0005,0.4995)
    .. controls (-0.1374,0.4995) and (-0.1990,0.4344) .. (-0.2266,0.3798)
    .. controls (-0.2572,0.3192) and (-0.2572,0.2512) .. (-0.2572,0.1965)
    .. controls (-0.2572,0.1160) and (-0.2188,0.0241) .. (-0.1525,-0.0574)
    .. controls (-0.1683,-0.0723) and (-0.2336,-0.1050) .. (-0.2728,-0.1245)
    .. controls (-0.3505,-0.1634) and (-0.3999,-0.1892) .. (-0.4294,-0.2187)
    .. controls (-0.4947,-0.2840) and (-0.4997,-0.3937) .. (-0.5000,-0.4150)
    .. controls (-0.5003,-0.4373) and (-0.4917,-0.4588) .. (-0.4761,-0.4747)
    .. controls (-0.4604,-0.4905) and (-0.4390,-0.4995) .. (-0.4168,-0.4995) -- (0.4157,-0.4995)
    .. controls (0.4381,-0.4995) and (0.4594,-0.4905) .. (0.4751,-0.4747)
    .. controls (0.4907,-0.4588) and (0.4993,-0.4373) .. (0.4990,-0.4150)
    .. controls (0.4987,-0.3937) and (0.4937,-0.2840) .. (0.4284,-0.2187)
    .. controls (0.3989,-0.1892) and (0.3495,-0.1634) .. (0.2718,-0.1245)
    .. controls (0.2326,-0.1050) and (0.1673,-0.0723) .. (0.1515,-0.0574)
    .. controls (0.2177,0.0241) and (0.2562,0.1160) .. (0.2562,0.1965)
    .. controls (0.2562,0.2512) and (0.2562,0.3192) .. (0.2256,0.3798)
    .. controls (0.1980,0.4344) and (0.1364,0.4995) .. (-0.0005,0.4995) -- (-0.0005,0.4995)
    -- cycle;
\end{scope}}}}

\tikzset{pics/wf report/.style 2 args={code={\begin{scope}[x=#1, y=#1]
  \path[fill=#2]
    (-0.1952,-0.0776) .. controls (-0.1922,-0.0807) and (-0.1872,-0.0807) .. (-0.1842,-0.0776)
    -- (-0.0848,0.0218) -- (-0.0007,-0.0624)
    .. controls (0.0023,-0.0654) and (0.0073,-0.0654) .. (0.0104,-0.0624) -- (0.2313,0.1588)
    .. controls (0.2344,0.1618) and (0.2344,0.1668) .. (0.2313,0.1698) -- (0.1954,0.2058)
    .. controls (0.1924,0.2088) and (0.1874,0.2088) .. (0.1844,0.2058) -- (0.0049,0.0261)
    -- (-0.0792,0.1103) .. controls (-0.0822,0.1133) and (-0.0872,0.1133) .. (-0.0902,0.1103)
    -- (-0.2312,-0.0307)
    .. controls (-0.2342,-0.0337) and (-0.2342,-0.0387) .. (-0.2312,-0.0417)
    -- (-0.1952,-0.0776) -- cycle
    (0.3828,0.3438) -- (0.0352,0.3438) -- (0.0352,0.4062)
    .. controls (0.0352,0.4105) and (0.0316,0.4141) .. (0.0273,0.4141) -- (-0.0273,0.4141)
    .. controls (-0.0316,0.4141) and (-0.0352,0.4105) .. (-0.0352,0.4062) -- (-0.0352,0.3438)
    -- (-0.3828,0.3438) .. controls (-0.4001,0.3438) and (-0.4141,0.3298) .. (-0.4141,0.3125)
    -- (-0.4141,-0.1953)
    .. controls (-0.4141,-0.2126) and (-0.4001,-0.2266) .. (-0.3828,-0.2266)
    -- (-0.0348,-0.2266) -- (-0.0348,-0.2578) -- (-0.1957,-0.3634)
    .. controls (-0.1993,-0.3657) and (-0.2003,-0.3705) .. (-0.1979,-0.3741)
    -- (-0.1684,-0.4202) -- (-0.1684,-0.4203)
    .. controls (-0.1660,-0.4239) and (-0.1611,-0.4249) .. (-0.1575,-0.4226) -- (0.0000,-0.3192)
    -- (0.1575,-0.4226) .. controls (0.1611,-0.4249) and (0.1660,-0.4239) .. (0.1684,-0.4203)
    -- (0.1684,-0.4202) -- (0.1979,-0.3741)
    .. controls (0.2003,-0.3705) and (0.1992,-0.3657) .. (0.1957,-0.3634) -- (0.0352,-0.2581)
    -- (0.0352,-0.2266) -- (0.3828,-0.2266)
    .. controls (0.4001,-0.2266) and (0.4141,-0.2126) .. (0.4141,-0.1953) -- (0.4141,0.3125)
    .. controls (0.4141,0.3298) and (0.4001,0.3438) .. (0.3828,0.3438) -- cycle (0.3438,-0.1562)
    -- (-0.3438,-0.1562) -- (-0.3438,0.2734) -- (0.3438,0.2734) -- (0.3438,-0.1562) -- cycle;
\end{scope}}}}

\tikzset{pics/wf gearengine/.style 2 args={code={\begin{scope}[x=#1, y=#1]
  \path[fill=#2]
    (0.2843,-0.2099) -- (0.2844,-0.2075)
    .. controls (0.2843,-0.1514) and (0.2388,-0.1059) .. (0.1827,-0.1060)
    .. controls (0.1265,-0.1060) and (0.0811,-0.1516) .. (0.0812,-0.2077)
    .. controls (0.0812,-0.2085) and (0.0812,-0.2093) .. (0.0812,-0.2101) -- (0.0812,-0.2099)
    .. controls (0.0812,-0.2661) and (0.1267,-0.3115) .. (0.1828,-0.3115)
    .. controls (0.2389,-0.3115) and (0.2844,-0.2661) .. (0.2844,-0.2099)
    -- cycle (0.1828,-0.1712) -- (0.1840,-0.1712)
    .. controls (0.2053,-0.1712) and (0.2226,-0.1885) .. (0.2226,-0.2098)
    .. controls (0.2226,-0.2311) and (0.2053,-0.2483) .. (0.1840,-0.2483)
    .. controls (0.1834,-0.2483) and (0.1827,-0.2483) .. (0.1821,-0.2483) -- (0.1822,-0.2483)
    .. controls (0.1609,-0.2471) and (0.1446,-0.2289) .. (0.1458,-0.2076)
    .. controls (0.1469,-0.1878) and (0.1629,-0.1720) .. (0.1828,-0.1712) -- (0.1828,-0.1712)
    -- cycle (-0.0965,-0.3861)
    .. controls (-0.2686,-0.3861) and (-0.4140,-0.3368) .. (-0.4140,-0.2786)
    -- (-0.4140,-0.2085)
    .. controls (-0.3384,-0.2547) and (-0.2472,-0.2827) .. (-0.1496,-0.2845)
    -- (-0.1418,-0.2845) -- (-0.1418,-0.2151) -- (-0.1486,-0.2147)
    .. controls (-0.2999,-0.2062) and (-0.4141,-0.1608) .. (-0.4141,-0.1091)
    -- (-0.4141,-0.0374)
    .. controls (-0.3384,-0.0836) and (-0.2472,-0.1116) .. (-0.1497,-0.1135)
    -- (-0.1492,-0.1135) -- (-0.1419,-0.1138) -- (-0.1419,-0.0427) -- (-0.1486,-0.0422)
    .. controls (-0.3025,-0.0323) and (-0.4141,0.0124) .. (-0.4141,0.0639) -- (-0.4141,0.1445)
    .. controls (-0.3425,0.0902) and (-0.2253,0.0581) .. (-0.0971,0.0581)
    .. controls (0.0164,0.0526) and (0.1286,0.0838) .. (0.2229,0.1471) -- (0.2210,0.1459)
    -- (0.2210,0.0772) -- (0.2927,0.0772) -- (0.2927,0.2648)
    .. controls (0.2927,0.3794) and (0.1192,0.4725) .. (-0.0941,0.4725)
    .. controls (-0.3074,0.4725) and (-0.4809,0.3792) .. (-0.4809,0.2648) -- (-0.4809,-0.2788)
    .. controls (-0.4809,-0.3276) and (-0.4400,-0.3730) .. (-0.3655,-0.4066)
    .. controls (-0.2929,-0.4395) and (-0.1965,-0.4576) .. (-0.0941,-0.4576)
    -- (-0.0893,-0.4576) -- (-0.0893,-0.3860) -- (-0.0965,-0.3860) -- cycle (-0.0956,0.1274)
    .. controls (-0.2678,0.1274) and (-0.4132,0.1893) .. (-0.4132,0.2626)
    .. controls (-0.4132,0.3361) and (-0.2678,0.3982) .. (-0.0956,0.3982)
    .. controls (0.0765,0.3982) and (0.2225,0.3362) .. (0.2225,0.2626)
    .. controls (0.2225,0.1880) and (0.0798,0.1274) .. (-0.0956,0.1274)
    -- cycle (0.4455,-0.2101) -- (0.4455,-0.2098)
    .. controls (0.4445,-0.1921) and (0.4423,-0.1745) .. (0.4388,-0.1572) -- (0.4392,-0.1596)
    .. controls (0.4376,-0.1400) and (0.4219,-0.1241) .. (0.4022,-0.1187) -- (0.3993,-0.1187)
    .. controls (0.3741,-0.1222) and (0.3535,-0.1016) .. (0.3535,-0.0766)
    .. controls (0.3538,-0.0700) and (0.3553,-0.0639) .. (0.3578,-0.0583) -- (0.3576,-0.0586)
    .. controls (0.3648,-0.0389) and (0.3578,-0.0168) .. (0.3406,-0.0048) -- (0.3405,-0.0047)
    -- (0.2768,0.0301) .. controls (0.2712,0.0326) and (0.2651,0.0339) .. (0.2590,0.0339)
    -- (0.2583,0.0339) -- (0.2583,0.0339)
    .. controls (0.2454,0.0338) and (0.2329,0.0289) .. (0.2234,0.0201) -- (0.2234,0.0202)
    -- (0.2229,0.0197) .. controls (0.2133,0.0090) and (0.2006,0.0012) .. (0.1863,-0.0023)
    -- (0.1858,-0.0024) .. controls (0.1711,0.0011) and (0.1578,0.0091) .. (0.1477,0.0203)
    -- (0.1476,0.0204) .. controls (0.1383,0.0296) and (0.1258,0.0347) .. (0.1127,0.0347)
    -- (0.1115,0.0348) .. controls (0.1052,0.0348) and (0.0991,0.0332) .. (0.0938,0.0306)
    -- (0.0940,0.0307) -- (0.0305,-0.0041) -- (0.0297,-0.0047)
    .. controls (0.0128,-0.0173) and (0.0065,-0.0396) .. (0.0143,-0.0592) -- (0.0142,-0.0589)
    .. controls (0.0168,-0.0644) and (0.0184,-0.0708) .. (0.0186,-0.0776) -- (0.0186,-0.0777)
    .. controls (0.0186,-0.1027) and (-0.0013,-0.1233) .. (-0.0263,-0.1240) -- (-0.0337,-0.1240)
    .. controls (-0.0525,-0.1240) and (-0.0674,-0.1387) .. (-0.0719,-0.1614)
    .. controls (-0.0749,-0.1781) and (-0.0766,-0.1950) .. (-0.0771,-0.2119)
    -- (-0.0771,-0.2129)
    .. controls (-0.0765,-0.2297) and (-0.0746,-0.2465) .. (-0.0715,-0.2631)
    .. controls (-0.0698,-0.2834) and (-0.0536,-0.2993) .. (-0.0333,-0.3007)
    -- (-0.0293,-0.3007) .. controls (-0.0041,-0.3008) and (0.0162,-0.3211) .. (0.0165,-0.3462)
    .. controls (0.0158,-0.3522) and (0.0145,-0.3581) .. (0.0125,-0.3637)
    .. controls (0.0042,-0.3838) and (0.0110,-0.4070) .. (0.0288,-0.4195) -- (0.0290,-0.4196)
    -- (0.0905,-0.4530) -- (0.0910,-0.4530)
    .. controls (0.1093,-0.4608) and (0.1306,-0.4564) .. (0.1443,-0.4419) -- (0.1443,-0.4419)
    .. controls (0.1549,-0.4302) and (0.1688,-0.4220) .. (0.1842,-0.4186)
    .. controls (0.1997,-0.4221) and (0.2138,-0.4305) .. (0.2242,-0.4425)
    .. controls (0.2315,-0.4504) and (0.2413,-0.4559) .. (0.2523,-0.4578) -- (0.2526,-0.4578)
    -- (0.2553,-0.4578) .. controls (0.2625,-0.4578) and (0.2693,-0.4562) .. (0.2754,-0.4534)
    -- (0.2751,-0.4535) -- (0.3385,-0.4185)
    .. controls (0.3559,-0.4062) and (0.3625,-0.3835) .. (0.3542,-0.3638) -- (0.3543,-0.3641)
    .. controls (0.3520,-0.3586) and (0.3507,-0.3528) .. (0.3503,-0.3468) -- (0.3503,-0.3467)
    .. controls (0.3503,-0.3210) and (0.3711,-0.3002) .. (0.3968,-0.3002) -- (0.3996,-0.3002)
    .. controls (0.4193,-0.2985) and (0.4349,-0.2830) .. (0.4368,-0.2634) -- (0.4368,-0.2632)
    .. controls (0.4415,-0.2459) and (0.4445,-0.2281) .. (0.4456,-0.2102)
    -- cycle (0.2903,-0.3438)
    .. controls (0.2906,-0.3530) and (0.2921,-0.3622) .. (0.2945,-0.3711) -- (0.2584,-0.3905)
    .. controls (0.2538,-0.3864) and (0.2491,-0.3824) .. (0.2442,-0.3786) -- (0.2437,-0.3782)
    .. controls (0.2265,-0.3640) and (0.2052,-0.3556) .. (0.1829,-0.3543) -- (0.1818,-0.3543)
    .. controls (0.1597,-0.3554) and (0.1385,-0.3636) .. (0.1214,-0.3776)
    .. controls (0.1161,-0.3815) and (0.1110,-0.3857) .. (0.1062,-0.3902) -- (0.1063,-0.3901)
    -- (0.0729,-0.3713) .. controls (0.0755,-0.3625) and (0.0769,-0.3533) .. (0.0769,-0.3441)
    -- (0.0769,-0.3439) .. controls (0.0769,-0.2915) and (0.0397,-0.2465) .. (-0.0118,-0.2368)
    -- (-0.0125,-0.2367)
    .. controls (-0.0138,-0.2280) and (-0.0145,-0.2192) .. (-0.0148,-0.2104)
    -- (-0.0148,-0.2101)
    .. controls (-0.0146,-0.2009) and (-0.0138,-0.1917) .. (-0.0125,-0.1826)
    .. controls (0.0399,-0.1742) and (0.0786,-0.1294) .. (0.0796,-0.0764) -- (0.0796,-0.0763)
    .. controls (0.0796,-0.0672) and (0.0782,-0.0579) .. (0.0757,-0.0491) -- (0.1116,-0.0290)
    .. controls (0.1164,-0.0333) and (0.1213,-0.0372) .. (0.1265,-0.0409)
    .. controls (0.1436,-0.0544) and (0.1644,-0.0623) .. (0.1862,-0.0635) -- (0.1869,-0.0635)
    .. controls (0.2082,-0.0624) and (0.2287,-0.0547) .. (0.2454,-0.0415)
    .. controls (0.2505,-0.0379) and (0.2556,-0.0339) .. (0.2605,-0.0298) -- (0.2966,-0.0493)
    .. controls (0.2942,-0.0581) and (0.2928,-0.0672) .. (0.2926,-0.0763) -- (0.2926,-0.0765)
    .. controls (0.2930,-0.1278) and (0.3292,-0.1720) .. (0.3795,-0.1823)
    .. controls (0.3821,-0.2007) and (0.3821,-0.2193) .. (0.3794,-0.2377) -- (0.3795,-0.2366)
    .. controls (0.3279,-0.2463) and (0.2904,-0.2912) .. (0.2902,-0.3438) -- cycle;
\end{scope}}}}

\tikzset{pics/wf check/.style 2 args={code={\begin{scope}[x=#1, y=#1]
  \path[fill=#2]
    (0.0000,-0.5000) .. controls (-0.2750,-0.5000) and (-0.5000,-0.2750) .. (-0.5000,0.0000)
    .. controls (-0.5000,0.2750) and (-0.2750,0.5000) .. (0.0000,0.5000)
    .. controls (0.2750,0.5000) and (0.5000,0.2750) .. (0.5000,0.0000)
    .. controls (0.5000,-0.2750) and (0.2750,-0.5000) .. (0.0000,-0.5000)
    -- cycle (0.0000,0.4167)
    .. controls (-0.2292,0.4167) and (-0.4167,0.2292) .. (-0.4167,0.0000)
    .. controls (-0.4167,-0.2292) and (-0.2292,-0.4167) .. (0.0000,-0.4167)
    .. controls (0.2292,-0.4167) and (0.4167,-0.2292) .. (0.4167,0.0000)
    .. controls (0.4167,0.2292) and (0.2292,0.4167) .. (0.0000,0.4167) -- cycle
    (-0.0417,-0.1667) .. controls (-0.0542,-0.1667) and (-0.0625,-0.1625) .. (-0.0708,-0.1542)
    -- (-0.1958,-0.0292) .. controls (-0.2125,-0.0125) and (-0.2125,0.0125) .. (-0.1958,0.0292)
    .. controls (-0.1792,0.0458) and (-0.1542,0.0458) .. (-0.1375,0.0292) -- (-0.0125,-0.0958)
    .. controls (0.0042,-0.1125) and (0.0042,-0.1375) .. (-0.0125,-0.1542)
    .. controls (-0.0208,-0.1625) and (-0.0292,-0.1667) .. (-0.0417,-0.1667) -- cycle
    (-0.0417,-0.1667) .. controls (-0.0542,-0.1667) and (-0.0625,-0.1625) .. (-0.0708,-0.1542)
    .. controls (-0.0875,-0.1375) and (-0.0875,-0.1125) .. (-0.0708,-0.0958) -- (0.1792,0.1542)
    .. controls (0.1958,0.1708) and (0.2208,0.1708) .. (0.2375,0.1542)
    .. controls (0.2542,0.1375) and (0.2542,0.1125) .. (0.2375,0.0958) -- (-0.0125,-0.1542)
    .. controls (-0.0208,-0.1625) and (-0.0292,-0.1667) .. (-0.0417,-0.1667) -- cycle;
\end{scope}}}}

\tikzset{pics/wf cross/.style 2 args={code={\begin{scope}[x=#1, y=#1]
  \path[fill=#2]
    (0.0000,-0.5000) .. controls (-0.2750,-0.5000) and (-0.5000,-0.2750) .. (-0.5000,0.0000)
    .. controls (-0.5000,0.2750) and (-0.2750,0.5000) .. (0.0000,0.5000)
    .. controls (0.2750,0.5000) and (0.5000,0.2750) .. (0.5000,0.0000)
    .. controls (0.5000,-0.2750) and (0.2750,-0.5000) .. (0.0000,-0.5000)
    -- cycle (0.0000,0.4167)
    .. controls (-0.2292,0.4167) and (-0.4167,0.2292) .. (-0.4167,0.0000)
    .. controls (-0.4167,-0.2292) and (-0.2292,-0.4167) .. (0.0000,-0.4167)
    .. controls (0.2292,-0.4167) and (0.4167,-0.2292) .. (0.4167,0.0000)
    .. controls (0.4167,0.2292) and (0.2292,0.4167) .. (0.0000,0.4167) -- cycle
    (-0.1667,-0.2083) .. controls (-0.1792,-0.2083) and (-0.1875,-0.2042) .. (-0.1958,-0.1958)
    .. controls (-0.2125,-0.1792) and (-0.2125,-0.1542) .. (-0.1958,-0.1375) -- (0.1375,0.1958)
    .. controls (0.1542,0.2125) and (0.1792,0.2125) .. (0.1958,0.1958)
    .. controls (0.2125,0.1792) and (0.2125,0.1542) .. (0.1958,0.1375) -- (-0.1375,-0.1958)
    .. controls (-0.1458,-0.2042) and (-0.1542,-0.2083) .. (-0.1667,-0.2083) -- cycle
    (0.1667,-0.2083) .. controls (0.1542,-0.2083) and (0.1458,-0.2042) .. (0.1375,-0.1958)
    -- (-0.1958,0.1375) .. controls (-0.2125,0.1542) and (-0.2125,0.1792) .. (-0.1958,0.1958)
    .. controls (-0.1792,0.2125) and (-0.1542,0.2125) .. (-0.1375,0.1958) -- (0.1958,-0.1375)
    .. controls (0.2125,-0.1542) and (0.2125,-0.1792) .. (0.1958,-0.1958)
    .. controls (0.1875,-0.2042) and (0.1792,-0.2083) .. (0.1667,-0.2083) -- cycle;
\end{scope}}}}

\tikzset{pics/wf table/.style 2 args={code={\begin{scope}[x=#1, y=#1]
  \fill[white] (-0.388,0.319) rectangle (0.394,-0.378);
  \path[draw=#2, line width={0.0833*#1}, line cap=round, line join=round]
    (0.1250,0.1250) -- (0.3750,0.1250) -- (0.3750,-0.2500)
    .. controls (0.3750,-0.2893) and (0.3750,-0.3089) .. (0.3628,-0.3211)
    .. controls (0.3506,-0.3333) and (0.3309,-0.3333) .. (0.2917,-0.3333) -- (0.1250,-0.3333)
    -- (0.1250,0.1250) -- cycle
    (-0.3750,0.1250) -- (-0.1250,0.1250) -- (-0.1250,-0.3333) -- (-0.2917,-0.3333)
    .. controls (-0.3310,-0.3333) and (-0.3506,-0.3333) .. (-0.3628,-0.3211)
    .. controls (-0.3750,-0.3089) and (-0.3750,-0.2893) .. (-0.3750,-0.2500) -- (-0.3750,0.1250)
    -- cycle
    (-0.1250,0.1250) rectangle (0.1250,-0.3333)
    (-0.3750,0.2500) .. controls (-0.3750,0.2893) and (-0.3750,0.3089) .. (-0.3628,0.3211)
    .. controls (-0.3506,0.3333) and (-0.3310,0.3333) .. (-0.2917,0.3333) -- (0.2917,0.3333)
    .. controls (0.3309,0.3333) and (0.3506,0.3333) .. (0.3628,0.3211)
    .. controls (0.3750,0.3089) and (0.3750,0.2893) .. (0.3750,0.2500) -- (0.3750,0.1250)
    -- (-0.3750,0.1250) -- (-0.3750,0.2500) -- cycle;
\end{scope}}}}

\tikzset{pics/wf schema/.style={code={
  \pic at ({-0.144*#1},{0.146*#1}) {wf table={#1}{wftabA}};
  \pic at (0,0) {wf table={#1}{wftabB}};
  \pic at ({0.144*#1},{-0.146*#1}) {wf table={#1}{wftabC}};
}}}

\newcommand{\lstinputtag}[3]{\hfill\smash{%
  \fontfamily{qhv}\fontsize{6.5}{7.5}\selectfont\color{wftext}%
  \begin{tabular}[t]{@{}c@{}}%
    \raisebox{-1.2pt}{\tikz{\pic {#1};}}\hspace{2.5pt}#2\\[-0.3pt]
    #3%
  \end{tabular}}}

\newcommand{\figsublabel}[1]{{\fontfamily{qhv}\fontsize{6.4}{7.3}\selectfont\bfseries\color{black}#1}}
\newcommand{\cardtt}[1]{{\fontfamily{pcr}\fontseries{b}\fontsize{6.3}{8.6}\selectfont #1}}
\newlength{\carditemindent}
\newcommand{\carditem}[2]{%
  \settowidth{\carditemindent}{\textbf{#1:}\ }%
  \hangindent=\carditemindent \hangafter=1 \noindent\textbf{#1:}\ #2\par}
\newcommand{\assumptioncard}[4]{%
  \begin{tikzpicture}
    \node[draw=wfcardline, fill=wfcardfill, line width=0.7pt,
      preaction={fill=black!32, transform canvas={shift={(0pt,-1.3pt)}}},
      text width=\dimexpr\columnwidth-17pt\relax, inner xsep=4pt, inner ysep=2.2pt,
      align=flush left, text=black,
      font=\fontfamily{Crlt-TLF}\fontsize{7.3}{8.7}\selectfont] (card) {#3};
    \fill[white] ([xshift=1pt, yshift=-1.5pt]card.north east) circle (0.185cm);
    \pic at ([xshift=1pt, yshift=-1.5pt]card.north east) {#1={0.42cm}{#2}};
    \node[anchor=south east, inner xsep=3pt, inner ysep=2.4pt] at (card.south east)
      {\figsublabel{#4}};
    \path ([yshift=-1.8pt]card.south);
  \end{tikzpicture}}

\lstdefinestyle{paperSQL}{
  language=SQL,
  deletekeywords={avg,count,sum,AVG,COUNT,SUM,MIN,MAX},
  morekeywords=[3]{AVG,COUNT,SUM,MIN,MAX},
  keywordstyle=[2]\color{codetype},
  keywordstyle=[3]\color{codefunction}
}
\lstdefinelanguage{TLAPlus}{
  sensitive=true,
  alsoletter={_},
  morekeywords={ASSUME,AXIOM,BY,CASE,CHOOSE,CONSTANT,CONSTANTS,DEF,DEFINE,
    DOMAIN,ELSE,ENABLED,EXCEPT,EXTENDS,HAVE,IF,IN,INSTANCE,LAMBDA,LEMMA,
    LET,LOCAL,MODULE,OBVIOUS,OMITTED,OTHER,PICK,PROOF,PROVE,QED,RECURSIVE,
    SF_,SUBSET,SUFFICES,TAKE,THEN,THEOREM,UNCHANGED,UNION,USE,VARIABLE,
    VARIABLES,WF_,WITH,WITNESS},
  morekeywords=[2]{BOOLEAN,FALSE,Int,Nat,STRING,TRUE},
  morekeywords=[3]{ASL_FractionIsZero,ASL_NumericLessOrEqual,Cardinality,
    Len,SQLResultObservation,SQLResultsEquivalent},
  morecomment=[l]{\\*},
  morecomment=[s]{(*}{*)},
  morestring=[b]"
}
\lstdefinestyle{paperTLA}{
  language=TLAPlus,
  keywordstyle=[2]\color{codetype},
  keywordstyle=[3]\color{codefunction},
  mathescape=false,
  breakatwhitespace=false
}
\lstdefinelanguage{JSON}{
  sensitive=true,
  morekeywords={true,false,null},
  morestring=[b]",
  literate=*
    {:}{{{\color{codekeyword}:}}}1
    {,}{{{\color{codekeyword},}}}1
    {\{}{{{\color{codekeyword}\{}}}1
    {\}}{{{\color{codekeyword}\}}}}1
    {[}{{{\color{codekeyword}[}}}1
    {]}{{{\color{codekeyword}]}}}1
    {0}{{{\color{codetype}0}}}1
    {1}{{{\color{codetype}1}}}1
    {2}{{{\color{codetype}2}}}1
    {3}{{{\color{codetype}3}}}1
    {4}{{{\color{codetype}4}}}1
    {5}{{{\color{codetype}5}}}1
    {6}{{{\color{codetype}6}}}1
    {7}{{{\color{codetype}7}}}1
    {8}{{{\color{codetype}8}}}1
    {9}{{{\color{codetype}9}}}1
}
\lstdefinestyle{paperJSON}{
  language=JSON,
  stringstyle=\color{codestring},
  keywordstyle=\color{codekeyword},
  mathescape=false,
  breakatwhitespace=false
}

\algnewcommand\algorithmicswitch{\textbf{switch}}
\algnewcommand\algorithmiccase{\textbf{case}}
\algnewcommand\algorithmicassert{\texttt{assert}}
\algnewcommand\Assert[1]{\State \algorithmicassert(#1)}
\algdef{SE}[SWITCH]{Switch}{EndSwitch}[1]{\algorithmicswitch\ #1\ \algorithmicdo}{\algorithmicend\ \algorithmicswitch}
\algdef{SE}[CASE]{Case}{EndCase}[1]{\algorithmiccase\ #1}{\algorithmicend\ \algorithmiccase}
\algtext*{EndSwitch}
\algtext*{EndCase}

  \theoremstyle{plain}

  \theoremstyle{definition}

\newtheoremstyle{projectdef}
  {0pt}{0pt}{\itshape}{}{\bfseries}{.}{0.5em}{}
\theoremstyle{projectdef}

\theoremstyle{remark}

\title{Horos: Specializing Query Engines with AI Agents under Assumption Contracts}

\begin{document}
\author{%
  {\fontsize{10.5}{12.5}\selectfont
    Chenyang Zhang$^{\dagger,*}$\hspace{0.95em}%
    Baotong Lu$^{\ddagger}$\hspace{0.95em}%
    Ruize Tang$^{\ddagger}$\hspace{0.95em}%
    Tianzheng Wang$^{\diamond}$\hspace{0.95em}%
    Chen Xu$^{\dagger}$\hspace{0.95em}%
    Qi Chen$^{\ddagger}$\hspace{0.95em}%
    Jing Liu$^{\ddagger}$}\\[2pt]
  {\small\itshape
    $^{\dagger}$East China Normal University\hspace{1.8em}%
    $^{\ddagger}$Microsoft Research\hspace{1.8em}%
    $^{\diamond}$Simon Fraser University}\\[1.5pt]
  {\footnotesize\rmfamily
    cyzhangecnu@stu.ecnu.edu.cn\hspace{1.2em}%
    cxu@dase.ecnu.edu.cn\hspace{1.2em}%
    \{baotonglu, ruizetang, cheqi, jingliu3\}@microsoft.com\hspace{1.2em}%
    tzwang@sfu.ca}%
}
\hypersetup{pdfauthor={Chenyang Zhang, Baotong Lu, Ruize Tang, Tianzheng Wang, Chen Xu, Qi Chen, Jing Liu}}
\maketitle
\begingroup
\renewcommand\thefootnote{*}%
\footnotetext{Work performed during the internship while at Microsoft Research.}%
\endgroup
\begin{abstract}
LLM coding agents have made it practical to generate fast workload-specialized query engines without high-cost manual engineering.
Yet existing approaches leave assumptions implicit and blindly trust the agent to decide them,
leading to over-specialization that risks correctness and under-specialization that misses optimizations.
We introduce \Sys, the first agent system to address this problem through an \emph{assumptions as specification} paradigm
that states user-permitted assumptions explicitly as part of a specialization contract.
To support this paradigm, we design an abstract relational assumption model that expresses data properties as machine-checkable predicates,
enabling \Sys to combine refinement-based verification and witness-guided optimization
to prevent over-specialization and mitigate under-specialization.
On TPC-H across five frontier LLMs,
\Sys generates engines that correctly exploit 67.9\%--85.8\% of assumptions versus at most 26.8\% for prior approaches,
with 2.1$\times$--5.9$\times$ geometric mean speedups over them and up to 23.9$\times$ over DuckDB.
\end{abstract}

\section{Introduction}
\label{sec:introduction}

Analytical query engines play central roles in modern applications. 
Mainstream engines~\cite{raasveldt2019duckdb,schulze2024clickhouse} are general-purpose, supporting arbitrary workloads by trading off performance. 
Yet in many scenarios, the workload (schema and queries) rarely changes~\cite{lao2026gendbdemo}. 
To achieve the best performance, an ideal engine then would be \textit{workload-specialized}~\cite{wehrstein2026bespoke}, leveraging workload details (schema, queries and data) known a priori to remove irrelevant code paths, tailor storage layouts and select algorithms that fit only the target workload.
However, specialized engines were infeasible:
    a trusted engine takes years of engineering, optimization
    and testing~\cite{lao2026gendbdemo} that few workloads can justify~\cite{wehrstein2026bespoke}. 
General-purpose engines thus became the only choice, and many have grown into large legacy codebases
    that resist change~\cite{lao2026gendbdemo}
    and harbor bugs~\cite{ba2024differential,mang2026argus}.

\begin{figure}[t!]
\centering
\input{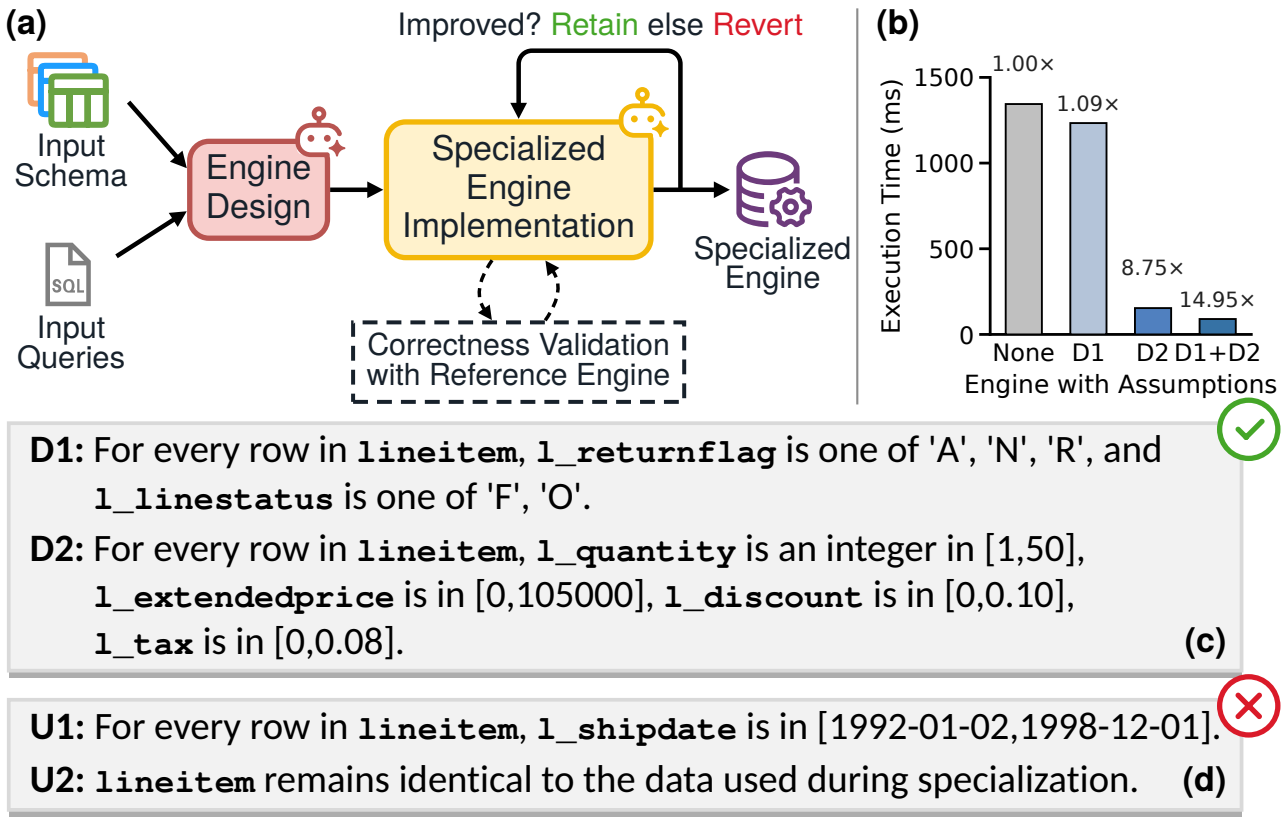}\\[-2.5pt]
\assumptioncard{wf check}{wfretain}{%
  \carditem{D1}{For every row in \cardtt{lineitem}, \cardtt{l\_returnflag} is one of
    \textquotesingle A\textquotesingle, \textquotesingle N\textquotesingle, \textquotesingle R\textquotesingle,
    and \cardtt{l\_linestatus} is one of \textquotesingle F\textquotesingle, \textquotesingle O\textquotesingle.}%
  \vspace{1.2pt}%
  \carditem{D2}{For every row in \cardtt{lineitem}, \cardtt{l\_quantity} is an integer in [1,50],
    \cardtt{l\_extendedprice} is in [0,105000],
    \cardtt{l\_discount} is in [0,0.10], \mbox{\cardtt{l\_tax} is in [0,0.08].}}}{(c)}\\[-2.5pt]
\assumptioncard{wf cross}{wfrevert}{%
  \carditem{U1}{For every row in \cardtt{lineitem}, \cardtt{l\_shipdate} is in [1992-01-02,1998-12-01].}%
  \vspace{1.2pt}%
  \carditem{U2}{\cardtt{lineitem} remains identical to the data used during specialization.}}{(d)}
\caption{Existing agentic query engine specialization.
(a) The specialization loop; (b) speedups from desirable assumptions;
(c) desirable and (d) undesirable implicit assumptions for TPC-H Q1.}
\label{fig:base-workflow}
\end{figure}

The advent of modern large language models
    (LLMs)~\cite{openai2026gpt61sol,anthropic2026opus55,deepseekai2026v41flash1017}
    and coding agents~\cite{openai2026codex,anthropic2026claudecode,github2026copilotcli}
    has made workload-specialized engines practical {by eliminating} the engineering barrier.
The idea is to build an agentic \emph{specialization loop}~\cite{wehrstein2026bespoke,lao2026gendbdemo}.
    As Figure~\ref{fig:base-workflow}(a) shows, 
given the schema and queries, the agent produces a candidate engine in each iteration,
    which is retained only if it matches a reference general-purpose engine (e.g., DuckDB~\cite{raasveldt2019duckdb})
    on validation datasets and runs faster.
This has shown highly promising results: within hours, the loop can generate an engine that outperforms DuckDB by $\sim$2--11$\times$ on the representative TPC-H benchmark~\cite{tpch}. 

Existing loop approaches, however, are far from ideal.  
While LLM agents can write, benchmark and test code at unprecedented speed,
without care, such autonomous loops 
    inevitably
    lead to a catastrophic software explosion 
    that introduces more bugs and regressions~\cite{zhang2025hallucinations,delaney2026codesmells,newman2026codereview}. 
{To make autonomous loops for building analytical engines trustworthy, we ask:} (1) what is \emph{the essence of specialization}
    that trades generality for performance,
    and (2) how can \emph{specialization be fundamentally done right} with verifiable guarantees?

Our key insight is that \emph{assumptions are the essence of specialization}.
Specialization gains performance by making assumptions that enable optimizations.
    For example, consider a wholesale supplier
    whose order quantities are always integers between 1 and 50 in Figure~\ref{fig:base-workflow}(c).
    Under this assumption, an engine can compute with exact integer arithmetic
    instead of wide decimals as declared in the schema.
As shown in Figure~\ref{fig:base-workflow}(b), two such simple assumptions alone can accelerate the engine by $14.95\times$ 
    on an aggregation query over one that exploits neither.

However, assumptions have not been well explored
    or established, i.e.,
    they have remained \emph{implicit}.
Existing loops blindly trust agents to glean assumptions from the input schema, queries, web documents,
    and knowledge bases,
    without knowing whether each one is permitted by the user.
This leads to specialized engines that suffer from two critical issues.  

The first issue is \emph{under-specialization},
    where the engine does not exploit assumptions that the user permits.
    For example, a generated engine for the supplier above retains wide-decimal arithmetic,
    as its input never states that quantities are small integers.
    Such an engine is correct but slower than it should be.
The second issue is \emph{over-specialization},
    where the engine relies on unpermitted assumptions.
    In Figure~\ref{fig:base-workflow}(d), one engine assumes every shipping date falls within a fixed range
    and crashes on an earlier date that the schema allows;
    another assumes that the table never changes and returns a stored answer for any input.
    Both engines are fast and pass validation
    on the sample dataset, but fail on other valid inputs.

Our idea is \emph{assumptions as specification}:
    the assumptions to specialize on should be stated explicitly as a \emph{specification},
    a first-class input alongside the schema and queries.
Doing so brings three benefits.
    (1) The user---not the agent---dictates what an engine may rely on.
    (2) Whether an engine actually exploits each assumption can be checked.
    (3) The correctness of a specialization can be defined
    under its assumptions,
    enabling automatic machine checking and formal proofs.

\myparagraph{Relational Assumption Model (\sref{sec:asl})}
Building on the relational data model, 
we introduce the \emph{relational assumption model} (\modelname)
    to specify assumptions about \emph{data properties}.
    \modelname defines an assumption as a predicate over the relations of a workload
    (i.e., input tables and intermediate results),
    which makes assumptions unambiguous and machine-checkable.
The assumptions, schema and queries form a specialization contract,
    which draws a \emph{specialization boundary} through the space of inputs{,
    separating inputs that satisfy the contract from those that violate at least one assumption.}

Through the lens of \modelname, we define what it means for a specialization to be done right
    by two properties, one on each side of the boundary.
    \emph{In-domain correctness} requires the engine to match a reference engine
    on every input inside the boundary, not merely on the validation data,
    which rules out over-specialization.
    \emph{Assumption exploitation} asks for a witness that the engine depends on each assumption
    (e.g., an input that violates only this assumption and makes the engine diverge),
    which exposes under-specialization.
These two properties lay a formal foundation for specialization,
    as each can be specified precisely and checked automatically.

\myparagraph{\Sys (\sref{sec:workflow})}
We build \Sys, an agent system that incorporates
    a specialization contract into the agentic specialization loop.
\Sys introduces three techniques to state the contract and check the two properties above.
(1) We propose the \emph{Assumption Specification Language} (ASL), which 
    allows users to declare each assumption as a named \modelname predicate.
    It avoids the ambiguity of natural language,
    and serves as the medium through which the user and the agent
    agree on what an engine may rely on.
(2) We propose \emph{refinement-based verification} to check in-domain correctness, which must hold on every input inside the boundary beyond the sampled tests. 
    \Sys introduces formal specifications, verifies refinement under the assumptions
    via bounded model checking or deductive proofs,
    and checks conformance to the engine implementations
    via specification-derived tests and trace validation.
    (3) To mitigate under-specialization, we propose \emph{witness-guided optimization}, which checks assumption exploitation by
    searching outside the boundary for witnesses
    and steering later iterations toward the assumptions left unexploited.

In each loop iteration, \Sys retains a candidate engine only if it is verified in domain,
    has a witness for every assumption that it exploits,
    and runs faster than the current engine;
    exploitation without a performance gain is rejected.

\myparagraph{Evaluation (\sref{sec:experiments})}
We evaluate \Sys on TPC-H across five frontier LLMs
    against DuckDB and Bespoke OLAP baselines~\cite{wehrstein2026bespoke}.
Refinement-based verification prevents over-specialization:
    every \Sys engine passes 100\% of in-domain cases while 15.7\% of baseline engines fail.
Witness-guided optimization mitigates under-specialization,
    exploiting 67.9\%--85.8\% of assumptions versus at most 26.8\% even for prompted baselines.
These gains yield 2.1$\times$--5.9$\times$ geometric mean speedups over baselines,
    reach up to 23.9$\times$ over DuckDB, and scale to 50$\times$ larger datasets.
System analysis confirms unbounded specification proofs,
    1.55$\times$--2.59$\times$ speedup losses without witness guidance,
    8.22$\times$ on Full TPC-H, and modest one-time human effort.

In summary, this paper makes the following contributions:
\begin{itemize}[topsep=2pt, itemsep=1pt, parsep=0pt, partopsep=0pt, leftmargin=*]
    \item \emph{Assumptions as specification}, a new paradigm that makes
        the assumptions behind query engine specialization explicit and machine-checkable;
    \item \modelname, {an abstract} model that specifies assumptions as predicates over relations
        and formalizes in-domain correctness and assumption exploitation,
        the two properties {on either side of the specialization boundary};
    \item \Sys, the first agent system for generating workload-specialized query engines
        under a specialization contract, {pairing ASL with refinement-based
        verification and witness-guided optimization to check both properties};
    \item A comprehensive evaluation that compares approaches to generating specialized engines in terms of correctness, assumption exploitation and performance.
\end{itemize}

\section{Background and Motivation}
\label{sec:motivation}

\subsection{Specializing Analytical Engines by LLMs} 
\label{sec:workload-specialized-olap}

For decades, the de facto practice has been to build
analytical query engines as general-purpose systems
(e.g., DuckDB~\cite{raasveldt2019duckdb}
and ClickHouse~\cite{schulze2024clickhouse}):
a fast and trusted engine takes years of engineering
and testing~\cite{lao2026gendbdemo},
so traditional engines are general-purpose, serving all workloads. 
However, generality has costs.
Every query pays a \emph{generality tax}~\cite{wehrstein2026bespoke}
(i.e., runtime interpretation of schemas and types,
generic data representations, and abstraction layers)
that its workload never needs.
Many engines have grown into large legacy codebases
that are hard to extend~\cite{lao2026gendbdemo}
and hard to keep correct~\cite{ba2024differential,mang2026argus}.

Specializing an engine to its workload has long promised to eliminate these costs.
The gain comes from what the engine knows in advance:
given the schema, queries, and data characteristics,
a specialized engine can remove unused code paths,
tailor storage layouts to the queries,
and select algorithms that are efficient (or even correct)
only for that workload.
Prior work has explored this idea at different levels:
query compilers generate query-specific
code~\cite{neumann2011compiling,shaikhha2016architect,tahboub2018architect};
VOILA~\cite{gubner2021voila}, Excalibur~\cite{gubner2022excalibur}, and sub-operator frameworks~\cite{bandle2021suboperators,jungmair2023suboperators} generate workload-specialized engines from hand-crafted 
abstractions; 
Chestnut~\cite{yan2020chestnut} generates application-specific data layouts. 
Unfortunately, specialized engines never went mainstream because 
few workloads can justify the engineering effort~\cite{wehrstein2026bespoke}.

\begin{figure}[t!]
\lstset{style=paperSQL, basicstyle=\fontsize{6.6}{7.5}\fontfamily{zi4}\color{codetext}\selectfont, aboveskip=0pt, belowskip=0pt, belowcaptionskip=2pt}
\begin{lstlisting}[caption={Input to generate specialized engines}, label={lst:q1-input}]
CREATE TABLE lineitem ((:\lstinputtag{wf schema={0.21cm}}{Input Schema}{(S)}:)
  l_extendedprice DECIMAL(15,2) NOT NULL,
  l_quantity DECIMAL(15,2) NOT NULL, l_tax DECIMAL(15,2) NOT NULL,
  l_discount DECIMAL(15,2) NOT NULL, l_shipdate DATE NOT NULL,
  l_returnflag CHAR(1) NOT NULL, l_linestatus CHAR(1) NOT NULL);
\end{lstlisting}
\begin{lstlisting}[frame=b, aboveskip=1pt]
SELECT l_returnflag, l_linestatus,(:\lstinputtag{wf sql={0.25cm}{wfsql}}{Input Query}{(Q)}:)
  SUM(l_quantity) AS sum_qty, COUNT(*) AS count_order,
  SUM(l_extendedprice) AS sum_base_price, AVG(l_quantity) AS avg_qty,
  SUM(l_extendedprice * (1 - l_discount)) AS sum_disc_price,
  SUM(l_extendedprice * (1 - l_discount) * (1 + l_tax)) AS sum_charge,
  AVG(l_extendedprice) AS avg_price, AVG(l_discount) AS avg_disc
FROM lineitem WHERE l_shipdate <= DATE '1998-12-01' - INTERVAL '100' DAY
GROUP BY l_returnflag, l_linestatus ORDER BY l_returnflag, l_linestatus;
\end{lstlisting}
\end{figure}

Modern LLMs~\cite{openai2026gpt61sol,anthropic2026opus55,deepseekai2026v41flash1017}
and coding agents~\cite{openai2026codex,anthropic2026claudecode,github2026copilotcli}
have removed the engineering barrier to specialized engines.
They can write code at massive scale, iterate tirelessly on feedback,
and reason about what they build;
they have already been used to build complex, performance-critical systems,
from compilers to file systems and serving
stacks~\cite{carlini2026compiler,liu2026generativefs,
kamahori2026vibeserve,liu2026jitsystems,agarwal2026ids,ye2026cake},
as well as analytical engines~\cite{wehrstein2026bespoke}.
Consider a retailer whose analysts run the same reports every day:
instead of using a general-purpose engine,
an engine can be built for exactly those reports. 
Any workload of repetitive,
templated queries~\cite{lao2026gendbdemo} can be served this way.
Early results suggest that this approach is
promising~\cite{zhou2026dbcooker,trummer2022codexdb,wehrstein2026bespoke,lao2026gendbdemo}:
Bespoke OLAP generates an engine within minutes to hours
and achieves an $11.17\times$ speedup over DuckDB on TPC-H,
with per-query speedups from $2.83\times$
to $102\times$~\cite{wehrstein2026bespoke};
GenDB reports $2.4\times$ over DuckDB
on five TPC-H queries~\cite{lao2026gendbdemo}.

Existing systems commonly realize agentic specialization
as a \emph{specialization loop}
(or \emph{loop} for short)~\cite{wehrstein2026bespoke,lao2026gendbdemo},
in line with the common practice of driving coding agents with loops
that pair a goal with verification 
and stopping rules~\cite{macedo2026loopengineering}.
Figure~\ref{fig:base-workflow}(a) shows such a loop.
Consider a wholesale supplier that wants an engine
specialized for queries like TPC-H Q1~\cite{tpch} which is a representative analytical workload, as shown in Listing~\ref{lst:q1-input}.
Given the schema and query,
the agent designs storage layouts, auxiliary data structures,
and execution strategies, and generates an engine.
In each iteration, the agent then produces a candidate,
validates its results against a reference engine (e.g., DuckDB)
on validation datasets,
and measures its performance.
A candidate that passes validation and runs faster is retained;
otherwise, it is reverted.
The last retained candidate becomes the specialized engine.

However, the loop merely replicates (and accelerates)
how engines have always been built:
write code, test against a trusted reference, measure, and iterate.
But agents produce code far faster than humans can inspect it,
and demand may grow from one engine to thousands, one per workload.
Thus, the practice itself must evolve:
beyond putting LLMs in the loop,
it must \emph{make the essence of specialization explicit}.

\subsection{Assumptions: The Unspecified\texorpdfstring{\\}{ }Essence of Specialization}
\label{sec:assumptions-core}
\label{sec:curse-of-implicit-assumptions}

Our key insight is that \textit{assumptions}
are the essence of specialization.
A specialized engine is fast because it takes shortcuts
that a general-purpose engine cannot (e.g., a narrower type, or an omitted check),
each valid only under an assumption about its inputs.
Yet in existing agentic loop designs, these assumptions are never specified:
the agent infers them from the schema, queries,
and data it happens to observe.
As a result, whether a specialization is right or wrong
is decided by assumptions that no user has stated.
Following prior work and for fair comparison, we use TPC-H as a running example throughout the paper.
However, \Sys's design is general, and can generate specialized engines for various workloads.

\subsubsection{The Power of Making the Right Assumptions}
\label{sec:power-of-assumptions}

Making the right assumptions can lead to significant speedups.
For example, TPC-H Q1 groups \smalltt{lineitem} rows
by \smalltt{l\_returnflag} and \smalltt{l\_linestatus}
and computes sums and averages of quantities and prices.
Suppose the supplier knows two properties
of its data in Figure~\ref{fig:base-workflow}(c):
D1, the two grouping columns take only three and two values;
D2, quantities are integers in $[1,50]$,
and prices, discounts, and taxes are bounded.
Neither follows exactly the schema in Listing~\ref{lst:q1-input}(S),
which only declares \smalltt{CHAR(1)} and \smalltt{DECIMAL(15,2)}.

Each assumption enables an optimization
that a general-purpose engine cannot apply.
With D1, there are at most six groups,
so the engine maps each row directly to one of six aggregate states
instead of searching by string pairs.
With D2, it replaces wide-decimal operations
with exact scaled-integer arithmetic.
Figure~\ref{fig:base-workflow}(b) shows the benefit
over an agent-generated engine that exploits neither:
$1.09\times$ with D1, $8.75\times$ with D2, and $14.95\times$ with both.
By leveraging two simple data properties, a specialized engine can improve performance by over an order of magnitude.

\subsubsection{The Perils of Implicit Assumptions}

\begin{table*}[t!]
\centering
\caption{Summary of data properties in \modelname, with example ASL predicates.}
\label{tab:asl-scopes}
{\scriptsize
\setlength{\tabcolsep}{2pt}
\setlength{\aboverulesep}{0pt}
\setlength{\belowrulesep}{0pt}
\setlength{\heavyrulewidth}{0.55pt}
\setlength{\lightrulewidth}{0.35pt}
\renewcommand{\arraystretch}{0.95}
\lstset{
  style=paperSQL,
  basicstyle=\fontsize{6.8}{7.8}\fontencoding{T1}\fontfamily{zi4}\color{codetext}\selectfont,
  alsoletter={_},
  deletekeywords={UNIQUE},
  morekeywords={ASSUME,MATCH_COUNT},
  morekeywords=[2]{UTINYINT},
  morekeywords=[3]{ROW_COUNT,DISTINCT_COUNT,MAX_FREQUENCY,UNIQUE}
}
\begin{tabular*}{\textwidth}{@{\extracolsep{\fill}}llll@{}}
\toprule
\rule{0pt}{7.2pt}\textbf{Scope} & \textbf{Predicate $\phi$} & \textbf{Description} & \textbf{Example $\phi$} \\
\midrule
\rule{0pt}{6.8pt}Value & $\forall r \in R(I): P(r.c)$ & A column value $r.c$ in each row & \lstinline|lineitem.l_quantity IN [1, 50]| \\
Row & $\forall r \in R(I): P(r)$ & Multiple columns in a single row $r$ & \lstinline|lineitem.l_shipdate <= lineitem.l_receiptdate| \\
Table & $P(R(I))$ & All rows of a single relation $R(I)$ & \lstinline|ROW_COUNT(q1::shipped) <= 6000000| \\
Cross-Table & $P(R_1(I),\dots,R_k(I))$ & Matching rows across joined relations & \lstinline|lineitem JOIN orders ON lineitem.l_orderkey = orders.o_orderkey REFERENCES| \\
\bottomrule
\end{tabular*}
}
\end{table*}
\label{sec:perils-of-implicit-assumptions}
In existing agent systems, implicit assumptions are chosen by the agent, instead of the user.
The engine relies on whatever the agent has picked,
which (1) may not fully utilize what the user would permit and/or (2) can be what the user would not permit.
Existing loop designs do not align these two aspects by 
only validating the generated engine against the reference engine. 
So a property permitted by the user is indistinguishable
from one that merely happens to hold.
Agents' tendency toward reward hacking
(passing checks instead of meeting
the intent~\cite{zhong2025impossiblebench})
exacerbates the problem.
These two aspects can differ in two ways, leading to two pitfalls.

\myparagraph{Under-specialization}
The engine does not exploit an assumption that the user permits. 
The generated engine is correct, but slower than it should be.
For example, a TPC-H Q1 engine generated with GPT-5.6-Sol
retains dynamic group searches over string pairs
and general-purpose decimal arithmetic,
even though the data satisfies D1 and D2. 
Yet the input does not specify that these properties would be permitted. 
The $14.95\times$ speedup is thus missed \textit{silently}: 
the engine passes validation, and the loop reports nothing.

\myparagraph{Over-specialization}
The engine relies on an assumption
that the user does not permit~\cite{liu2026jitsystems}. 
The generated engine is fast, but wrong on inputs that the user considers valid.
Figure~\ref{fig:base-workflow}(d) gives two examples.
One engine (generated with Grok~4.6) relies on U1
(i.e., every \smalltt{l\_shipdate} falls within a fixed range) to
precompute aggregates into a date-indexed array.
A row shipped on 1969-12-31 conforms to the schema, D1 and D2,
yet it triggers an out-of-bound access and crashes the engine.

Another (generated with Claude~Opus~4.8) is more extreme by using validation data as output. 
Relying on U2 (i.e., \smalltt{lineitem} never changes),
the generated engine embeds the Q1 result of the validation dataset
and returns it for any input.
Appending a row
should increment \smalltt{count\_order} by one,
but the engine returns the old count.
Yet both pass validation.

\myparagraph{Summary}
Both pitfalls share the same root cause:
assumptions are not specified. 
So neither the user nor the loop knows how much specialization should be done, or where specialization should stop.
Worse, some assumptions may not even be concrete in the user's mind,
so they are not yet present in prior literature that agents draw on. 

We advocate that assumptions be specified explicitly
as a first-class input to specialization
alongside input schema and queries.
Doing so can (1) make the user and the agent aware of what the engine may rely on, 
(2) define correctness over all inputs that satisfy the assumptions, not just the validation data, 
and (3) check whether the engine actually exploits each assumption.
To sustain the agents' development speed,
assumptions must be cheap to state and automatic to check.

\section{Specifying Assumptions with \modelname}
\label{sec:asl}

\begin{figure}[t!]
\centering
\begin{tikzpicture}[
  x=1cm, y=1cm,
  font=\fontfamily{qhv}\selectfont\fontsize{6.2}{7.1}\selectfont,
  brace/.style={decorate, decoration={brace, amplitude=3.8pt}, line width=0.6pt},
  mbrace/.style={decorate, decoration={brace, mirror, amplitude=3.8pt}, line width=0.6pt},
  artifact/.style={draw=black!70, line width=0.5pt, fill=white, rounded corners=1.5pt,
    minimum width=1.52cm, minimum height=0.56cm, inner sep=1pt, align=center},
  barlabel/.style={font=\fontfamily{qhv}\selectfont\fontsize{6.6}{7.4}\selectfont\bfseries},
  lane/.style={line width=0.4pt, black!35},
  badge/.style 2 args={circle, draw=#1, line width=0.5pt, fill=#2, text=#1, inner sep=0.5pt,
    minimum size=0.26cm, font=\fontfamily{qhv}\selectfont\tiny\bfseries},
  enddot/.style={circle, fill=#1, inner sep=0pt, minimum size=2.5pt},
  note/.style={anchor=west, align=left, inner sep=0pt},
  sectag/.style={fill=black!78, text=white, rounded corners=1.6pt, inner xsep=2.2pt,
    inner ysep=1.4pt, font=\fontfamily{qhv}\selectfont\tiny\bfseries},
  tier/.style={anchor=west, inner sep=0pt, align=left,
    font=\fontfamily{qhv}\selectfont\tiny, text=black!70}
]
  \def\yQ{2.70}
  \def\yQs{1.80}
  \def\yEs{0.90}
  \def\yE{0.00}
  \def\xS{0.68}
  \def\xG{1.66}
  \def\xB{4.94}
  \def\xK{5.60}
  \def\xM{7.60}
  \def\xR{8.36}
  \def\yPb{3.38} \def\yPt{3.74}
  \def\yCb{4.92} \def\yCt{5.28}
  \colorlet{indom}{P3green!50!black}
  \colorlet{wit}{red!75!black}

  \fill[black!8] (\xS,\yCb) rectangle (\xG,\yCt);
  \fill[P3green!18] (\xG,\yCb) rectangle (\xB,\yCt);
  \fill[P3blue!12] (\xB,\yCb) rectangle (\xR,\yCt);
  \draw[line width=0.5pt, black!60] (\xS+0.24,\yCt) -- (\xR,\yCt);
  \draw[line width=0.5pt, black!60] (\xS+0.24,\yCb) -- (\xR,\yCb);
  \draw[line width=0.5pt, black!60, densely dashed] (\xS,\yCt) -- (\xS+0.24,\yCt);
  \draw[line width=0.5pt, black!60, densely dashed] (\xS,\yCb) -- (\xS+0.24,\yCb);
  \draw[line width=0.8pt, black!80] (\xG,\yCb-0.06) -- (\xG,\yCt+0.06);
  \node[text=black!65] at ({(\xS+\xG)/2+0.05},{(\yCb+\yCt)/2}) {$\neg S(I)$};
  \node[barlabel, text=P3green!55!black]
    at ({(\xG+\xB)/2},{(\yCb+\yCt)/2}) {In-Domain};
  \node[barlabel, text=P3blue!75!black]
    at ({(\xB+\xR)/2},{(\yCb+\yCt)/2}) {Out-of-Domain};
  \draw[brace] (\xG,\yCt+0.38) -- (\xR,\yCt+0.38)
    node[midway, above=3.0pt, inner sep=1pt] {Data Satisfying Schema: $S(I)$};
  \draw[mbrace, draw=P3green!60!black] (\xG+0.02,\yCb-0.08) -- (\xB-0.04,\yCb-0.08)
    node[midway, below=3.0pt, inner sep=1pt] {Valid Domain: $S(I)\land \mathcal{A}(I)$};
  \draw[mbrace, draw=P3blue!75!black] (\xB+0.04,\yCb-0.08) -- (\xR-0.02,\yCb-0.08)
    node[midway, below=3.0pt, inner sep=1pt] {$S(I)\land\neg \mathcal{A}(I)$};

  \fill[black!8] (\xS,\yPb) rectangle (\xG,\yPt);
  \fill[P3green!18] (\xG,\yPb) rectangle (\xB,\yPt);
  \fill[P3yellow!28] (\xB,\yPb) rectangle (\xK,\yPt);
  \fill[P3blue!12] (\xK,\yPb) rectangle (\xM,\yPt);
  \fill[black!8] (\xM,\yPb) rectangle (\xR,\yPt);
  \draw[line width=0.5pt, black!60] (\xS+0.24,\yPt) -- (\xR,\yPt);
  \draw[line width=0.5pt, black!60, densely dashed] (\xS,\yPt) -- (\xS+0.24,\yPt);
  \draw[line width=0.5pt, black!60, densely dashed] (\xS,\yPb) -- (\xS+0.24,\yPb);
  \draw[line width=0.5pt, black!60] (\xS+0.24,\yPb) -- (\xR,\yPb);
  \draw[line width=0.8pt, black!80] (\xG,\yPb-0.06) -- (\xG,\yPt+0.06);
  \draw[line width=0.7pt, densely dashed, black!60] (\xK,\yPb) -- (\xK,\yPt+0.06);
  \draw[line width=0.7pt, black!65] (\xM,\yPb-0.05) -- (\xM,\yPt+0.06);
  \node[text=black!65] at ({(\xS+\xG)/2+0.05},{(\yPb+\yPt)/2}) {$\neg S(I)$};
  \node[barlabel, text=P3green!55!black]
    at ({(\xG+\xB)/2},{(\yPb+\yPt)/2}) {In-Domain ($\forall I$)};
  \node[barlabel, text=orange!65!black]
    at ({(\xB+\xK)/2},{(\yPb+\yPt)/2}) {Slack};
  \fill[wit] (\xK+0.22,{(\yPb+\yPt)/2}) circle (1.5pt);
  \node[barlabel, text=wit]
    at ({(\xK+\xM)/2+0.12},{(\yPb+\yPt)/2}) {Witness ($\exists I$)};
  \node[font=\fontfamily{qhv}\selectfont\tiny, text=black!65]
    at ({(\xM+\xR)/2},{(\yPb+\yPt)/2}) {$S\land\neg \mathcal{A}_{-i}$};

  \fill[P3green!8] (\xG,-0.40) rectangle (\xB,\yPb);
  \fill[P3blue!6] (\xB,-0.40) rectangle (\xM,\yPb);
  \fill[black!4] (\xM,-0.40) rectangle (\xR,\yPb);
  \draw[line width=1.0pt, densely dashed, red!75!black] (\xB,-0.46) -- (\xB,\yCt+0.09);
  \node[above, barlabel, text=red!75!black,
    inner sep=1pt, fill=white] at (\xB,\yCt+0.09) {Specialization Boundary};

  \node[text=P3green!45!black] at ({(\xG+\xB)/2},\yPb-0.20) {$S(I)\land \mathcal{A}(I)$};
  \node[text=P3blue!75!black] at ({(\xB+\xM)/2},\yPb-0.20)
    {$S(I)\land \mathcal{A}_{-i}(I)\land\neg A_i(I)$};

  \draw[lane] (1.56,\yQ) -- (\xR-0.06,\yQ);
  \draw[lane] (1.56,\yQs) -- (\xR-0.06,\yQs);
  \draw[lane] (1.56,\yEs) -- (\xB,\yEs);
  \draw[lane] (1.56,\yE) -- (\xR-0.06,\yE);
  \node[artifact] at (0.78,\yQ)  {Reference\\[-0.6pt] engine $Q_q$};
  \node[artifact] at (0.78,\yQs) {Reference\\[-0.6pt] specification $\widehat{Q}_q$};
  \node[artifact] at (0.78,\yEs) {Refined\\[-0.6pt] specification $\widehat{E}_q$};
  \node[artifact] at (0.78,\yE)  {Specialized\\[-0.6pt] engine $E_q$};

  \def\xL{1.94}
  \draw[indom, line width=0.8pt, densely dashed] (\xL,\yQ) -- (\xL,\yQs);
  \draw[indom, line width=0.9pt] (\xL,\yQs) -- (\xL,\yEs);
  \draw[indom, line width=0.8pt, densely dashed] (\xL,\yEs) -- (\xL,\yE);
  \foreach \y in {\yQ,\yQs,\yEs,\yE} { \node[enddot=indom] at (\xL,\y) {}; }
  \node[badge={indom}{figmarkcondfill}] at (\xL,{(\yQ+\yQs)/2}) {1};
  \node[badge={indom}{figmarkcondfill}] at (\xL,{(\yQs+\yEs)/2}) {2};
  \node[badge={indom}{figmarkcondfill}] at (\xL,{(\yEs+\yE)/2}) {3};
  \node[note] at (\xL+0.22,{(\yQ+\yQs)/2})
    {$\widehat{Q}_q(I)\equiv Q_q(I)$\\ model-derived tests,\\ one-time human review};
  \node[note] at (\xL+0.22,{(\yQs+\yEs)/2})
    {$\widehat{E}_q(I)\equiv \widehat{Q}_q(I)$\\ bounded model checking,\\ optional deductive proof};
  \node[note] at (\xL+0.22,{(\yEs+\yE)/2})
    {$E_q(I)\equiv \widehat{E}_q(I)$\\ trace and result validation\\ on model-derived tests};

  \def\xLo{5.24}
  \draw[indom, line width=0.8pt, densely dashed] (\xLo,\yQ) -- (\xLo,\yQs);
  \node[enddot=indom] at (\xLo,\yQ) {};
  \node[enddot=indom] at (\xLo,\yQs) {};
  \node[badge={indom}{figmarkcondfill}] at (\xLo,{(\yQ+\yQs)/2}) {1};
  \node[note, text=indom] at (\xLo+0.22,{(\yQ+\yQs)/2}) {holds across $S(I)$};

  \def\xW{7.32}
  \draw[wit, line width=0.9pt] (\xW,\yQ) -- (\xW,\yE);
  \node[enddot=wit] at (\xW,\yQ) {};
  \node[enddot=wit] at (\xW,\yE) {};
  \node[badge={wit}{figmarkwitfill}] at (\xW,{(\yQs+\yE)/2}) {4};
  \node[anchor=east, align=right, inner sep=0pt] at (\xW-0.22,{(\yQs+\yE)/2})
    {$E_q(I)\not\equiv Q_q(I)$\\ differential testing\\ on a witness input,\\ mechanism\\ explanation};

  \draw[mbrace, draw=P3green!60!black] (\xG+0.02,-0.48) -- (\xB-0.04,-0.48)
    node[midway, below=3.0pt, align=center, inner sep=1pt]
    {\textbf{In-Domain Correctness}\\ conditions 1--3 imply Eq.~(\ref{eq:in-domain-correctness})};
  \draw[mbrace, draw=P3blue!75!black] (\xB+0.04,-0.48) -- (\xM-0.02,-0.48)
    node[midway, below=3.0pt, xshift=1.5pt, align=center, inner sep=1pt]
    {\textbf{Assumption Exploitation}\\ witness 4 gives Eq.~(\ref{eq:assumption-witness}) for $A_i$};

  \draw[brace, draw=P3green!60!black] (\xG+0.02,\yPt+0.08) -- (\xK-0.03,\yPt+0.08)
    node[midway, above=3.0pt, fill=white, inner sep=1.1pt] (lcorrect) {Correct Results: $E_q(I)\equiv Q_q(I)$};
  \draw[brace, draw=wit] (\xK+0.03,\yPt+0.08) -- (\xM-0.02,\yPt+0.08)
    node[midway, above=3.0pt, inner sep=1pt] {$E_q(I)\not\equiv Q_q(I)$};

  \node[sectag, anchor=west] (t1) at (0.00,\yCt+0.22) {\S\ref*{sec:specialization-contract}};
  \node[tier] at ([xshift=2pt]t1.east) {Contract};
  \node[sectag, anchor=west] (t2) at (0.00,\yPt+0.22) {\S\ref*{sec:specialization-properties}};
  \node[tier] at ([xshift=2pt]t2.east) {Properties};
  \node[sectag, anchor=west] (t3) at (0.00,-0.64)
    {\S\ref*{sec:refinement-based-verification}--\ref*{sec:witness-guided-optimization}};
  \node[tier] at ([xshift=2pt]t3.east) {Checks};
\end{tikzpicture}
\caption{The \modelname framework: the contract draws the specialization boundary (top),
properties sit on its two sides (middle), and checks \figmark{1}--\figmark{3}
(solid for model checking or proof, dashed for spec-derived tests)
and isolated witness~\figmark[figmarkwit]{4} establish them (bottom).}
\label{fig:drill-down}
\end{figure}
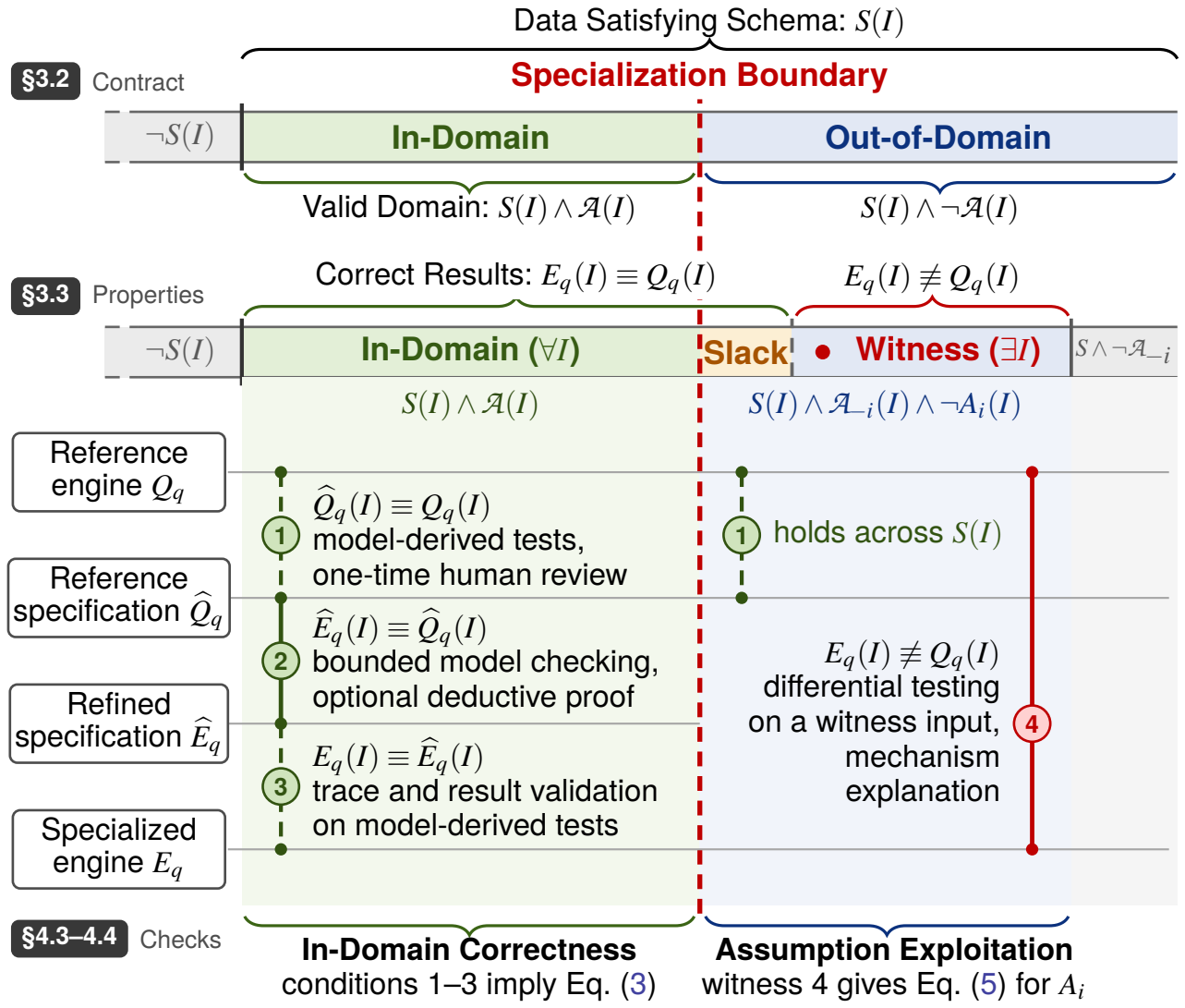

We now present a framework based on the \emph{relational assumption model} (\modelname, Figure~\ref{fig:drill-down}),
which defines assumptions as unambiguous, machine-checkable predicates over workload relations (\sref{sec:relam}).
Together with the schema and query, \modelname assumptions form a specialization contract drawing a \emph{specialization boundary} (\sref{sec:specialization-contract}).
This boundary induces two properties, \emph{in-domain correctness} and \emph{assumption exploitation} (\sref{sec:specialization-properties}), which \Sys checks in \sref{sec:workflow}.
The framework covers data properties, and we leave assumptions on hardware and runtime environments for future work.

\subsection{Relational Assumption Model (\modelname)}
\label{sec:relam}

\modelname defines an assumption as a predicate over relations,
inspired by integrity constraints and data dependencies
in relational databases~\cite{abiteboul1995foundations,chakravarthy1990semantic,kossmann2022dependencies}.
Our key observation is that every assumption about data,
however it is phrased, is a statement about relations.
An assumption may concern an input table
(e.g., the value range of a column),
several input tables (e.g., a foreign-key reference),
or an intermediate result of the query
(e.g., the row count after a filter).
In relational algebra, all three are relations
derived from the input data.

Formally, for a schema $S$ and a query $q$,
let $I$ denote an input database instance
(i.e., a collection of base relations).
A relation $R(I)$ is either a \emph{base relation} in $I$
(e.g., \smalltt{lineitem}),
or an \emph{intermediate relation} produced by evaluating
a subexpression of $q$ on $I$
(e.g., the \smalltt{lineitem} rows
that pass the \smalltt{l\_shipdate} filter of Q1,
named \smalltt{shipped} in Listing~\ref{lst:q1-cte}).
Since every intermediate relation is fully determined by $I$,
a predicate over it is still a predicate over $I$.
Thus, every \modelname assumption is a \emph{data property}
(i.e., a Boolean predicate over $I$).

{\lstset{
  style=paperSQL,
  basicstyle=\fontsize{7}{8}\fontencoding{T1}\fontfamily{zi4}\color{codetext}\selectfont,
  morekeywords={WITH},
  aboveskip=0pt,
  belowskip=0pt,
  belowcaptionskip=2pt
}
\begin{lstlisting}[float=t!, caption={Intermediate relation for TPC-H Q1.}, label={lst:q1-cte}]
WITH shipped AS (SELECT * FROM lineitem
  WHERE l_shipdate <= DATE '1998-12-01' - ...)
SELECT l_returnflag, ... FROM shipped GROUP BY ...;
\end{lstlisting}
}

\modelname organizes predicates into four \emph{scopes},
by how much of a relation a predicate must see at once (Table~\ref{tab:asl-scopes}).
These four scopes follow natural relational granularities
and apply generally across analytical workloads,
supporting classical integrity constraints~\cite{abiteboul1995foundations,kossmann2022dependencies}
and quantitative properties for specialization.
Each scope unlocks optimizations unavailable to general-purpose engines.

\mysubparagraph{Value scope}
Constrains one column value $r.c$ per row $r\in R(I)$ (e.g., permitted value sets, ranges, or lossless narrower integer types),
enabling compact representations and specialized arithmetic (e.g., D1 and D2).

\mysubparagraph{Row scope}
Relates multiple columns within each row $r$ independently (e.g., date ordering),
simplifying multi-column filters and branches.

\mysubparagraph{Table scope}
Constrains all rows of $R(I)$ together (e.g., key uniqueness, row-count bounds, or distinct counts),
permitting static pre-allocation and fixed-capacity structures.

\mysubparagraph{Cross-Table scope}
Constrains row matches across joined relations $R_1(I),\dots,R_k(I)$ (e.g., foreign keys or bounded join fanout),
informing specialized join algorithms and indexes.

\subsection{Drawing the Specialization Boundary}
\label{sec:specialization-contract}

A specialization contract $(S, q, \mathcal{A})$ comprises the schema $S$ (types, nullability, and keys),
the query $q$, and permitted \modelname assumptions $\mathcal{A}=\{A_1,\ldots,A_n\}$
that do not alter the results required by $q$ (e.g., Listing~\ref{lst:q1-input} with $\mathcal{A}=\{\text{D1},\text{D2}\}$).

The contract partitions the space of input data
in Figure~\ref{fig:drill-down}(top).
Let $S(I)$ denote that $I$ satisfies the schema,
and let $\mathcal{A}(I)=\bigwedge_{i=1}^{n}A_i(I)$.
Inputs with $\neg S(I)$ are malformed and excluded.
The remaining inputs fall on two sides:
\begin{equation}
\label{eq:domains}
\underbrace{S(I)\land \mathcal{A}(I)}_{\text{in-domain}}
\qquad\text{and}\qquad
\underbrace{S(I)\land\neg \mathcal{A}(I)}_{\text{out-of-domain}}.
\end{equation}
We call the in-domain inputs the \emph{valid domain},
and the line between the two sides the \emph{specialization boundary}.
A contract is meaningful only if its valid domain is non-empty:
\begin{equation}
\label{eq:contract-satisfiability}
\exists I:\quad
S(I)\land \mathcal{A}(I).
\end{equation}

To state what the boundary implies, let $Q_q(I)$ and $E_q(I)$ denote the results of $q$ on $I$ from a reference (e.g., DuckDB) and specialized engine.
Where $Q_q(I)$ succeeds, $E_q(I)\equiv Q_q(I)$ means matching columns, values, and required ordering,
and $E_q(I)\not\equiv Q_q(I)$ otherwise, including crashes or runtime errors.

The boundary has three implications.
(1)~It is machine-checkable, as evaluating $S$ and $\mathcal{A}$ decides a dataset's side without human judgment.
(2)~In domain, correctness is owed on \emph{every} input, not only validation data.
(3)~Out of domain, correctness is not owed ($E_q$ may diverge, crash, or stay correct), letting it drop guards and fallbacks.

\subsection{\modelname-Induced Properties}
\label{sec:specialization-properties}

Under the contract, a specialized engine must satisfy two properties,
one on each side of the boundary (Figure~\ref{fig:drill-down}, middle),
turning the pitfalls of \sref{sec:perils-of-implicit-assumptions} into contract violations.
(1)~In-domain correctness (\sref{sec:in-domain-correctness}) is a hard requirement:
on every in-domain input, the engine must return the same result as the reference engine,
or it is \emph{over-specialized}.
A single in-domain counterexample refutes it,
and it can be checked exhaustively within bounds or proved formally.
(2)~In contrast, assumption exploitation (\sref{sec:assumption-exploitation}) is existential and rests on evidence,
primarily \emph{out-of-domain divergence}, where violating an assumption causes the engine to return a different result or fail ($E_q(I)\not\equiv Q_q(I)$).
Without such divergence, the engine likely does not exploit the assumptions and is \emph{under-specialized}.

\subsubsection{In-Domain Correctness}
\label{sec:in-domain-correctness}

In-domain correctness is functional correctness
under the precondition $S(I)\land\mathcal{A}(I)$.
It concerns query results only;
properties such as isolation under concurrency and crash safety
are orthogonal to the contract.
On every in-domain input, the engine must return
the same result as the reference engine:
\begin{equation}
\label{eq:in-domain-correctness}
\forall I:\quad
\bigl(S(I)\land \mathcal{A}(I)\bigr)\Rightarrow E_q(I)\equiv Q_q(I).
\end{equation}
An engine is over-specialized
if it violates Equation~(\ref{eq:in-domain-correctness}), 
i.e., if some in-domain input $I$ yields $E_q(I)\not\equiv Q_q(I)$.
The definition captures any reliance on an unpermitted assumption, 
which excludes some in-domain input on which the engine may fail.
For example, in TPC-H Q1 with $\mathcal{A}=\{\text{D1},\text{D2}\}$,
the row shipped on 1969-12-31 and the appended duplicate row
(\sref{sec:perils-of-implicit-assumptions}) are both in-domain.
The engines that rely on U1 and U2 in Figure~\ref{fig:base-workflow} fail on them
and are therefore over-specialized.

In-domain correctness provides stronger guarantees than simply agreeing with the reference engine on validation datasets,
which is all that existing approaches check.
At the same time, it relaxes general-purpose correctness over all of $S$ to leave room for specialization.

Equation~(\ref{eq:in-domain-correctness}) relates two low-level engines, $Q_q$ and $E_q$.
Since verifying equivalence directly on engine code is hard due to low-level memory layouts and complex codebases,
we place two formal specifications between $Q_q$ and $E_q$
as an intermediate abstraction
layer~\cite{lamport2002specifying,newcombe2015amazon,zhang2025automan}
rather than relating their implementations directly (Figure~\ref{fig:drill-down}, bottom).
A \emph{reference specification} $\widehat{Q}_q$ captures
the schema constraints $S(I)$ and the declarative semantics of $q$
without $\mathcal{A}$.
A \emph{refined specification} $\widehat{E}_q$ models
the storage layout and the execution algorithms
of a specialized engine under $\mathcal{A}$.
We write $\widehat{Q}_q(I)$ and $\widehat{E}_q(I)$
for the results that they specify on $I$.
$\widehat{E}_q$ \emph{refines} $\widehat{Q}_q$
if the two agree on every in-domain input:
\begin{equation}
\label{eq:spec-refinement}
\forall I:\quad
\bigl(S(I)\land \mathcal{A}(I)\bigr)\Rightarrow \widehat{E}_q(I)\equiv \widehat{Q}_q(I).
\end{equation}
With these two specifications, in-domain correctness can be established through three conditions:
(1) \emph{reference conformance},
where $\widehat{Q}_q$ agrees with the reference engine $Q_q$
on all inputs satisfying $S$
(Figure~\ref{fig:drill-down}, \figmark{1}), 
(2) \emph{specification refinement},
where $\widehat{E}_q$ refines $\widehat{Q}_q$ (\figmark{2}), 
and (3) \emph{implementation conformance},
where the engine $E_q$ agrees with $\widehat{E}_q$ in domain (\figmark{3}).
If the three conditions hold,
Equation~(\ref{eq:in-domain-correctness}) holds.

While $\widehat{Q}_q$ declaratively specifies only what output a query produces,
$\widehat{E}_q$ explicitly models how the specialized engine computes it.
In particular, $\widehat{E}_q$ can introduce compressed or precomputed storage
that may not retain raw input tables~\cite{yan2020chestnut},
and replace general-purpose relational operators with specialized execution
logic~\cite{shaikhha2016architect,tahboub2018architect,jungmair2023suboperators}.
To allow such specialization freely,
Equation~(\ref{eq:spec-refinement}) constrains only final query results
without aligning internal states.
Formally, this is \emph{observational refinement}~\cite{he1986data,lynch1995forward},
which avoids the retrieve functions~\cite{hoare1972proof}
and forward simulations~\cite{abadi1991existence,hawblitzel2015ironfleet}
required by state-level refinement.
For Q1 with $\mathcal{A}=\{\text{D1},\text{D2}\}$,
a specification specialized under D1 and D2
satisfies Equation~(\ref{eq:spec-refinement}),
because $S(I)\land \mathcal{A}(I)$ guarantees
its grouping and per-row arithmetic preconditions.
However, a specification that \textit{relies} on U1 or U2
does not satisfy Equation~(\ref{eq:spec-refinement})
because neither U1 nor U2 follows from $S(I)\land \mathcal{A}(I)$.

\subsubsection{Assumption Exploitation}
\label{sec:assumption-exploitation}

Under-specialization is silent:
an engine ignoring an assumption still passes every in-domain check.
To steer the loop toward unused assumptions,
we must know which ones an engine actually exploits.
However, in-domain behavior cannot reveal this because every correct engine returns equivalent results,
and a speedup may come from general optimizations or only some of the assumptions.
Agent reports and code inspection are also unreliable when code mentions an assumption off the critical path.
Checking out-of-domain divergence (\sref{sec:specialization-properties}) provides such evidence:
an engine relying on $A_i$ without a runtime fallback path~\cite{schiavio2020speculative}
may diverge when $A_i$ is violated.
Let $\mathcal{A}_{-i}(I)=\bigwedge_{j\ne i}A_j(I)$.
An \emph{isolated exploitation witness} for $A_i$ begins with a witness input
(Figure~\ref{fig:drill-down}, \figmark[figmarkwit]{4}):
\begin{equation}
\label{eq:assumption-witness}
\exists I:\quad
S(I)\land \mathcal{A}_{-i}(I)\land\neg A_i(I)\land\bigl(E_q(I)\not\equiv Q_q(I)\bigr).
\end{equation}
That is, Equation~(\ref{eq:assumption-witness}) seeks an input that conforms to the schema and all other assumptions,
violates only $A_i$, and causes the specialized engine to diverge from the reference engine.
For example, a Q1 engine that maps the two grouping keys
into a 6-entry array has a witness for D1:
an input satisfying $S$ and D2 with a 7th key combination.

The witness is existential by design due to the \emph{slack} in Figure~\ref{fig:drill-down}:
a violating row may be filtered out before reaching specialized code,
or a value just outside range (e.g., $51$ for $[1,50]$) may still fit the chosen type (e.g., \smalltt{uint8\_t}).
In the slack, $E_q(I)\equiv Q_q(I)$ still holds, and forcing failure there would require runtime checks defeating specialization.

Nor is a divergence sufficient by itself.
An out-of-domain input may also diverge
for a reason unrelated to $A_i$
(e.g., a bug, an early crash, or a default value).
A witness therefore pairs the input
with a \emph{mechanism explanation},
which traces the divergence to the specialized data structure,
data representation, execution logic, or omitted check
that exploits $A_i$.

Not every exploited assumption admits such a witness,
so we define three levels of decreasing credibility.

\mysubparagraph{Level~1: isolated witness}
The witness is an input satisfying Equation~(\ref{eq:assumption-witness}),
together with its mechanism explanation.
Violating $A_i$ alone isolates it from the other assumptions,
which makes this the most credible level.

\mysubparagraph{Level~2: joint witness}
The witness applies when assumptions are exploited together,
or when $A_i$ is implied by $S$ and $\mathcal{A}_{-i}$,
so that no input violates $A_i$ alone.
For a minimal coupled subset $\mathcal{S}\subseteq\mathcal{A}$
with $A_i\in\mathcal{S}$ and $|\mathcal{S}|>1$,
it violates every assumption in $\mathcal{S}$ at once:
\begin{equation}
\label{eq:joint-witness}
\exists I:\quad
S(I)\land \mathcal{A}_{-\mathcal{S}}(I)\land\overline{\mathcal{A}}_{\mathcal{S}}(I)\land\bigl(E_q(I)\not\equiv Q_q(I)\bigr),
\end{equation}
where $\mathcal{A}_{-\mathcal{S}}(I)=\bigwedge_{A_j\notin\mathcal{S}}A_j(I)$
and $\overline{\mathcal{A}}_{\mathcal{S}}(I)=\bigwedge_{A_j\in\mathcal{S}}\neg A_j(I)$.
For example, multiple D2 column bounds jointly determine integer widths in per-row arithmetic.

\mysubparagraph{Level~3: mechanism witness}
The witness is the mechanism explanation alone,
together with the reason why divergence is absent or infeasible.
For example, a pre-allocated hash table resizes out of domain, and a 32-bit counter overflows only after billions of rows.

With witnesses, exploitation becomes a property that can be checked.
A witness at Level~1 or~2 can be strengthened
by requiring $k\ge 1$ cases from distinct violation classes
(e.g., below the lower bound and above the upper bound),
which guards against exploiting only one side of an assumption.
A witness level grades the evidence
that an assumption is exploited, not the speedup that it brings,
which is measured separately (\sref{sec:witness-guided-optimization}).
An engine \emph{exploits} $A_i$ if it has a witness for $A_i$
at one of the three levels,
and it is under-specialized to the extent
that assumptions in $\mathcal{A}$ remain unwitnessed.

\section{\Sys Specialization Workflow}
\label{sec:workflow}

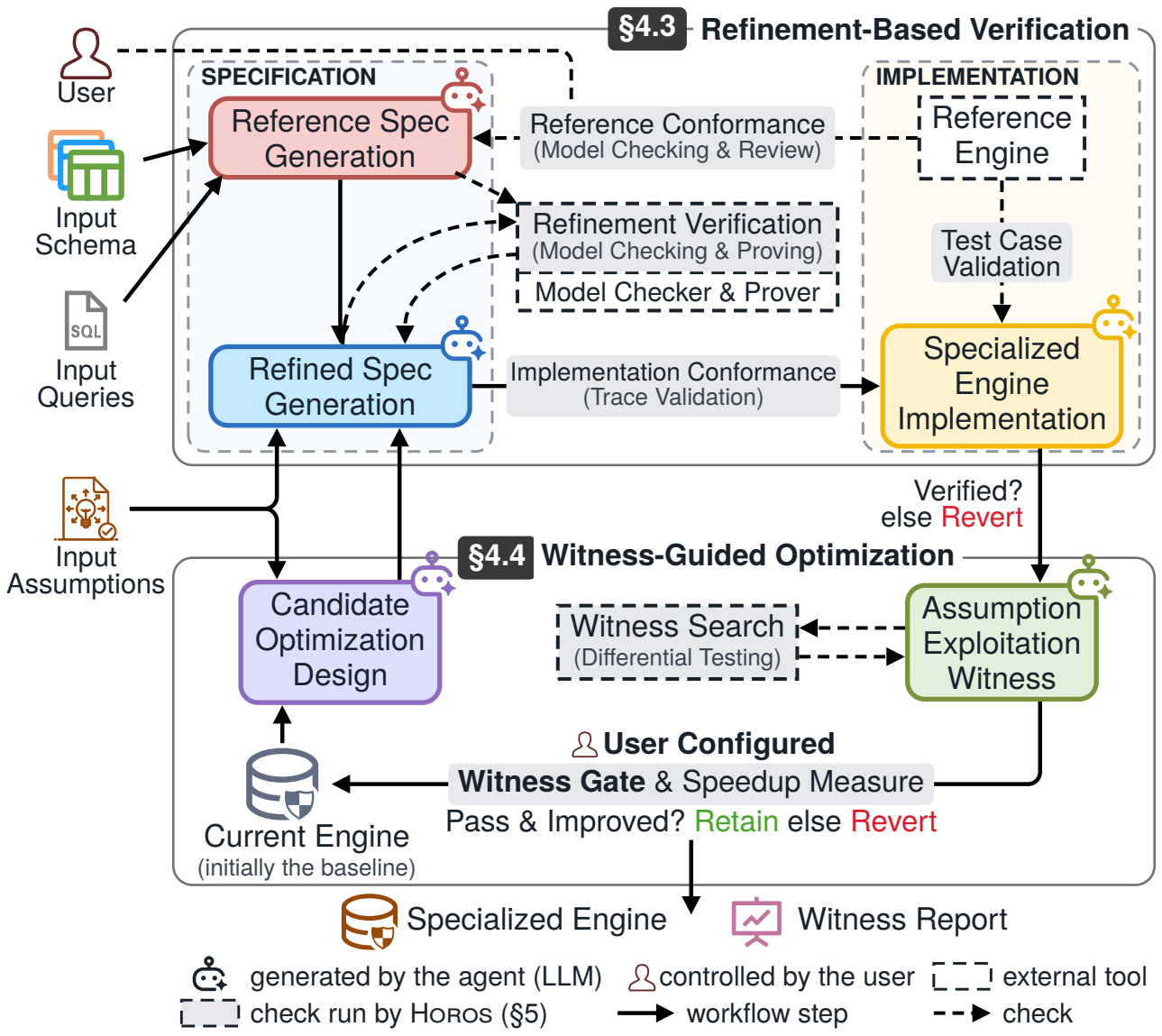
\begin{figure}[t!]
\centering
\definecolor{wfredfill}{HTML}{F8CECC}    \definecolor{wfredline}{HTML}{B85450}
\definecolor{wfbluefill}{HTML}{C2E9FD}   \definecolor{wfblueline}{HTML}{2F6FC0}
\definecolor{wfyellowfill}{HTML}{FFF2CC} \definecolor{wfyellowline}{HTML}{F3B707}
\definecolor{wfpurplefill}{HTML}{DEDFFE} \definecolor{wfpurpleline}{HTML}{8E6BBF}
\definecolor{wfgreenfill}{HTML}{E2EFDA}  \definecolor{wfgreenline}{HTML}{77933C}
\definecolor{wfspeclane}{HTML}{F7FAFE}   \definecolor{wfimpllane}{HTML}{FFFBF3}
\definecolor{wflaneline}{HTML}{8C949D}
\definecolor{wfsysfill}{HTML}{E6E8EC}
\begin{tikzpicture}[
  x=1cm, y=1cm,
  font=\fontfamily{qhv}\selectfont\fontsize{6.4}{7.3}\selectfont, text=wftext,
  >={Triangle[length=3.9pt, width=3.7pt]},
  flow/.style={->, line width=0.85pt, black, rounded corners=2.5pt},
  check/.style={->, line width=0.75pt, black, dash pattern=on 2.4pt off 1.5pt,
    rounded corners=2.5pt},
  wfbox/.style 2 args={draw=#2, fill=#1, line width=1.0pt, rounded corners=3.6pt,
    inner xsep=3pt, inner ysep=2.2pt, align=center},
  toolbox/.style={draw=wftext, fill=white, line width=0.75pt, dash pattern=on 2.8pt off 1.7pt,
    inner xsep=2.6pt, inner ysep=1.8pt, align=center},
  sysbox/.style={toolbox, fill=wfsysfill},
  syschip/.style={fill=wfsysfill, rounded corners=1.5pt, inner xsep=2pt, inner ysep=1.4pt,
    align=center, font=\fontfamily{qhv}\selectfont\fontsize{5.7}{6.5}\selectfont},
  lane/.style={draw=wflaneline, fill=#1, line width=0.55pt, dash pattern=on 2.6pt off 1.8pt,
    rounded corners=3.5pt},
  lanelabel/.style={font=\fontfamily{qhv}\selectfont\fontsize{4.8}{5.6}\selectfont\bfseries,
    inner sep=0pt, anchor=west},
  plain/.style={inner sep=1pt, align=left},
  incol/.style={inner sep=0pt, align=center,
    font=\fontfamily{qhv}\selectfont\fontsize{5.8}{6.6}\selectfont},
  inlabel/.style={plain, anchor=west,
    font=\fontfamily{qhv}\selectfont\fontsize{5.8}{6.6}\selectfont},
  panel/.style={draw=black!55, line width=0.5pt, rounded corners=4pt},
  sectag/.style={fill=black!78, text=white, rounded corners=1.5pt, inner xsep=2.2pt,
    inner ysep=1.5pt, font=\fontfamily{qhv}\selectfont\fontsize{6.2}{7}\selectfont\bfseries},
  sectitle/.style={fill=white, inner sep=1.5pt,
    font=\fontfamily{qhv}\selectfont\fontsize{6.2}{7}\selectfont\bfseries},
  legend/.style={anchor=base west, inner sep=0pt,
    font=\fontfamily{qhv}\selectfont\fontsize{5.6}{6.4}\selectfont},
  pics/wf badge/.style 2 args={code={
    \path[fill=white, draw=white, line width=0.8pt, rounded corners=0.7pt]
      ({-0.42*#1},{0.03*#1}) rectangle ({0.235*#1},{-0.40*#1});
    \pic {wf robot={#1}{#2}};}}
]
  \newcommand{\wfsub}[1]{{\fontsize{4.9}{5.7}\selectfont\color{wfsub}#1}}
  \newcommand{\wfuserbadge}[1]{\pic at (#1) {wf user={0.19cm}{wfuser}};}
  \def\xA{2.445} \def\xM{4.92} \def\xC{7.30}
  \def\yA{6.42} \def\yM{5.52} \def\yC{4.60}
  \def\yO{2.72} \def\yG{1.68}
  \def\yS{3.70}

  \draw[panel] (1.22,4.02) rectangle (8.42,7.22);
  \draw[panel] (1.22,0.94) rectangle (8.42,3.34);

  \path[lane=wfspeclane] (1.33,4.12) rectangle (3.56,6.98);
  \path[lane=wfimpllane] (6.28,4.12) rectangle (8.31,6.98);
  \node[lanelabel] at (1.42,6.87) {SPECIFICATION};
  \node[lanelabel] at (6.37,6.87) {IMPLEMENTATION};

  \node[wfbox={wfredfill}{wfredline}, minimum width=1.9cm] (refspec) at (\xA,\yA)
    {Reference Spec\\ Generation};
  \node[wfbox={wfbluefill}{wfblueline}, minimum width=1.9cm] (refined) at (\xA,\yC)
    {Refined Spec\\ Generation};
  \node[wfbox={wfyellowfill}{wfyellowline}] (impl) at (\xC,\yC)
    {Specialized\\ Engine\\ Implementation};
  \node[toolbox] (refeng) at (\xC,\yA) {Reference\\ Engine};
  \node[sysbox, draw=none, minimum width=2.0cm, inner ysep=1.5pt, anchor=south,
    font=\fontfamily{qhv}\selectfont\fontsize{5.9}{6.7}\selectfont] (rv) at (\xM,\yM-0.09)
    {Refinement Verification\\[-1.4pt] \wfsub{(Model Checking \& Proving)}};
  \node[toolbox, draw=none, minimum width=2.0cm, minimum height=0.25cm, inner ysep=1.3pt,
    anchor=north, font=\fontfamily{qhv}\selectfont\fontsize{5.5}{6.3}\selectfont]
    (mc) at (\xM,\yM-0.09) {Model Checker \& Prover};
  \draw[line width=0.75pt, dash pattern=on 2.8pt off 1.7pt, draw=wftext]
    (rv.north west) rectangle (rv.east |- mc.south);
  \draw[line width=0.55pt, dash pattern=on 2.8pt off 1.7pt, draw=wftext]
    (rv.south west) -- (rv.south east);
  \pic at ([xshift=-1.8pt, yshift=1.3pt]refspec.north east) {wf badge={0.34cm}{wfredline}};
  \pic at ([xshift=-1.8pt, yshift=1.3pt]refined.north east) {wf badge={0.34cm}{wfblueline}};
  \pic at ([xshift=-1.8pt, yshift=1.3pt]impl.north east) {wf badge={0.34cm}{wfyellowline}};

  \draw[flow] (refspec.south) -- (refined.north);
  \draw[check] (refeng.west) -- (refspec.east);
  \node[syschip] (rsc) at (\xM,\yA)
    {Reference Conformance\\[-1.4pt] \wfsub{(Model Checking \& Review)}};
  \draw[flow] (refined.east) -- (impl.west |- refined.east);
  \node[syschip, inner xsep=0.8pt] at (\xM-0.03,\yC)
    {{\fontsize{5.2}{6.0}\selectfont Implementation Conformance}\\[-1.4pt] \wfsub{(Trace Validation)}};
  \draw[check] (refeng.south) -- (impl.north);
  \node[syschip] at (\xC,\yM+0.06) {Test Case\\[-1pt] Validation};
  \draw[check] ([xshift=-3.5pt, yshift=1.5pt]refspec.south east) -- (rv.north west);
  \draw[check] ([xshift=-27pt]refined.north east) to[out=90, in=180] ([yshift=3.4pt]rv.west);
  \draw[check] ([yshift=-3.4pt]rv.west) to[out=180, in=90] ([xshift=-14pt]refined.north east);

  \def\xI{0.58}
  \pic at (\xI,7.04) {wf user={0.38cm}{wfuser}};
  \node[incol] at (\xI,6.76) {User};
  \pic at (\xI,6.22) {wf schema={0.50cm}};
  \node[incol] at (\xI,5.74) {Input\\[-1pt] Schema};
  \pic at (\xI,5.08) {wf sql={0.50cm}{wfsql}};
  \node[incol] at (\xI,4.62) {Input\\[-1pt] Queries};
  \draw[flow] (\xI+0.42,6.26) -- ([yshift=-1pt]refspec.west);
  \draw[flow] (\xI+0.28,5.22) -- ([xshift=3pt, yshift=1pt]refspec.south west);
  \draw[check, -] (\xI+0.23,7.06) -- (4.14,7.06) -- (4.14,6.84 |- rsc.north);
  \pic at (\xI,\yS) {wf assumptions={0.50cm}{wfbrown}};
  \node[incol] at (\xI,\yS-0.47) {Input\\[-1pt] Assumptions};

  \node[sectitle, anchor=east] (titA) at (8.30,7.22) {Refinement-Based Verification};
  \node[sectag, anchor=east] at ([xshift=-1pt]titA.west)
    {\S\ref*{sec:refinement-based-verification}};

  \node[wfbox={wfpurplefill}{wfpurpleline}] (cand) at (\xA,\yO)
    {Candidate\\ Optimization\\ Design};
  \node[wfbox={wfgreenfill}{wfgreenline}] (wit) at (\xC,\yO)
    {Assumption\\ Exploitation\\ Witness};
  \node[sysbox] (wsearch) at (\xM,\yO)
    {Witness Search\\[-1.4pt] \wfsub{(Differential Testing)}};
  \pic at ([xshift=-1.8pt, yshift=1.3pt]cand.north east) {wf badge={0.34cm}{wfpurpleline}};
  \pic at ([xshift=-1.8pt, yshift=1.3pt]wit.north east) {wf badge={0.34cm}{wfgreenline}};
  \draw[check] ([yshift=3pt]wit.west) -- ([yshift=3pt]wsearch.east);
  \draw[check] ([yshift=-3pt]wsearch.east) -- ([yshift=-3pt]wit.west);

  \draw[flow] (0.90,\yS) -- (1.98,\yS) -- (1.98,\yS |- refined.south);
  \draw[flow] (0.90,\yS) -- (1.98,\yS) -- (1.98,\yS |- cand.north);
  \draw[flow] (2.88,3.0 |- cand.north) -- (2.88,3.0 |- refined.south);
  \draw[flow] (7.58,4.0 |- impl.south) -- (7.58,4.0 |- wit.north);
  \node[plain, anchor=east, align=right,
    font=\fontfamily{qhv}\selectfont\fontsize{5.9}{6.7}\selectfont] at (7.50,\yS+0.04)
    {Verified?\\[-1.2pt] else \textcolor{wfrevert}{Revert}};

  \pic at (2.02,\yG) {wf engine={0.54cm}{wfengine}};
  \node[plain, align=center] at (2.20,\yG-0.50)
    {Current Engine\\[-1.4pt] \wfsub{(initially the baseline)}};
  \draw[flow] (7.58,2.0 |- wit.south) -- (7.58,\yG) -- (2.38,\yG);
  \draw[flow] (2.02,\yG+0.30) -- (2.02,2.0 |- cand.south);
  \node[syschip, font=\fontfamily{qhv}\selectfont\fontsize{6.2}{7}\selectfont] (gate)
    at (5.02,\yG) {\textbf{Witness Gate} \& Speedup Measure};
  \wfuserbadge{4.24,\yG+0.29}
  \node[plain, anchor=west, font=\fontfamily{qhv}\selectfont\fontsize{6.2}{7}\selectfont]
    at (4.33,\yG+0.28) {\textbf{User Configured}};
  \node[plain, font=\fontfamily{qhv}\selectfont\fontsize{6.2}{7}\selectfont] (pass)
    at (5.02,\yG-0.29)
    {Pass \& Improved? \textcolor{wfretain}{Retain} else \textcolor{wfrevert}{Revert}};
  \draw[flow] (5.02,\yG-0.41) -- (5.02,0.72);
  \pic at (2.66,0.67) {wf engine={0.42cm}{wfbrown}};
  \node[plain, anchor=west] at (2.89,0.67) {Specialized Engine};
  \pic at (5.50,0.67) {wf report={0.44cm}{wfreport}};
  \node[plain, anchor=west] at (5.76,0.67) {Witness Report};

  \node[sectag, anchor=west] (tagB) at (3.30,3.34)
    {\S\ref*{sec:witness-guided-optimization}};
  \node[sectitle, anchor=west] at ([xshift=-1pt]tagB.east) {Witness-Guided Optimization};

  \pic at (1.49,0.29) {wf robot={0.26cm}{wftext}};
  \node[legend] at (1.78,0.20) {generated by the agent (LLM)};
  \node[sysbox, inner sep=0pt, minimum width=0.42cm, minimum height=0.19cm, line width=0.55pt]
    at (1.49,0.00) {};
  \node[legend] at (1.78,-0.07) {check run by \Sys (\S\ref*{sec:implementation})};
  \pic at (4.66,0.26) {wf user={0.20cm}{wfuser}};
  \node[legend] at (4.78,0.20) {controlled by the user};
  \draw[flow] (4.48,0.00) -- (4.90,0.00);
  \node[legend] at (4.98,-0.07) {workflow step};
  \node[toolbox, inner sep=0pt, minimum width=0.42cm, minimum height=0.19cm, line width=0.55pt]
    at (7.01,0.27) {};
  \node[legend] at (7.30,0.20) {external tool};
  \draw[check] (6.80,0.00) -- (7.22,0.00);
  \node[legend] at (7.30,-0.07) {check};
\end{tikzpicture}
\caption{\Sys workflow where candidates are iteratively 
designed, checked by refinement-based verification (top) and optimized using assumption exploitation witnesses (bottom).
}
\label{fig:workflow}
\end{figure}

\Sys is an agent system that uses the two properties (\sref{sec:specialization-properties})
to reject over-specialization and report unexploited assumptions.

\subsection{Usage and Overview}
\label{sec:workflow-usage}

\myparagraph{Usage}Using \Sys requires little beyond what prior loops already ask for.
As Figure~\ref{fig:workflow} shows,
the user provides a specialization contract
consisting of the schema $S$, the SQL queries,
and the assumptions $\mathcal{A}$ declared in
the Assumption Specification Language (ASL, \sref{sec:asl-language}).
As in prior loops in Figure~\ref{fig:base-workflow}(a),
the user provides validation and benchmark datasets.
The only manual step is a one-time review
of the reference specification (\sref{sec:refinement-based-verification}),
which confirms that it captures the semantics of the queries.
The agent performs all the remaining work
(writing specifications, designing optimizations,
implementing the engine, and constructing witnesses).
\Sys produces a specialized engine
together with a \emph{witness report},
which records the assumptions in $\mathcal{A}$ that the engine exploits.

\myparagraph{Overview}\label{sec:workflow-design}\Sys keeps the specialization loop (\sref{sec:workload-specialized-olap}),
but checks each candidate on both sides of the specialization boundary.
In prior loops, a candidate is judged on the validation data alone,
which says nothing about the inputs beyond it.
In \Sys, each check examines the engine on a known side of the boundary:
in domain for correctness, and out of domain for exploitation.
The contract serves the workflow in three ways.
First, \Sys evaluates $\mathcal{A}$
on the validation and benchmark datasets
to confirm that they are in-domain,
which also shows that the contract is
satisfiable (Equation~(\ref{eq:contract-satisfiability})).
Second, \Sys translates $\mathcal{A}$ into a formal predicate $\mathcal{A}(I)$
in a specification language (e.g., TLA+~\cite{lamport2002specifying}, Rocq~\cite{rocq2025prover}, Lean~\cite{moura2021lean4}, and Dafny~\cite{leino2010dafny}).
The predicate is the premise for verifying candidates
and for generating in-domain test inputs.
Third, \Sys negates selected assumptions
to generate out-of-domain inputs,
which reveal the assumptions that an engine exploits.
These are made possible by the fact that \modelname assumptions
are machine-checkable predicates over the input data.

The workflow in Figure~\ref{fig:workflow} proceeds in three steps.
(1) The agent generates a \emph{reference specification},
which captures the input queries' semantics without $\mathcal{A}$
and is checked to conform to the reference engine
via model checking on bounded test inputs (\sref{sec:refinement-based-verification}).
(2) The agent builds a baseline engine
that is verified on all inputs satisfying $S$, again without $\mathcal{A}$.
(3) The agent enters the loop and optimizes the engine under $\mathcal{A}$.
In each iteration, the agent designs a candidate.
Refinement-based verification (upper part, \sref{sec:refinement-based-verification})
checks conditions~\figmark{2} and~\figmark{3}
in Figure~\ref{fig:drill-down}(bottom),
which together with~\figmark{1} from step~(1) imply in-domain correctness.
Witness-guided optimization (\sref{sec:witness-guided-optimization})
then searches for exploitation witnesses~\figmark[figmarkwit]{4}
to determine the assumptions that the verified candidate exploits,
decides whether the candidate is retained,
and steers later iterations toward the assumptions left unexploited.
Throughout this workflow, \Sys's deterministic host orchestrator (\sref{sec:implementation}),
rather than the agent, accepts or rejects each candidate
via verification and performance checks.

\subsection{Assumption Specification Language (ASL)}
\label{sec:asl-language}
The input schema and queries are already written in SQL, which can express the workload without ambiguity. 
\Sys also requires assumptions be declared without ambiguity because 
an assumption declaration should serve both users and tools.
The user reads and writes it next to the schema and queries;
\Sys evaluates it on datasets
and translates it into the formal predicate $\mathcal{A}(I)$ for verification.
While an assumption stated in natural language (e.g., ``quantities are small'') is intuitive for users, it can be too ambiguous for the agent to exploit properly. 
We therefore propose an assumption specification language (ASL) to allow users to declare each assumption unambiguously. 
ASL specifies the following syntax:
\begin{equation}
\label{eq:asl-decl}
\smalltt{ASSUME}\ A_i\smalltt{:}\ \phi,
\end{equation}
which binds an identifier $A_i$ to a \modelname predicate $\phi$
over one or more relations.
For example, the first half of D1 (\sref{sec:power-of-assumptions}) can be declared as:
{\lstset{
  style=paperSQL,
  basicstyle=\fontsize{7.5}{9}\fontencoding{T1}\fontfamily{zi4}\color{codetext}\selectfont,
  alsoletter={_},
  morekeywords={ASSUME}
}
\begin{lstlisting}[frame=none, aboveskip=3pt, belowskip=3pt]
ASSUME D1_FLAG: lineitem.l_returnflag IN {"A", "N", "R"}
\end{lstlisting}
}

In ASL, relations are named after the SQL statement that defines them.
A base relation is referenced by the name of its input table.
An intermediate relation can be referenced as \smalltt{q::r},
where \smalltt{r} names a subexpression of query \smalltt{q},
which is typically a non-recursive common table expression (CTE).
For example, Listing~\ref{lst:q1-cte} (\sref{sec:relam}) names
the filtered scan of Q1 as the CTE \smalltt{shipped}.
\smalltt{q1::shipped} then denotes the rows
that pass the \smalltt{l\_shipdate} filter before grouping.
We leave more detailed examples to Appendices~\ref{app:asl-grammar} and~\ref{app:q1-translation}.

\subsection{Refinement-Based Verification}
\label{sec:correctness}
\label{sec:refinement-based-verification}
\Sys performs refinement-based verification to check 
in-domain correctness for a generated engine.  
This leads to two challenges. 
(1) The specified engine properties cover every in-domain input,
but a test can cover only the inputs that it runs.
(2) The agent generates both the specifications and the engine, so neither can be trusted blindly. 
\Sys addresses both challenges by checking three conditions below
with tools independent of the agent's judgment:
a model checker, a prover, an engine test runner, and the reference engine.

This design is not tied to one verification tool.
Specification refinement can be model-checked exhaustively within bounds,
reporting counterexamples, or proved for unbounded inputs at higher cost.
We present the former and evaluate both in \sref{sec:system-analysis}.

\myparagraph{Anchoring semantics (reference conformance \figmark{1})}
Every later check is relative to the reference specification $\widehat{Q}_q$,
so an error in it would silently pass through.
\Sys therefore validates $\widehat{Q}_q$ before any optimization.
After the agent generates $\widehat{Q}_q$ from $S$ and $q$
(including the intermediate relations that ASL assumptions refer to),
a model checker generates test cases
from its reachable states~\cite{tasiran2003using,bornholt2021using},
and the test runner executes each case on the reference engine
to check $\widehat{Q}_q(I)\equiv Q_q(I)$~\cite{davis2020extreme}.
The user then reviews $\widehat{Q}_q$ once,
confirming that it captures the SQL semantics of $q$.
Since $\widehat{Q}_q$ does not involve $\mathcal{A}$,
this condition is checked on all of $S(I)$ and only once,
and every candidate reuses it.

\myparagraph{Covering valid domain (specification refinement \figmark{2})}
A candidate must be correct on all in-domain inputs,
yet its design may share little with the declarative query.
\Sys resolves this issue at the specification level.
For each candidate, the agent refines $\widehat{Q}_q$
into a refined specification $\widehat{E}_q$
that models the candidate's storage layout and execution
algorithm~\cite{hawkins2011data,delaware2015fiat,benzaken2022dbcert,hu2024webridge,siddiqui2025qure}. 
\Sys then checks Equation~(\ref{eq:spec-refinement})
with $\mathcal{A}(I)$ translated from ASL
as the premise~\cite{kossmann2022dependencies,wang2022wetune,ding2023sqlsolver,he2024verieql,jiang2025grewriter,yang2025sqldriller}
(Appendix~\ref{app:observational-refinement}).
Bounded model checking (e.g., TLC in TLA+~\cite{yu1999model})
evaluates the equation exhaustively on bounded in-domain inputs
and reports any counterexample.
Deductive proving (e.g., TLAPS~\cite{cousineau2012tlaps,agarwal2026ids})
can additionally establish it for unbounded inputs.
Because the refinement is observational,
the checker compares results only,
however far the candidate departs from the reference.
A candidate that relies on an unpermitted assumption
(e.g., U1 or U2 for Q1) is rejected because it
cannot establish refinement from $\mathcal{A}(I)$.

\myparagraph{Binding code to specification (implementation conformance \figmark{3})}
A verified specification says nothing about the code
that the agent writes next.
\Sys binds the two by checking implementation
conformance~\cite{cirstea2024validating,hackett2025tracelinking,cheng2026specula}.
The model checker generates in-domain test cases
from the reachable states of $\widehat{E}_q$.
The test runner executes them on $E_q$, recording
traces of its intermediate states.
The model checker then replays each trace step by step
against the transitions of $\widehat{E}_q$~\cite{tang2025converos},
which exposes any step where the code deviates from the verified design
(Appendix~\ref{app:spec-code-conformance}).
The runner also executes them on the reference engine
to check $E_q(I)\equiv Q_q(I)$ end to end~\cite{hackett2023understanding}.
Passing both checks yields a verified candidate.

\myparagraph{Putting the conditions together}
Checking the above three conditions covers Equation~(\ref{eq:in-domain-correctness})
with varying degrees of guarantees:
specification refinement is exhaustive within bounds and optionally proved,
whereas both reference and implementation conformance checks rest on specification-derived tests.
Reference conformance is established once.
The other two conditions are checked for every candidate,
so a candidate enters witness-guided
optimization (\sref{sec:witness-guided-optimization})
only after it is verified for in-domain inputs.

\subsection{Witness-Guided Optimization}
\label{sec:exploitation}
\label{sec:witness-guided-optimization}

\Sys uses exploitation witnesses (\sref{sec:assumption-exploitation})
to tell which assumptions a candidate exploits,
and couples them with performance-guided
search~\cite{novikov2025alphaevolve,wehrstein2026bespoke,ye2026cake}
to decide what to retain and what to try in the next iteration.

\myparagraph{Designing before verifying}
Since verification is costly
and a specification cannot predict the speed of low-level code, 
each iteration starts with a design step
without verification.
Guided by profiles of the current engine,
the assumptions $\mathcal{A}$,
and the witness reports of prior iterations,
the agent explores candidate designs
(i.e., storage layouts, compact data representations,
and execution logic without out-of-domain fallback paths)
and benchmarks prototypes against the current engine.
Only the most promising design goes through refinement-based
verification (\sref{sec:refinement-based-verification}),
which yields a verified $\widehat{E}_q$ and $E_q$.

\myparagraph{Finding witnesses}
A witness input is hard to find:
it must violate one assumption, satisfy everything else,
and reach the specialized code rather than the slack.
\Sys narrows the search with the mechanism.
The agent first explains how an assumption shapes storage capacities,
data type ranges, or execution logic in $\widehat{E}_q$ and $E_q$.
Witness search then targets that mechanism,
combining agent-constructed data transformations~\cite{mang2026argus}
with model-checking counterexample search
over $\widehat{E}_q$~\cite{dong2023slabcity,he2024verieql}
to generate inputs that satisfy $S(I)$
and violate only $A_i$ (or a coupled subset $\mathcal{S}$,
Appendix~\ref{app:test-witness-extraction}).
Each input runs on both $E_q$ and the reference engine
(i.e., differential testing~\cite{ba2024differential,zhou2026dbcooker});
a crash or a divergent result
through the explained mechanism is a witness
(Figure~\ref{fig:drill-down}, \figmark[figmarkwit]{4}).
If an input falls in the slack,
the agent strengthens the violation
beyond the natural range of the specialized representation;
if divergence is absent or infeasible,
it records a Level~3 witness.
For example, in TPC-H Q1, the search finds an input
with a 7th grouping-key combination for D1 (Level~1),
and out-of-range numeric values
that overflow scaled-integer arithmetic for D2.
The results form the witness report,
which records the witness level of each exploited assumption
and marks the rest as unwitnessed.

\myparagraph{Retaining candidates}
A candidate is retained only if it is both attributable and faster.
Attribution is checked by a \emph{witness gate},
which the user configures with a minimum witness level
and a case count $k\ge 1$
($k=1$ suffices in practice as one representative case):
the gate rejects a candidate
if any assumption that it exploits falls below this threshold.
Unwitnessed assumptions are exempt,
so an iteration may specialize on a subset of $\mathcal{A}$
or apply a general optimization.
Speed is checked next on the benchmark datasets:
a candidate whose speedup over the current engine meets the threshold
becomes the new current engine.
Otherwise, the workflow reverts.

\myparagraph{Closing the loop}
The witness report tells the next iteration where to look.
Its unwitnessed assumptions are the remaining opportunities,
and steer the next design toward them
(e.g., toward the scaled-integer arithmetic of D2
after the six-entry grouping array of D1 is retained).
When optimization converges, \Sys outputs the specialized engine
and a witness report of the assumptions that its performance relies on.

\section{Evaluation}
\label{sec:experiments}

We evaluate \Sys via four questions:
(1)~Does verification prevent over-specialization (\sref{sec:eval-in-domain-correctness})?
(2)~Does witness guidance mitigate under-specialization (\sref{sec:eval-assumption-exploitation})?
(3)~Do they yield end-to-end speedups across data scales (\sref{sec:query-performance})?
(4)~What time and cost do they incur (\sref{sec:specialization-time-cost})?
We also analyze iterative optimization, deductive proofs, witness ablation, Full TPC-H, and human effort (\sref{sec:system-analysis}).

\myparagraph{Implementation}
\label{sec:implementation}
We implement \Sys in Python atop the Copilot and Claude Agent SDKs~\cite{github2026copilotsdk,anthropic2026claudeagentsdk},
with a deterministic host orchestrator for verification, performance checks, and Git rollback.
Our prototype uses TLA+ for checking, trace replay, and proofs,
and builds hot-reloaded C++ libraries over Arrow with sanitizer and trace modes~\cite{wehrstein2026bespoke}
(Appendix~\ref{app:implementation}).

\begin{table*}[t!]
\centering
\caption{In-domain pass rates across queries and models (B: Bespoke, B(C): Bespoke~(C), B(A): Bespoke~(A)). \Sys passes 100\% across all 36 engines, whereas 17/108 baseline engines fail (6 B, 4 B(C), 7 B(A)).}
\label{tab:in-domain-correctness}
{\fontsize{6.5}{7.8}\selectfont
\definecolor{passgreen}{HTML}{D9F2E1}
\definecolor{failred}{HTML}{FADBD8}
\setlength{\tabcolsep}{1.95pt}
\setlength{\aboverulesep}{0pt}
\setlength{\belowrulesep}{0pt}
\renewcommand{\arraystretch}{0.95}
\begin{adjustbox}{max width=\textwidth}
\begin{tabular}{@{}l cccc !{\hspace{3.8pt}} cccc !{\hspace{3.8pt}} cccc !{\hspace{3.8pt}} cccc !{\hspace{3.8pt}} cccc !{\hspace{3.8pt}} cccc@{}}
\toprule
\addlinespace[0.8pt]
\multirow{2}{*}[-1.5pt]{\textbf{Model}}
  & \multicolumn{4}{c!{\hspace{3.8pt}}}{\textbf{Q1 (1,257 cases)}}
  & \multicolumn{4}{c!{\hspace{3.8pt}}}{\textbf{Q3 (1,319 cases)}}
  & \multicolumn{4}{c!{\hspace{3.8pt}}}{\textbf{Q11 (1,182 cases)}}
  & \multicolumn{4}{c!{\hspace{3.8pt}}}{\textbf{Q16 (1,391 cases)}}
  & \multicolumn{4}{c!{\hspace{3.8pt}}}{\textbf{Q21 (1,365 cases)}}
  & \multicolumn{4}{c}{\textbf{Multi-Query (6,426 cases)}} \\[0.5pt]
\cmidrule(lr{4pt}){2-5}\cmidrule(lr{4pt}){6-9}\cmidrule(lr{4pt}){10-13}\cmidrule(lr{4pt}){14-17}\cmidrule(lr{4pt}){18-21}\cmidrule(l){22-25}
\addlinespace[0.8pt]
  & \textbf{B} & \textbf{B(C)} & \textbf{B(A)} & \textbf{\Sys}
  & \textbf{B} & \textbf{B(C)} & \textbf{B(A)} & \textbf{\Sys}
  & \textbf{B} & \textbf{B(C)} & \textbf{B(A)} & \textbf{\Sys}
  & \textbf{B} & \textbf{B(C)} & \textbf{B(A)} & \textbf{\Sys}
  & \textbf{B} & \textbf{B(C)} & \textbf{B(A)} & \textbf{\Sys}
  & \textbf{B} & \textbf{B(C)} & \textbf{B(A)} & \textbf{\Sys} \\[0.8pt]
\midrule
Opus-5.5 (max)
  & 100\% & 100\% & 100\% & \cellcolor{passgreen}100\%
  & 100\% & 100\% & 100\% & \cellcolor{passgreen}100\%
  & 100\% & 100\% & 100\% & \cellcolor{passgreen}100\%
  & 100\% & 100\% & 100\% & \cellcolor{passgreen}100\%
  & 100\% & 100\% & 100\% & \cellcolor{passgreen}100\%
  & \cellcolor{failred}99.8\% & 100\% & \cellcolor{failred}99.8\% & \cellcolor{passgreen}100\% \\
Opus-5.5 (high)
  & 100\% & 100\% & 100\% & \cellcolor{passgreen}100\%
  & 100\% & 100\% & \cellcolor{failred}99.1\% & \cellcolor{passgreen}100\%
  & \cellcolor{failred}94.7\% & 100\% & \cellcolor{failred}94.7\% & \cellcolor{passgreen}100\%
  & 100\% & 100\% & 100\% & \cellcolor{passgreen}100\%
  & 100\% & 100\% & 100\% & \cellcolor{passgreen}100\%
  & \cellcolor{failred}92.9\% & 100\% & \cellcolor{failred}95.1\% & \cellcolor{passgreen}100\% \\
GPT-6-Astra (max)
  & 100\% & 100\% & 100\% & \cellcolor{passgreen}100\%
  & 100\% & 100\% & 100\% & \cellcolor{passgreen}100\%
  & 100\% & 100\% & 100\% & \cellcolor{passgreen}100\%
  & 100\% & 100\% & 100\% & \cellcolor{passgreen}100\%
  & 100\% & 100\% & 100\% & \cellcolor{passgreen}100\%
  & 100\% & 100\% & 100\% & \cellcolor{passgreen}100\% \\
GPT-6.1-Sol (high)
  & 100\% & 100\% & 100\% & \cellcolor{passgreen}100\%
  & 100\% & 100\% & 100\% & \cellcolor{passgreen}100\%
  & 100\% & 100\% & 100\% & \cellcolor{passgreen}100\%
  & 100\% & 100\% & 100\% & \cellcolor{passgreen}100\%
  & 100\% & 100\% & 100\% & \cellcolor{passgreen}100\%
  & 100\% & 100\% & 100\% & \cellcolor{passgreen}100\% \\
GPT-6-Luna (high)
  & 100\% & 100\% & 100\% & \cellcolor{passgreen}100\%
  & 100\% & 100\% & 100\% & \cellcolor{passgreen}100\%
  & 100\% & 100\% & 100\% & \cellcolor{passgreen}100\%
  & 100\% & 100\% & 100\% & \cellcolor{passgreen}100\%
  & 100\% & 100\% & 100\% & \cellcolor{passgreen}100\%
  & 100\% & 100\% & 100\% & \cellcolor{passgreen}100\% \\
Grok~4.7 (high)
  & 100\% & 100\% & 100\% & \cellcolor{passgreen}100\%
  & \cellcolor{failred}91.1\% & \cellcolor{failred}96.1\% & \cellcolor{failred}96.1\% & \cellcolor{passgreen}100\%
  & 100\% & \cellcolor{failred}94.7\% & \cellcolor{failred}97.5\% & \cellcolor{passgreen}100\%
  & 100\% & \cellcolor{failred}97.8\% & 100\% & \cellcolor{passgreen}100\%
  & \cellcolor{failred}99.3\% & 100\% & 100\% & \cellcolor{passgreen}100\%
  & \cellcolor{failred}20.0\% & \cellcolor{failred}96.2\% & \cellcolor{failred}93.4\% & \cellcolor{passgreen}100\% \\
\bottomrule
\end{tabular}
\end{adjustbox}
}
\end{table*}

\begin{figure*}[t!]
\centering
\includegraphics[width=\textwidth]{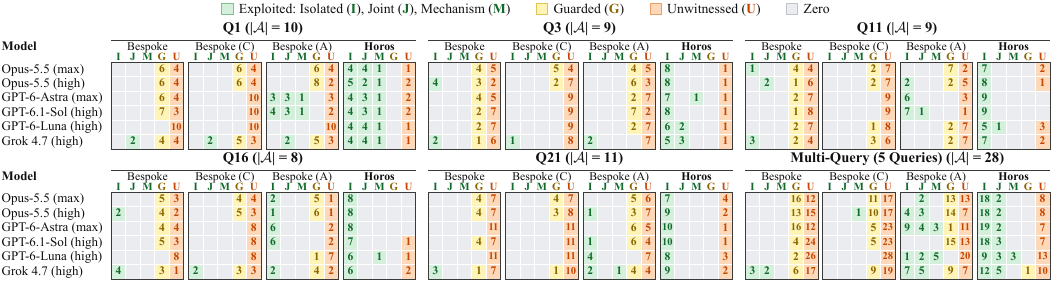}
\caption{Assumption exploitation across all 144 engines. Categories show witness levels (I, J, M), guarded runtime-checked paths with fallbacks (G), and unwitnessed (U). Multi-query reports the highest rank across five queries (I$>$J$>$M$>$G$>$U).}
\label{fig:assumption-exploitation}
\end{figure*}

\myparagraph{Hardware and software}
We perform experiments on an instance with a 24-vCPU AMD EPYC 7V13 CPU and 232GB memory running 
Ubuntu~24.04 LTS and Python~3.12.
We use GCC~15.3.0 for engine compilation, Arrow and Parquet~26.0.0 for input data,
DuckDB~2.0.0 as the reference engine, and TLC~2026.11.02.164701 and TLAPS~1.5.0 for verification.

\myparagraph{Datasets and queries}
We specialize on TPC-H~\cite{tpch} at scale factor~1 (SF1)
and evaluate multi-query engines across SF1--SF50 without re-specialization.
Cross-model evaluation covers five queries (Q1, Q3, Q11, Q16, Q21) spanning aggregation,
multi-table joins, distinct counting, and scalar/correlated subqueries
under \emph{single-query} (one engine per query) and \emph{multi-query} (one shared engine) settings,
plus \emph{Full TPC-H} (one shared engine for all 22 queries, \sref{sec:system-analysis}).

\myparagraph{Assumptions}
We derive ASL assumptions $\mathcal{A}$ across all four \modelname scopes (Appendix~\ref{app:experimental-assumptions}),
where $|\mathcal{A}|$ counts assumptions per workload.
Single-query uses $|\mathcal{A}|=8\text{--}11$ each (47 in total at SF1).
Multi-query deduplicates these to $|\mathcal{A}|=28$ scale-invariant assumptions,
omitting scale-dependent row-count and key-range bounds,
while Full TPC-H reaches $|\mathcal{A}|=36$ with six predicates on query-local intermediate relations.

\myparagraph{Models and baselines}
We run six configurations of five frontier LLMs via GitHub Copilot:
Opus-5.5 (high, max), GPT-6-Astra (max), GPT-6.1-Sol (high), GPT-6-Luna (high), and Grok~4.7 (high),
using Gemini~4~Carbon (high) for witness search.\footnote{GPT and Claude frequently refuse white-box counterexample and witness search under cybersecurity guardrails against malicious exploits.}
Following Bespoke OLAP~\cite{wehrstein2026bespoke}, all engines run single-threaded in memory
and optimize end-to-end runtime (storage construction plus query execution, excluding disk Parquet loading)
for up to five iterations per query.
Shared multi-query engines build storage once before running all queries.
By default, \Sys uses bounded model checking (deductive proofs in \sref{sec:system-analysis}),
a 2\% speedup retention threshold, and a Level~3 witness gate requiring a valid mechanism explanation for every exploited assumption (and $k=1$ verified divergence case for any Level~1--2 witness).
We compare against DuckDB and three Bespoke OLAP variants examining prompt-level guidance:
(1)~\emph{Bespoke}, the default setting without $\mathcal{A}$;
(2)~\emph{Bespoke~(C)}, conservative prompting prioritizing correctness over speed; and
(3)~\emph{Bespoke~(A)}, supplying \Sys's $\mathcal{A}$ in the prompt without verification.

\myparagraph{Evaluation methodology}
We evaluate all workflows fairly with AssumeEval, a standalone white-box differential testing tool~\cite{ryan2024symprompt,mang2026argus} (Appendix~\ref{app:assume-eval}).
AssumeEval compiles each engine with sanitizers and uses Gemini~4~Carbon (high)
to generate in- and out-of-domain cases exposing over-specialization and divergence.
It validates each input against $S$ and the target condition in $\mathcal{A}$,
compares results against DuckDB, and pools valid in-domain cases per workload into a shared suite
covering inputs beyond uniform TPC-H data.

\subsection{In-Domain Correctness}
\label{sec:eval-in-domain-correctness}

\begin{figure*}[t!]
\centering
\includegraphics[width=\textwidth]{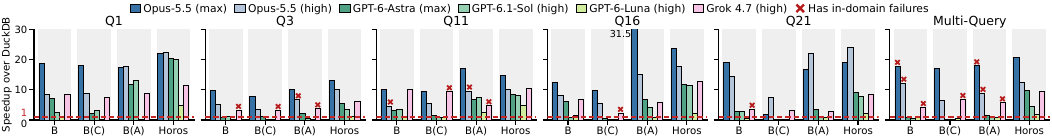}
\caption{End-to-end speedup over DuckDB at SF1 across queries and models (B, B(C), B(A) as in Table~\ref{tab:in-domain-correctness}). The dashed line marks DuckDB parity (1$\times$), and red markers denote engines with in-domain failures.}
\label{fig:query-performance}
\end{figure*}

\myparagraph{Overall pass rates}
All 36 \Sys engines pass 100\% of in-domain test cases with no wrong results or crashes,
whereas 17 of 108 baseline engines (15.7\%) fail (Table~\ref{tab:in-domain-correctness}):
6/36 for Bespoke, 4/36 for Bespoke~(C), and 7/36 for Bespoke~(A).
Failures intensify with workload complexity, rising from 10/90 (11.1\%) on single-query
(all on join or subquery workloads Q3, Q11, Q16, and Q21 rather than Q1)
to 7/18 (38.9\%) on multi-query as shared storage propagates unpermitted assumptions across queries.
Models also diverge sharply: conservative GPT baselines pass all in-domain cases at the expense of speed (\sref{sec:query-performance}),
whereas aggressive Grok~4.7 (high) and Opus-5.5 (high, max) incur failures,
including 11 each for Opus-5.5 (max) on multi-query Bespoke and Bespoke~(A).

\myparagraph{Limits of prompt-level guidance}
Conservative prompting in Bespoke~(C) eliminates Opus-5.5 failures,
yet Grok~4.7 (high) still fails on four workloads (244/6,426 on multi-query)
and regresses on Q11 and Q16 where default Bespoke passed.
Conversely, supplying $\mathcal{A}$ in Bespoke~(A) increases failing engines from 6/36 to 7/36,
failing on Opus-5.5 (high) Q3 and Grok~4.7 (high) Q11 where Bespoke passed.
Without verification, prompting with $\mathcal{A}$ invites bolder optimizations without preserving in-domain correctness,
showing that prompting alone cannot enforce the specialization boundary.

\myparagraph{Root causes and verification}
The 17 failing baseline engines silently adopt four recurring unpermitted assumptions.
Eight return wrong results by trimming trailing spaces from \smalltt{CHAR} columns or assuming sorted inputs for merge joins,
while nine suffer runtime errors by assuming non-empty tables or strings (null-pointer crashes)
or narrow key ranges in multi-query indexes (overflows on extreme 64-bit keys).
A single empty table in shared storage causes over 5,100 failures for Grok~4.7 (high) on multi-query Bespoke,
and 64-bit keys trigger overflows even on Opus-5.5 (max).
Refinement-based verification prevents both across two layers:
specification refinement over $S(I)\land \mathcal{A}(I)$ rejects designs relying on trimmed strings, sorted inputs, or narrow keys,
while trace validation catches C++ deviations from the verified specification, such as omitted empty-input checks, before retention.

\subsection{Assumption Exploitation}
\label{sec:eval-assumption-exploitation}

\myparagraph{Exploitation coverage}
Figure~\ref{fig:assumption-exploitation} summarizes assumption exploitation across all 144 engines.
Under single-query specialization, \Sys exploits 242 of 282 assumptions across the six models (85.8\%),
including 234 isolated or joint witnesses (83.0\%) and zero guarded assumptions,
versus 8.2\%, 1.8\%, and 21.6\% for Bespoke, Bespoke~(C), and Bespoke~(A).
Under multi-query specialization, \Sys exploits 114 of 168 assumptions (67.9\%, 111 isolated or joint, one guarded),
compared with 3.0\%, 0.6\%, and 26.8\% for the baselines.
Multi-query exploitation is lower mainly because omitting scale-dependent key ranges
removes fixed-size direct lookup arrays and reduces foreign-key exploitation.
Across models, \Sys exploits 80.9\%--91.5\% of single-query and 53.6\%--75.0\% of multi-query assumptions,
lifting GPT-6-Luna (high) from 8.5\% under Bespoke~(A) to 80.9\%.

\myparagraph{Limits of prompt-level assumptions}
Prompting with $\mathcal{A}$ alone leaves engines under-specialized and heavily guarded.
Across all 450 assumptions, Bespoke~(C) lowers exploitation to 1.3\%,
while Bespoke~(A) exploits 23.6\% and leaves 32.2\% guarded:
Opus-5.5 (max) guards 27/47 single-query assumptions (exploiting two),
while GPT-6.1-Sol (high) guards 15/28 multi-query assumptions with 13 unwitnessed.

\myparagraph{Guarded paths vs.\ witness guidance}
Guarded paths introduce both correctness and performance drawbacks.
Maintaining guarded and fallback code creates boundary bugs,
such as an integer overflow inside a guarded layout check for Opus-5.5 (max) on multi-query Bespoke~(A).
Runtime guards also add column scans and checks and often narrow fast paths to extra implicit assumptions outside $\mathcal{A}$,
such as sorted tables or exact four-row part groups, pushing other valid in-domain inputs onto slow fallbacks.
In contrast, \Sys pairs verification with witness-guided optimization to specialize directly on $\mathcal{A}$ without out-of-domain fallbacks:
the witness gate checks genuine assumption use, and the witness report steers later iterations toward unwitnessed assumptions.

\subsection{End-to-End Performance}
\label{sec:query-performance}

\myparagraph{End-to-end speedup at SF1}
In Figure~\ref{fig:query-performance}, all 30 single-query \Sys engines outperform DuckDB
by up to 23.90$\times$ (9.25$\times$ geometric mean),
beating all 30 engines from Bespoke (3.76$\times$) and Bespoke~(C) (1.56$\times$)
and 28 of 30 from Bespoke~(A) (4.43$\times$, a 2.09$\times$ geometric mean gain).
The only two cases where Bespoke~(A) exceeds \Sys are Q11 and Q16 on Opus-5.5 (max), where it uses guarded fast paths.
Under multi-query specialization, \Sys beats all baselines across all six models with zero failures,
reaching a 7.56$\times$ geometric mean speedup (20.75$\times$ on Opus-5.5 (max))
versus 2.59$\times$, 1.80$\times$, and 3.07$\times$ for Bespoke, Bespoke~(C), and Bespoke~(A).
Conservative prompting in Bespoke~(C) leaves 14/36 engines slower than DuckDB.
In particular, the three conservative GPT models average 0.42$\times$--1.91$\times$ on single-query
and 0.35$\times$--0.98$\times$ on multi-query across baselines,
whereas \Sys lifts them to 6.13$\times$ and 4.24$\times$
by turning $\mathcal{A}$ into specialized storage layouts and execution.

\begin{figure}[t!]
\centering
\includegraphics[width=\columnwidth]{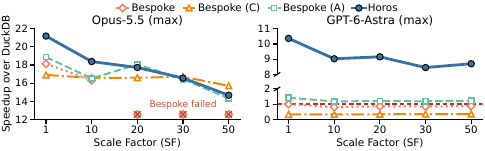}
\caption{Multi-query speedup across SF1--SF50 (specialized at SF1, default Bespoke aborts from SF20 on Opus-5.5 (max)).}
\label{fig:sf-scaling}
\end{figure}

\myparagraph{Speedup at larger scales}
\Sys's SF1-specialized multi-query engines run correctly across SF1--SF50 (Figure~\ref{fig:sf-scaling}).
On Opus-5.5 (max), Bespoke aborts from SF20,
while \Sys stays correct with speedup tapering from 21.19$\times$ to 14.66$\times$:
streaming Q1 stays near 21$\times$ and Q3 rises to 17.4$\times$,
whereas Q11, Q16, and Q21 drop from 13.2$\times$--29.1$\times$ to 2.6$\times$--13.8$\times$
as join and sorting state grows with scale.
On GPT-6-Astra (max), \Sys holds 8.45$\times$--10.36$\times$ across all scales,
whereas all three baselines stay at 0.32$\times$--1.42$\times$.
Scale-invariant $\mathcal{A}$ thus sustains strong scaling to SF50,
though SF1 tuning leaves join-heavy queries sensitive to scale.

\begin{table}[t!]
\centering
\caption{Specialization time and API cost across models (single-query averages 5 queries, shaded columns show the shared engine).}
\label{tab:specialization-time-cost}
{\scriptsize
\definecolor{mqgray}{HTML}{EFEFEF}
\newcommand{\rowgroup}[1]{\multirow{6}{*}{\rotatebox[origin=c]{90}{\textbf{#1}}}}
\setlength{\tabcolsep}{0pt}
\setlength{\aboverulesep}{0pt}
\setlength{\belowrulesep}{0pt}
\setlength{\heavyrulewidth}{0.55pt}
\setlength{\lightrulewidth}{0.35pt}
\renewcommand{\arraystretch}{0.95}
\begin{tabular*}{\columnwidth}{@{}c@{\hspace{3pt}}l@{\extracolsep{\fill}}c@{\extracolsep{0pt}\hspace{1.1pt}}!{\color{gray!50}\vrule width 0.28pt}@{\hspace{1.1pt}}>{\columncolor{mqgray}[1.1pt][1.3pt]}c@{\hspace{5.6pt}}c@{\hspace{1.1pt}}!{\color{gray!50}\vrule width 0.28pt}@{\hspace{1.1pt}}>{\columncolor{mqgray}[1.1pt][1.3pt]}c@{\hspace{5.6pt}}c@{\hspace{1.1pt}}!{\color{gray!50}\vrule width 0.28pt}@{\hspace{1.1pt}}>{\columncolor{mqgray}[1.1pt][1.3pt]}c@{\hspace{5.6pt}}c@{\hspace{1.1pt}}!{\color{gray!50}\vrule width 0.28pt}@{\hspace{1.1pt}}>{\columncolor{mqgray}[1.1pt][1.3pt]}c@{\hspace{1.3pt}}}
\toprule
  & \rule{0pt}{7.4pt}\textbf{Model}
  & \multicolumn{2}{c@{\extracolsep{0pt}\hspace{5.6pt}}}{\textbf{Bespoke}}
  & \multicolumn{2}{@{}c@{\hspace{5.6pt}}}{\textbf{Bespoke~(C)}}
  & \multicolumn{2}{@{}c@{\hspace{5.6pt}}}{\textbf{Bespoke~(A)}}
  & \multicolumn{2}{@{}c@{}}{\textbf{\Sys}} \\
\midrule
\rowgroup{Time (h)}
  & Opus-5.5 (max)
  & 2.7 & 14.2 & 2.9 & 14.1 & 4.1 & 18.5 & 13.6 & 73.9 \\
  & Opus-5.5 (high)
  & 0.9 & 4.7 & 0.7 & 2.9 & 0.9 & 4.8 & 6.6 & 50.0 \\
  & GPT-6-Astra (max)
  & 1.1 & 3.0 & 0.9 & 2.9 & 1.2 & 2.5 & 11.0 & 75.8 \\
  & GPT-6.1-Sol (high)
  & 0.4 & 1.2 & 0.4 & 1.5 & 0.4 & 1.4 & 5.5 & 56.4 \\
  & GPT-6-Luna (high)
  & 0.9 & 2.8 & 0.5 & 2.1 & 0.5 & 1.7 & 4.6 & 30.2 \\
  & Grok~4.7 (high)
  & 2.0 & 6.3 & 2.1 & 6.1 & 2.1 & 6.4 & 9.8 & 51.8 \\
\midrule
\rowgroup{Cost (\$)}
  & Opus-5.5 (max)
  & 44.9 & 253.2 & 48.0 & 281.5 & 69.2 & 349.7 & 191.8 & 1,028.3 \\
  & Opus-5.5 (high)
  & 11.3 & 67.3 & 9.7 & 34.7 & 13.4 & 52.1 & 67.5 & 423.1 \\
  & GPT-6-Astra (max)
  & 21.4 & 73.4 & 14.3 & 69.3 & 22.8 & 69.2 & 152.6 & 856.1 \\
  & GPT-6.1-Sol (high)
  & 1.8 & 4.9 & 1.6 & 6.0 & 1.7 & 5.8 & 19.3 & 245.2 \\
  & GPT-6-Luna (high)
  & 0.2 & 0.7 & 0.2 & 0.6 & 0.2 & 0.6 & 7.0 & 91.1 \\
  & Grok~4.7 (high)
  & 18.1 & 87.0 & 16.7 & 78.7 & 16.4 & 93.5 & 100.6 & 497.9 \\
\bottomrule
\end{tabular*}
}
\end{table}

\subsection{Specialization Time and Cost}
\label{sec:specialization-time-cost}

Table~\ref{tab:specialization-time-cost} reports specialization wall-clock time and API cost.
\Sys takes 4.6--13.6 hours and \$7.0--\$191.8 per single-query engine
(versus 0.4--4.1 hours and \$0.2--\$69.2 for baselines),
and 30.2--75.8 hours and \$91.1--\$1,028.3 for the five-query shared engine
(versus 1.2--18.5 hours and \$0.6--\$349.7).
Unlike unverified baselines, \Sys invests this budget in writing and verifying formal specifications,
checking trace conformance, and building exploitation witnesses across iterations.
Cost varies by over an order of magnitude across models, enabling flexible budget--speedup trade-offs:
for example, GPT-6.1-Sol (high) averages \$19.3 per single-query engine,
a tenth of Opus-5.5 (max), while still achieving an 8.73$\times$ geometric mean speedup.
Because specialization is largely automated with modest one-time human effort (\sref{sec:system-analysis}),
and model capability continues improving with falling costs, this upfront investment is well justified.

\subsection{System Analysis}
\label{sec:system-analysis}

\begin{figure}[t!]
\centering
\includegraphics[width=\columnwidth]{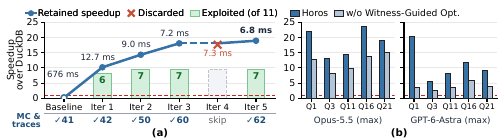}
\caption{(a) Iterative optimization of Q21 on Opus-5.5 (max);
the bottom row shows the number of conformance cases passed.
(b) Ablation of witness-guided optimization on single-query workloads,
keeping $\mathcal{A}$ and refinement-based verification unchanged.}
\label{fig:trajectory-q21}
\end{figure}

\myparagraph{Case study on iterative optimization}
Across all 36 workloads, starting from the assumption-free baseline engine (\sref{sec:workflow-design}),
iteration~1 delivers the primary gains with a median speedup of 63.4$\times$ (single-query)
and 44.6$\times$ per query (multi-query),
while iterations~2--5 compound another 2.12$\times$ and 1.67$\times$ by deepening verified exploitation.
Figure~\ref{fig:trajectory-q21}(a) traces this interaction on Q21 with Opus-5.5 (max).
From the 675.9\,ms verified baseline (41 conformance cases),
iteration~1 replaces hash joins and sorting with a streaming vectorized scan
exploiting bounded keys, foreign keys, per-order lineitem caps, and unique supplier names,
yielding six isolated witnesses.
Because $\mathcal{A}$ does not assume sorted inputs,
model checking over $S(I)\land \mathcal{A}(I)$ enforces a verified path for unsorted tables,
and trace validation replays 42 spec-derived cases.
Guided by the witness report, iterations~2 and 3 add a 32-bit two-segment scan
under the single-byte order-status domain (reaching seven isolated witnesses)
and replace full orders scans with interpolated lookup plus a verified binary-search fallback
for non-uniform keys, growing trace validation to 50 and 60 cases.
In iteration~4, the design step rejects a slower prototype upfront and skips verification.
Finally, iteration~5 compresses supplier membership into a 2\,KB bitmap under the supplier-key bound,
verified across 62 cases to reach 6.8\,ms (98.9$\times$ over baseline, 18.9$\times$ over DuckDB).

\myparagraph{Deductive proofs of specification refinement}
We evaluate optional deductive proving with TLAPS on all five single-query specifications for Opus-5.5 (max).
Across all five queries, \Sys automatically proves observational refinement
in Equation~(\ref{eq:spec-refinement}) over unbounded in-domain inputs $S(I)\land \mathcal{A}(I)$.
Each proof organizes modular lemmas across 20--89 TLA+ modules,
discharges 5,441--13,352 TLAPS obligations with no omitted steps,
and passes \Sys's automated audit checking that proved theorems match the original specifications and goals.
This proof step adds 30.5--97.1 hours and \$197.0--\$471.9 per engine beyond specialization
(\$197.0 on Q1 to \$351.9--\$471.9 on join-heavy Q11, Q16, and Q21),
with roughly 75\% of wall-clock time spent in TLAPS proof checking.
Users can thus upgrade specification refinement from bounded checking to an unbounded formal proof when needed.
Note that these proofs verify refinement from $\widehat{Q}_q$ to $\widehat{E}_q$ rather than C++ $E_q$ end to end;
we discuss the remaining reference and conformance gaps in \sref{sec:discuss}.

\myparagraph{Ablation of witness-guided optimization}
To isolate witness guidance, we disable it while keeping $\mathcal{A}$ and refinement-based verification unchanged
across all five single-query workloads for GPT-6-Astra (max) and Opus-5.5 (max) (Figure~\ref{fig:trajectory-q21}(b)).
Without witness feedback, both models fall back to generic optimizations and leave $\mathcal{A}$ largely unexploited.
On conservative GPT-6-Astra (max), exploitation collapses from 43/47 to 0/47
and geometric mean speedup drops from 10.02$\times$ to 3.86$\times$ (2.59$\times$ slower overall, 5.66$\times$ on Q1).
Even on aggressive Opus-5.5 (max), exploitation falls from 39/47 to 2/47 with four guarded paths,
reducing geometric mean speedup from 18.09$\times$ to 11.66$\times$ (1.55$\times$ overall, 1.26$\times$--1.73$\times$ across queries).
Thus, verification enforces the boundary, while witness guidance turns $\mathcal{A}$ into consistent speedups across models.

\begin{figure}[t!]
\centering
\includegraphics[width=\columnwidth]{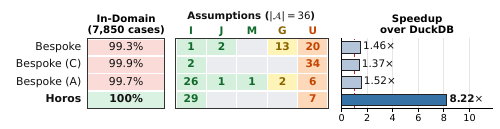}
\caption{Full TPC-H specialization on GPT-6.1-Sol (high). One shared engine spans all 22 queries and 36 assumptions (224.7\,h, \$484.2, and 7,850 pooled in-domain cases).}
\label{fig:whole-tpch}
\end{figure}

\myparagraph{Full TPC-H specialization}
To evaluate a realistic full benchmark, we specialize one shared engine for all 22 TPC-H queries
using GPT-6.1-Sol (high), completing offline in 224.7 hours and \$484.2 (Figure~\ref{fig:whole-tpch}).
While every unverified baseline suffers over-specialization,
\Sys passes all 7,850 pooled in-domain cases without failure.
All three GPT-6.1-Sol baselines, which passed 100\% on five queries,
now produce 10--53 wrong results under unassumed date values and exact decimal comparisons.
On more aggressive Opus-5.5 (high), Bespoke variants degrade further to 137--522 failures,
including empty-aggregate null bugs and up to 384 sanitizer crashes from 64-bit key-span overflows
during shared storage construction, while leaving 9--15 assumptions guarded.
In contrast, \Sys exploits 29 of 36 assumptions (80.6\%) at Level~1 with zero guarded paths,
beating DuckDB on all 22 queries (2.83$\times$--22.86$\times$, 8.01$\times$ geometric mean)
with an 8.22$\times$ overall speedup versus 1.37$\times$--1.52$\times$ for baselines.

\begin{table}[t!]
\centering
\caption{Mean artifact sizes (LOC). Users write 10--53 ASL lines and review $\widehat{Q}_q$ (49--162 query-specific); shaded are automated.}
\label{tab:human-effort}
{\scriptsize
\definecolor{autogray}{HTML}{EFEFEF}
\newcommand{\manautokey}{\mbox{\setlength{\fboxsep}{1.2pt}\normalfont\scriptsize
  \colorbox{white}{manual / 1$\times$ review}%
  {\color{gray!50}\vrule width 0.28pt}%
  \colorbox{autogray}{automated}}}
\setlength{\tabcolsep}{5.2pt}
\setlength{\aboverulesep}{0pt}
\setlength{\belowrulesep}{0pt}
\setlength{\heavyrulewidth}{0.55pt}
\setlength{\lightrulewidth}{0.35pt}
\setlength{\cmidrulewidth}{0.30pt}
\renewcommand{\arraystretch}{0.95}
\begin{tabular}{@{}lcc!{\color{gray!50}\vrule width 0.28pt}>{\columncolor{autogray}}c>{\columncolor{autogray}[\tabcolsep][2pt]}c@{\hspace{2pt}}}
\toprule
\rule{0pt}{7.2pt}\textbf{Workload} & \textbf{ASL} & \textbf{Ref.\ Spec} & \textbf{Refined Spec} & \textbf{Engine C++} \\
\midrule
\rule{0pt}{6.8pt}Q1          & 18 & 380   & 578   & 1,332  \\
Q3          & 15 & 365   & 538   & 1,432  \\
Q11         & 16 & 363   & 519   & 1,366  \\
Q16         & 10 & 331   & 813   & 1,922  \\
Q21         & 18 & 387   & 624   & 1,753  \\
\midrule
\rule{0pt}{6.8pt}Multi-Query & 42 & 936   & 3,298 & 6,131  \\
Full TPC-H & 53 & 2,203 & 6,937 & 15,906 \\
\bottomrule
\end{tabular}
}
\end{table}

\myparagraph{Human effort vs.\ automated generation}
Human effort in \Sys is modest and one-time relative to generated artifacts (Table~\ref{tab:human-effort}).
Users write 10--53 lines of ASL and review the declarative reference specification $\widehat{Q}_q$ once;
because $\widehat{Q}_q$ mirrors SQL semantics rather than execution logic,
inspection stays simple (49--162 query-specific lines/query plus schema helpers).
Across iterations, refined specifications, specialized C++ code (up to 15.9K lines),
conformance checks, and witness searches run without human intervention.

\section{Discussion}
\label{sec:discuss}

\myparagraph{Deciding and discovering assumptions}
\Sys currently relies on the user to decide the assumptions ($\mathcal{A}$), which can be challenging,
as users may not know upfront which data properties hold reliably or pay off. 
Multiple assumptions can conflict or compete,
and tightening the contract narrows the valid domain;
for example, scaling from SF1 to SF50 required dropping scale-dependent data properties.
Because \modelname predicates are machine-checkable, the same contract can also support
agent-assisted assumption discovery and check $S(I)\land \mathcal{A}(I)$ at data admission,
routing violating inputs to a general-purpose engine until the specialized engine is regenerated.

\myparagraph{Reaching end-to-end verification}
For in-domain correctness (\sref{sec:refinement-based-verification}),
specification refinement can be checked exhaustively within bounds
or proved for unbounded inputs,
whereas the other two conditions still rely on human review and testing.
Reference conformance requires a one-time review of $\widehat{Q}_q$ and bounded tests against $Q_q$;
implementation conformance relies on bounded trace validation
rather than a proof over the engine code.
Strengthening both conditions requires a reusable formal semantics of SQL for $\widehat{Q}_q$
and verified code generation that carries this guarantee down to $E_q$.

\myparagraph{Strengthening exploitation evidence}
Exploitation witnesses (\sref{sec:assumption-exploitation}) have two limitations.
(1) A witness rests on a result divergence outside the boundary.
An optimization that stays correct there (e.g., a pre-allocated hash table that resizes)
shows no divergence, so its witness falls to Level~3, a mechanism explanation alone.
(2) A witness is yes-or-no evidence of assumption exploitation,
so it says nothing about how much gain the assumption brings,
nor about whether a gain measured at SF1 holds elsewhere.
Extending witnesses to out-of-domain performance divergence
and machine-checkable execution-path evidence is a first step.
Attributing a performance gain to a witness takes one further step,
which can benefit from performance reasoning
techniques~\cite{manegold2002costmodels,curtsinger2015coz,raasveldt2018fairbenchmarking}.

\myparagraph{Reducing specialization cost}
Verification, deductive proving, and witness search in \Sys
introduce extra cost in time and tokens. 
We envision that, as formal verification proliferates
in agentic development~\cite{anthropic2026formalverification,anthropic2026fermat},
the cost can be further reduced by better context management,
and many existing techniques for reducing verification overhead can be applied
(e.g., modular specifications and incremental reuse).

\myparagraph{Beyond data properties and analytical engines}
\Sys currently targets single-threaded, in-memory analytical engines,
and \modelname models crisp data properties (either hold or not).
Including hardware assumptions
and supporting statistical data properties (e.g., data skew and selectivity)
remain interesting future work.
Other systems that trade generality for speed under hidden assumptions
can also benefit from our approach of specifying assumptions explicitly,
though each needs its own model, as \modelname is relational.

\section{Related Work}
\label{sec:related}

\myparagraph{Agentic specialization}
LLM agent loops now build workload-specialized systems in many areas,
yet rely on tests that can overfit~\cite{kamahori2026vibeserve,liu2026jitsystems,novikov2025alphaevolve}
or general specifications without assumptions~\cite{liu2026generativefs,ye2026cake,mai2026ave,agarwal2026ids}.
In databases, they customize components~\cite{trummer2022codexdb,zhou2026dbcooker,wehrstein2026bespokecard,lou2026specdb},
while whole-engine loops~\cite{wehrstein2026bespoke,lao2026gendbdemo} validate only on sampled data.
Concurrent proofs~\cite{balasingam2026jetstream,lao2026gendbv}
keep classic correctness over schema-valid inputs.
We are the first to investigate the essence of specialization,
introduce assumptions as specification, and develop its techniques.

\myparagraph{Verification and testing}
\Sys inherits trust in reference engines from prior work (\sref{sec:in-domain-correctness}),
adding a specialization boundary on assumptions to classic correctness.
Such work verifies compilers, query equivalence, refinement,
and extracted specifications~\cite{benzaken2022dbcert,ding2023sqlsolver,he2024verieql,siddiqui2025qure,zhang2025automan,kwon2026cov,cheng2026specula,ding2026fmagent,he2026m2k},
or tests valid inputs with oracles and generated data~\cite{lin2026valscope,zhong2026sqlancer,mang2026argus,somwase2025testdata}.
\Sys instead targets specialization, verifying engines in domain
and testing their exploitation out of domain.

\myparagraph{Query optimization}
Query optimizers also use assumptions about workloads and data,
but only to optimize plans within a general-purpose engine.
Cost models and plan hints~\cite{leis2015good,wu2023factorjoin,pghintplan,sulimov2025genjoin,liu2025sefrqo}
guide plan choice, and data dependencies~\cite{chakravarthy1990semantic,kossmann2022dependencies,wang2022wetune,dong2023slabcity,jiang2025grewriter,dharwada2026lithe}
enable equivalent rewrites.
Both work only at the query-plan level, on fixed storage and operators.
\Sys instead uses data properties to build the entire engine from scratch,
from storage layouts to execution algorithms.

\section{Conclusion}
\label{sec:conclusion}

We presented \Sys, an agent system for specializing query engines
under a specialization contract based on \emph{assumptions as specification}.
We introduced an abstract relational assumption model that expresses assumptions
on data properties as machine-checkable predicates,
with in-domain correctness, exploitation witnesses, and techniques to check them.
Making workload assumptions explicit, verifiable, and exploitable lays
a foundation for agentic engine specialization.

\bibliographystyle{plain}
\bibliography{reference}

\clearpage
\appendix
\setcounter{figure}{0}
\setcounter{table}{0}
\setcounter{lstlisting}{0}
\numberwithin{table}{section}
\numberwithin{lstlisting}{section}
\renewcommand{\theHfigure}{app.\arabic{figure}}
\renewcommand{\theHtable}{app.\thesection.\arabic{table}}
\renewcommand{\theHlstlisting}{app.\thesection.\arabic{lstlisting}}

\section{ASL Syntax and Q1 Example}
\label{app:q1-asl}

We present the core grammar of ASL from \sref{sec:asl-language}
and illustrate how explicit assumptions $\mathcal{A}$ over base relations
and intermediate relations in TPC-H Q1 translate into formal predicates $\mathcal{A}(I)$ in TLA+.

\subsection{ASL Grammar}
\label{app:asl-grammar}

Listing~\ref{lst:appendix-asl-grammar} gives the core grammar of ASL
for declarations in Equation~(\ref{eq:asl-decl})
across the four \modelname scopes summarized in Table~\ref{tab:asl-scopes}.
Each relation \smalltt{rel} references either a base relation \smalltt{table} in the input schema $S$
or an intermediate relation \smalltt{q::r} bound to a named non-recursive CTE \smalltt{r} in the SQL query $q$.
In the Value scope, \smalltt{val\_pred} constrains a single column through non-nullability checks,
lossless narrower integer types \smalltt{int\_type},
permitted value sets \smalltt{val\_set}, value ranges \smalltt{interval} and ordered bounds,
and string length, prefix, or suffix constraints.
In the Row scope, \smalltt{row\_pred} relates multiple columns within the same row of $R(I)$
through permitted value combinations \smalltt{tuple\_set},
equality or ordering comparisons,
and exact integer, decimal, or date offsets.
In the Table scope, \smalltt{tbl\_pred} evaluates over all rows of $R(I)$
to express key uniqueness, column aggregates,
and arithmetic over row-count bounds, distinct value counts, duplicate frequencies, and exact sums or extrema.
In the Cross-Table scope, \smalltt{join\_pred} chains equality joins across input tables
and bounds matching rows per join key via \smalltt{MATCH\_COUNT},
with \smalltt{REFERENCES} denoting \smalltt{MATCH\_COUNT >= 1} for foreign-key references.
Value, Row, and Table-scope aggregate predicates hold vacuously on empty relations
and on rows containing \smalltt{NULL} in referenced columns unless nullability is checked explicitly.

{\lstset{
  language={},
  basicstyle=\fontsize{7.5}{8.6}\fontfamily{zi4}\color{codetext}\selectfont,
  alsoletter={_},
  morekeywords={ASSUME,IN,NOT,IS,NULL,OR,JOIN,ON,AND,REFERENCES,MATCH_COUNT},
  morekeywords=[3]{LENGTH,STARTS_WITH,ENDS_WITH,ROW_COUNT,DISTINCT_COUNT,MAX_FREQUENCY,UNIQUE,SUM,AVG,COUNT,MIN,MAX},
  keywordstyle=\color{codekeyword},
  keywordstyle=[3]\color{codefunction},
  mathescape=false,
  breaklines=false
}
\begin{lstlisting}[float=t!, caption={Core grammar of ASL}, label={lst:appendix-asl-grammar}]
decl      ::= ASSUME id ":" phi
rel       ::= table | q "::" r
col       ::= rel "." column
cols      ::= col ("," col)*
phi       ::= val_pred | row_pred | tbl_pred | join_pred
val_pred  ::= col (IS (NULL | NOT NULL | int_type)
                 | IN dom | NOT IN val_set | ord lit)
            | LENGTH "(" col ")" (IN dom | ord int)
            | (STARTS_WITH | ENDS_WITH) "(" col "," str ")"
row_pred  ::= "(" cols ")" IN tuple_set
            | row_expr cmp row_expr
tbl_pred  ::= UNIQUE "(" cols ")" | agg "(" col ")" cmp lit
            | tbl_expr cmp tbl_expr
join_pred ::= table JOIN table ON eq_list REFERENCES
            | table (JOIN table ON eq_list)+
              MATCH_COUNT cmp int
dom       ::= dom_atom (OR dom_atom)*
dom_atom  ::= val_set | interval
row_expr  ::= col | lit | "(" row_expr ")"
            | row_expr ("+" | "-" | "*") row_expr
tbl_expr  ::= int | ROW_COUNT "(" rel ")" | COUNT "(" col ")"
            | (DISTINCT_COUNT | MAX_FREQUENCY) "(" cols ")"
            | (SUM | MIN | MAX) "(" col ")" | "(" tbl_expr ")"
            | tbl_expr ("+" | "-" | "*") tbl_expr
agg       ::= SUM | AVG | COUNT | MIN | MAX
eq_list   ::= col "=" col (AND col "=" col)*
ord       ::= "<" | "<=" | ">" | ">="
cmp       ::= "=" | "!=" | ord
\end{lstlisting}
}

\subsection{Q1 Assumptions in ASL and TLA+}
\label{app:q1-translation}

Using our TPC-H Q1 running example from
Sections~\ref{sec:curse-of-implicit-assumptions} and~\ref{sec:asl-language},
with the input schema $S$ in Listing~\ref{lst:q1-input}(S)
and SQL query $q$ in Listing~\ref{lst:q1-input}(Q) held fixed,
Listing~\ref{lst:appendix-q1-asl} expresses the desirable assumptions
$\mathcal{A} = \{\text{D1}, \text{D2}\}$
as seven Value-scope predicates $A_1, \dots, A_7$ over \smalltt{lineitem}.
For D1, \smalltt{D1\_FLAG} and \smalltt{D1\_STATUS} restrict
\smalltt{l\_returnflag} and \smalltt{l\_linestatus} to their permitted character sets,
limiting the grouping keys to at most six combinations.
For D2, \smalltt{D2\_QTY\_INT} and \smalltt{D2\_QTY\_RNG} state that \smalltt{l\_quantity}
fits losslessly within a narrower unsigned 8-bit integer \smalltt{UTINYINT} in $[1, 50]$,
while the remaining three declarations bound the value ranges of price, discount, and tax.
Their conjunction $\mathcal{A}(I) = \bigwedge_{i=1}^{7} A_i(I)$
narrows inputs satisfying the schema constraints $S(I)$ to the valid domain $S(I) \land \mathcal{A}(I)$
without changing the query results required by $q$.

{\lstset{
  style=paperSQL,
  alsoletter={_},
  morekeywords={ASSUME},
  morekeywords=[2]{UTINYINT},
  mathescape=false,
  breaklines=false
}
\begin{lstlisting}[float=t!, caption={Explicit assumptions $\mathcal{A}$ for TPC-H Q1 in ASL}, label={lst:appendix-q1-asl}]
ASSUME D1_FLAG: lineitem.l_returnflag IN {"A", "N", "R"}
ASSUME D1_STATUS: lineitem.l_linestatus IN {"F", "O"}
ASSUME D2_QTY_INT: lineitem.l_quantity IS UTINYINT
ASSUME D2_QTY_RNG: lineitem.l_quantity IN [1, 50]
ASSUME D2_PRICE: lineitem.l_extendedprice IN [0, 105000]
ASSUME D2_DISC: lineitem.l_discount IN [0, 0.10]
ASSUME D2_TAX: lineitem.l_tax IN [0, 0.08]
\end{lstlisting}
}

\begin{figure*}[t!]
\lstset{
  style=paperTLA,
  basicstyle=\fontsize{7.6}{8.7}\fontfamily{zi4}\color{codetext}\selectfont,
  morekeywords=[3]{Scale2},
  breaklines=false
}
\begin{lstlisting}[caption={Complete TLA+ assumption predicates $\mathcal{A}(I)$ for TPC-H Q1}, label={lst:appendix-q1-tla}]
Scale2(n) == 100 * n  \* lift integer bound n to DECIMAL(15,2) hundredths in Int
ASL_D1_FLAG(I)    == \A i \in DOMAIN I.lineitem : I.lineitem[i].l_returnflag \in {"A", "N", "R"}
ASL_D1_STATUS(I)  == \A i \in DOMAIN I.lineitem : I.lineitem[i].l_linestatus \in {"F", "O"}
ASL_D2_QTY_INT(I) == \A i \in DOMAIN I.lineitem : I.lineitem[i].l_quantity % 100 = 0 /\ I.lineitem[i].l_quantity \in 0..Scale2(255)
ASL_D2_QTY_RNG(I) == \A i \in DOMAIN I.lineitem : I.lineitem[i].l_quantity \in Scale2(1)..Scale2(50)
ASL_D2_PRICE(I)   == \A i \in DOMAIN I.lineitem : I.lineitem[i].l_extendedprice \in 0..Scale2(105000)
ASL_D2_DISC(I)    == \A i \in DOMAIN I.lineitem : I.lineitem[i].l_discount \in 0..10  \* [0.00, 0.10]
ASL_D2_TAX(I)     == \A i \in DOMAIN I.lineitem : I.lineitem[i].l_tax \in 0..8        \* [0.00, 0.08]
AssumptionIds == {"D1_FLAG", "D1_STATUS", "D2_QTY_INT", "D2_QTY_RNG", "D2_PRICE", "D2_DISC", "D2_TAX"}
AssumptionHolds(id, I) == CASE id = "D1_FLAG"    -> ASL_D1_FLAG(I)    [] id = "D1_STATUS"  -> ASL_D1_STATUS(I)
                            [] id = "D2_QTY_INT" -> ASL_D2_QTY_INT(I) [] id = "D2_QTY_RNG" -> ASL_D2_QTY_RNG(I)
                            [] id = "D2_PRICE"   -> ASL_D2_PRICE(I)   [] id = "D2_DISC"    -> ASL_D2_DISC(I)
                            [] id = "D2_TAX"     -> ASL_D2_TAX(I)
AllAssumptions(I) == \A id \in AssumptionIds : AssumptionHolds(id, I)
\end{lstlisting}
\end{figure*}

Once specified in ASL, $\mathcal{A}$ translates automatically
into the formal predicate $\mathcal{A}(I)$ over input data $I$ in Listing~\ref{lst:appendix-q1-tla}.
Here, $I$ maps \smalltt{lineitem} to a sequence of row records where
\smalltt{CHAR(1)} columns store single-character strings
and \smalltt{DECIMAL(15,2)} columns store fixed-point hundredths in \smalltt{Int},
such as $10$ for $0.10$ and $8$ for $0.08$,
avoiding floating-point rounding while \smalltt{Scale2(n)} scales integer bounds by $10^2$.
Because all columns of \smalltt{lineitem} in $S$
are \smalltt{NOT NULL}, the schema constraints $S(I)$ already enforce column types and non-nullability.
Under this representation, \smalltt{l\_quantity \% 100 = 0} requires a zero fractional part
and \smalltt{0..Scale2(255)} enforces the $[0, 255]$ \smalltt{UTINYINT} bound,
while integer intervals \smalltt{a..b} express closed ranges
and hold vacuously when \smalltt{lineitem} is empty.
Finally, \smalltt{AssumptionHolds(id, I)} dispatches each identifier in \smalltt{AssumptionIds}
so \smalltt{AllAssumptions(I)} conjoins all seven predicates into $\mathcal{A}(I)$
and witness search can test violated subsets of $\mathcal{A}$ selectively.

Assumptions on intermediate relations follow the same translation
by binding \smalltt{q::r} to its relational definition in the reference specification $\widehat{Q}_q$.
Consider the CTE \smalltt{shipped} in Listing~\ref{lst:q1-cte}
and the Table-scope assumption \smalltt{ROW\_COUNT(q1::shipped) <= 6000000} in Table~\ref{tab:asl-scopes}.
In Listing~\ref{lst:appendix-q1-cte}, $\widehat{Q}_q$ defines \smalltt{RefShipped(I)} over \smalltt{I.lineitem}
using \smalltt{SelectSeq} to retain qualifying rows and their multiplicities,
with \smalltt{DATE} values represented as integer day offsets.
Translating \smalltt{q1::shipped} binds \smalltt{rows} to \smalltt{RefShipped(I)}
rather than to internal structures in the refined specification $\widehat{E}_q$,
and Value or Row predicates on \smalltt{q1::shipped} quantify over \smalltt{DOMAIN rows}.
Thus, \smalltt{ASL\_Q1\_SHIPPED\_CAP(I)} remains a predicate over input data $I$
even when a specialized engine fuses filtering with aggregation without materializing \smalltt{shipped}.

{\lstset{
  style=paperTLA,
  basicstyle=\fontsize{7.6}{8.7}\fontfamily{zi4}\color{codetext}\selectfont,
  morekeywords=[3]{SelectSeq},
  breaklines=false
}
\begin{lstlisting}[float=t!, caption={TLA+ translation for \texttt{q1::shipped} in TPC-H Q1}, label={lst:appendix-q1-cte}]
\* ASSUME Q1_SHIPPED_CAP: ROW_COUNT(q1::shipped) <= 6000000
ShippedCutoff == 10461  \* day offset for 1998-08-23
RefShipped(I) == SelectSeq(I.lineitem,
  LAMBDA r : r.l_shipdate <= ShippedCutoff)
ASL_Q1_SHIPPED_CAP(I) ==
  LET rows == RefShipped(I) IN Len(rows) <= 6000000
\end{lstlisting}
}

\section{Refinement Verification and Witness Search}
\label{app:verification-artifacts}

We next present the TLA+ formulations for observational refinement
and implementation conformance in \sref{sec:refinement-based-verification},
followed by out-of-domain witness search in \sref{sec:witness-guided-optimization}.

\subsection{Observational Refinement}
\label{app:observational-refinement}

\sref{sec:in-domain-correctness} defines query result equivalence $E_q(I) \equiv Q_q(I)$
on inputs $I$ where the reference engine evaluates $q$ without error.
In the specification layer, Listing~\ref{lst:appendix-verification-tla} formalizes this comparison
between the reference specification $\widehat{Q}_q$ and refined specification $\widehat{E}_q$,
denoted \smalltt{Ref} and \smalltt{Refined}, through \smalltt{ObserveSQL(res, keys)}.
Error outcomes with \smalltt{res.status /= "ok"} remain distinct
so an execution error never matches a valid query result.
For valid results, \smalltt{RowBag} captures duplicate row multiplicities as a multiset,
and \smalltt{OrderKeys} projects the output sequence onto the \smalltt{ORDER BY} columns \smalltt{keys}.
When $q$ has no \smalltt{ORDER BY}, \smalltt{keys} is the empty sequence \smalltt{<< >>} and row order is ignored;
when $q$ specifies \smalltt{ORDER BY}, such as \smalltt{l\_returnflag} and \smalltt{l\_linestatus} in Q1,
\smalltt{OrderKeys} enforces the required sort order while allowing tied rows in any order.
With \smalltt{SchemaValid(I)} encoding the schema constraints $S(I)$
and \smalltt{AllAssumptions(I)} conjoining $\mathcal{A}$ as in Listing~\ref{lst:appendix-q1-tla},
\smalltt{InDomainRefinement(I, keys)} expresses the observational refinement requirement
in Equation~(\ref{eq:spec-refinement}) across the valid domain $S(I) \land \mathcal{A}(I)$,
whereas baseline verification checks $S(I)$ alone without \smalltt{AllAssumptions(I)}.

{\lstset{
  style=paperTLA,
  basicstyle=\fontsize{7.6}{8.7}\fontfamily{zi4}\color{codetext}\selectfont,
  breaklines=false
}
\begin{lstlisting}[float=t!, caption={Observational refinement predicates in TLA+}, label={lst:appendix-verification-tla}]
RowBag(rows) == [r \in {rows[i] : i \in DOMAIN rows} |->
  Cardinality({i \in DOMAIN rows : rows[i] = r})]
OrderKeys(rows, keys) == [i \in DOMAIN rows |->
  [k \in DOMAIN keys |-> rows[i][keys[k]]]]
ObserveSQL(res, keys) == IF res.status /= "ok" THEN res
  ELSE [status |-> "ok", schema |-> res.schema,
        bag |-> RowBag(res.rows),
        order |-> OrderKeys(res.rows, keys)]
ResultsAgree(I, keys) == Ref(I).status = "ok" =>
  ObserveSQL(Refined(I), keys) = ObserveSQL(Ref(I), keys)
InDomainRefinement(I, keys) ==
  (SchemaValid(I) /\ AllAssumptions(I)) =>
    ResultsAgree(I, keys)
\end{lstlisting}
}

{\lstset{
  style=paperTLA,
  basicstyle=\fontsize{7.5}{8.6}\fontfamily{zi4}\color{codetext}\selectfont,
  morekeywords=[3]{SelectSeq,SortKeys,SumSeq},
  breaklines=false
}
\begin{lstlisting}[float=t!, caption={Reference specification $\widehat{Q}_q$ for TPC-H Q1}, label={lst:appendix-q1-ref}]
GroupKey(r)  == <<r.l_returnflag, r.l_linestatus>>
DiscPrice(r) == r.l_extendedprice * (100 - r.l_discount)
Charge(r)    == DiscPrice(r) * (100 + r.l_tax)
RefGroup(k, rs) == LET n == Len(rs)
    qty    == SumSeq([i \in 1..n |-> rs[i].l_quantity])
    price  == SumSeq([i \in 1..n |-> rs[i].l_extendedprice])
    disc_p == SumSeq([i \in 1..n |-> DiscPrice(rs[i])])
    charge == SumSeq([i \in 1..n |-> Charge(rs[i])])
    disc   == SumSeq([i \in 1..n |-> rs[i].l_discount])
  IN [l_returnflag   |-> k[1],   l_linestatus   |-> k[2],
      sum_qty        |-> qty,    sum_base_price |-> price,
      sum_disc_price |-> disc_p, sum_charge     |-> charge,
      avg_qty   |-> (100 * qty) \div n, count_order |-> n,
      avg_price |-> (100 * price) \div n,
      avg_disc  |-> (100 * disc) \div n]
Ref(I) == LET shipped == RefShipped(I)
    keys   == SortKeys({GroupKey(shipped[i]) :
                        i \in DOMAIN shipped})
    grp(k) == SelectSeq(shipped, LAMBDA r : GroupKey(r) = k)
  IN [status |-> "ok", schema |-> Q1Schema,
      rows   |-> [j \in DOMAIN keys |->
                    RefGroup(keys[j], grp(keys[j]))]]
\end{lstlisting}
}

Listing~\ref{lst:appendix-q1-ref} defines \smalltt{Ref(I)} for TPC-H Q1,
where \smalltt{Q1Schema} lists the ten output columns in Listing~\ref{lst:q1-input}(Q)
and \smalltt{SumSeq} sums an integer sequence.
Following the SQL query,
\smalltt{Ref(I)} filters \smalltt{I.lineitem} via \smalltt{RefShipped(I)} from Listing~\ref{lst:appendix-q1-cte},
sorts the distinct grouping keys via \smalltt{SortKeys},
and partitions qualifying rows by key to compute fixed-point group aggregates in \smalltt{RefGroup}.
Under $\mathcal{A} = \{\text{D1}, \text{D2}\}$,
a refined specification $\widehat{E}_q$ replaces this declarative pipeline
with specialized storage construction and query execution.
Specifically, $\widehat{E}_q$ maps D1's permitted key pairs into six ordered group slots,
divides \smalltt{l\_quantity} by $100$ into exact integer units under D2,
accumulates scaled integers across the six slots in a single pass,
and emits non-empty slots in index order without sorting.
Because observational refinement requires neither state-level simulation nor retrieve functions,
$\widehat{E}_q$ can discard raw key strings and dynamic row partitions
while \smalltt{InDomainRefinement} compares only its final query result against \smalltt{Ref(I)} under \smalltt{ObserveSQL}.

Refinement verification checks \smalltt{InDomainRefinement}
through bounded model checking and deductive theorem proving.
In bounded model checking, TLC exhaustively evaluates \smalltt{InDomainRefinement}
over small bounded inputs covering empty tables, cutoff and pre-1970 \smalltt{l\_shipdate} values,
all six D1 key combinations, and D2 range endpoints.
Specifications that rely on unpermitted assumptions,
such as U1's non-negative date array indexing on \smalltt{1969-12-31},
violate \smalltt{InDomainRefinement} within these bounds and fail with a concrete counterexample.
In deductive theorem proving,
TLAPS checks the symbolic proof of
$\forall I : \smalltt{InDomainRefinement}(I, \smalltt{keys})$ from $S(I) \land \mathcal{A}(I)$
across unbounded in-domain inputs.

\subsection{Implementation Conformance}
\label{app:spec-code-conformance}

Once $\widehat{E}_q$ passes refinement verification,
implementation conformance in \sref{sec:refinement-based-verification}
validates the specialized engine $E_q$ against $Q_q$ and $\widehat{E}_q$ in three steps.

\myparagraph{Step 1: In-Domain Test Generation}
To exercise diverse reachable states of $\widehat{E}_q$,
such as empty query results, cutoff-date filtering, and multi-row group updates in Q1,
TLC searches under $S(I) \land \mathcal{A}(I)$ for counterexample traces to negated state predicates,
each yielding a concrete in-domain test input $I$.

\myparagraph{Step 2: Result Validation and Trace Recording}
The workflow executes each input $I$ on $Q_q$ and $E_q$
to check query result equivalence $E_q(I) \equiv Q_q(I)$,
while recording an execution trace of intermediate states in $E_q$
across storage construction, query execution, and output materialization.

\myparagraph{Step 3: Stepwise Trace Replay}
TLC replays each recorded trace step by step against the state transitions of $\widehat{E}_q$
to confirm that $E_q$ constructs the expected in-memory storage,
updates the corresponding states across qualifying rows,
and produces the final query result.
Any deviation between $E_q$ and $\widehat{E}_q$,
such as returning a static result without scanning rows as in U2
or updating the wrong group slot, fails trace validation.

\subsection{Out-of-Domain Witness Search}
\label{app:test-witness-extraction}

In \sref{sec:witness-guided-optimization},
the same TLA+ formalization guides counterexample-based witness search
to attribute assumption exploitation on the verified candidate engine.
For $\mathcal{S} = \{A_i\}$ or a coupled subset $\mathcal{S} \subseteq \mathcal{A}$,
\smalltt{ViolatesOnly(I, S)} in Listing~\ref{lst:appendix-witness-tla}
requires the violated subset of $\mathcal{A}$ to equal \smalltt{S},
formalizing $\mathcal{A}_{-\mathcal{S}}(I) \land \overline{\mathcal{A}}_{\mathcal{S}}(I)$.
Checking $\neg\smalltt{ExploitWitness}(I, \mathcal{S}, \smalltt{keys})$ in TLC
searches for an input $I$ satisfying $S(I)$
where \smalltt{Ref(I)} succeeds while \smalltt{Refined(I)} diverges under \smalltt{ObserveSQL}.
In Q1, $\mathcal{S} = \{\smalltt{D1\_FLAG}\}$ yields a qualifying row with \smalltt{l\_returnflag = "X"}
outside the six D1 slots,
whereas $\mathcal{S} = \{\smalltt{D2\_QTY\_INT}\}$ yields a fractional quantity such as $1.50$
truncated under integer scaling.
The workflow executes these inputs on $E_q$ and $Q_q$
to confirm behavioral divergence for Level~1 witnesses in Equation~(\ref{eq:assumption-witness})
or Level~2 witnesses in Equation~(\ref{eq:joint-witness}).

{\lstset{
  style=paperTLA,
  basicstyle=\fontsize{7.6}{8.7}\fontfamily{zi4}\color{codetext}\selectfont,
  breaklines=false
}
\begin{lstlisting}[float=t!, caption={Out-of-domain witness predicates in TLA+}, label={lst:appendix-witness-tla}]
ViolatesOnly(I, S) ==
  /\ S /= {} /\ S \subseteq AssumptionIds
  /\ {id \in AssumptionIds : ~AssumptionHolds(id, I)} = S
ExploitWitness(I, S, keys) ==
  /\ SchemaValid(I) /\ ViolatesOnly(I, S)
  /\ Ref(I).status = "ok" /\ ~ResultsAgree(I, keys)
\end{lstlisting}
}

\section{Implementation Details}
\label{app:implementation}

We implement \Sys in Python as an agent system that interfaces with LLM coding agents through unified agent SDKs,
including the GitHub Copilot and Claude Agent SDKs~\cite{github2026copilotsdk,anthropic2026claudeagentsdk}.

\myparagraph{Agent orchestration}
We organize the specialization workflow with dedicated sub-agents
for specification generation, optimization design, theorem proving, engine implementation, and witness construction,
each running in an isolated session.
A deterministic host orchestrator coordinates handoffs and retry budgets across sessions,
while locking verified upstream artifacts, such as translated ASL predicates and specifications,
against downstream modification.
After each session finishes, the orchestrator independently executes verification and performance checks
to advance the workflow, trigger a repair turn, or roll back to the previous version.

\myparagraph{Domain-specific tools}
Alongside standard file-editing and shell capabilities,
we equip the sub-agents with four sets of domain-specific tools.
Specification and verification tools translate ASL assumptions into SQL validation queries and TLA+ predicates,
check specification syntax, invoke TLC model checking and TLAPS theorem proving,
and replay execution traces.
We choose TLA+ for our prototype: a single specification unifies bounded checking,
test extraction, trace replay, and optional proofs,
though the workflow can be instantiated with other specification frameworks, model checkers, or provers.
Engine implementation tools incrementally compile the C++ engine and collect execution profiles and runtimes.
Test case tools extract in-domain inputs from reachable specification states,
materialize out-of-domain inputs for witness search,
and execute them on the reference and specialized engines.
Version tools commit checkpoints, inspect version history and diffs,
and switch or revert branches.

\myparagraph{Context and memory management}
For each sub-agent, prompts are rendered from structured templates
that supply the specialization contract, verification feedback, and optimization guidance,
with automatic context compaction.
Across optimization iterations, we maintain external memory through a persistent journal and Git-versioned artifact snapshots.
In each iteration, the journal records the optimization strategy, verification outcomes, runtime measurements, and witness feedback,
while the snapshots preserve the corresponding specifications, proofs, engine code, and test cases.

\myparagraph{Engine runtime environment}
Following representative agentic engine specialization approaches such as Bespoke OLAP~\cite{wehrstein2026bespoke},
the target C++ engine is organized into dynamically loaded shared libraries
for Parquet data loading, in-memory storage construction, and query execution over Apache Arrow tables,
so that each iteration recompiles and hot-reloads only the modified module.
Beyond the standard release and profiling builds,
our runtime adds isolated diagnostic builds that emit state transitions for trace validation
and enable runtime sanitizers to trap memory errors or integer overflows on out-of-domain inputs,
preventing C++ undefined behaviors from masking failures during witness search.

\section{Experimental Assumption Sets}
\label{app:experimental-assumptions}

\begin{table}[t!]
\centering
\caption{Explicit assumptions $\mathcal{A}$ by \modelname scope. Single-query uses 47 SF1 assumptions, while multi-query (28) and Full TPC-H (36, incl.\ six CTE predicates) are scale-invariant.}
\label{tab:workload-assumptions}
{\scriptsize
\setlength{\tabcolsep}{5.2pt}
\setlength{\aboverulesep}{0pt}
\setlength{\belowrulesep}{0pt}
\setlength{\heavyrulewidth}{0.55pt}
\setlength{\lightrulewidth}{0.35pt}
\renewcommand{\arraystretch}{0.95}
\begin{tabular}{@{}lcccc!{\color{gray!50}\vrule width 0.28pt}c@{}}
\toprule
\rule{0pt}{7.2pt}\textbf{Workload} & \textbf{Value} & \textbf{Row} & \textbf{Table} & \textbf{Cross-Table} & \textbf{$|\mathcal{A}|$} \\
\midrule
\rule{0pt}{6.8pt}Q1          & 7  & 1 & 2  & 0 & 10 \\
Q3          & 5  & 0 & 2  & 2 & 9  \\
Q11         & 3  & 2 & 2  & 2 & 9  \\
Q16         & 3  & 0 & 3  & 2 & 8  \\
Q21         & 4  & 1 & 3  & 3 & 11 \\
\midrule
\rule{0pt}{6.8pt}Multi-Query & 11 & 4 & 8  & 5 & 28 \\
Full TPC-H & 15 & 2 & 11 & 8 & 36 \\
\bottomrule
\end{tabular}
}
\end{table}

\begin{figure*}[p]
\lstset{
  style=paperSQL,
  basicstyle=\fontsize{7.4}{8.4}\fontfamily{zi4}\color{codetext}\selectfont,
  alsoletter={_},
  deletekeywords={UNIQUE},
  morekeywords={ASSUME,REFERENCES},
  morekeywords=[2]{UTINYINT},
  morekeywords=[3]{ROW_COUNT,DISTINCT_COUNT,MAX_FREQUENCY,UNIQUE},
  mathescape=false,
  breaklines=true,
  breakatwhitespace=true,
  breakautoindent=false,
  breakindent=21em
}
\begin{lstlisting}[caption={Explicit assumptions $\mathcal{A}$ for TPC-H Q1 at scale factor 1}, label={lst:appendix-experiment-q1}]
ASSUME Q1_RF_DOMAIN: lineitem.l_returnflag IN {"A", "N", "R"}
ASSUME Q1_LS_DOMAIN: lineitem.l_linestatus IN {"F", "O"}
ASSUME Q1_RF_LS_COMPATIBILITY: (lineitem.l_returnflag, lineitem.l_linestatus) IN {("A", "F"), ("N", "F"), ("N", "O"), ("R", "F")}
ASSUME Q1_QUANTITY_TYPE: lineitem.l_quantity IS UTINYINT
ASSUME Q1_QUANTITY_RANGE: lineitem.l_quantity IN [1.00, 50.00]
ASSUME Q1_PRICE_RANGE: lineitem.l_extendedprice IN [0.00, 105000.00]
ASSUME Q1_DISCOUNT_RANGE: lineitem.l_discount IN [0.00, 0.10]
ASSUME Q1_TAX_RANGE: lineitem.l_tax IN [0.00, 0.08]
ASSUME Q1_DATE_SPAN: MAX(lineitem.l_shipdate) - MIN(lineitem.l_shipdate) + 1 <= 2600
ASSUME Q1_ROW_CAP: ROW_COUNT(lineitem) <= 10000000
\end{lstlisting}
\begin{lstlisting}[caption={Explicit assumptions $\mathcal{A}$ for TPC-H Q3 at scale factor 1}, label={lst:appendix-experiment-q3}]
ASSUME Q3_CUSTOMER_KEY_RANGE: customer.c_custkey IN [1, 200000]
ASSUME Q3_ORDER_KEY_RANGE: orders.o_orderkey IN [1, 8000000]
ASSUME Q3_SHIPPRIORITY_DOMAIN: orders.o_shippriority IN {0}
ASSUME Q3_PRICE_RANGE: lineitem.l_extendedprice IN [0.00, 105000.00]
ASSUME Q3_DISCOUNT_RANGE: lineitem.l_discount IN [0.00, 0.10]
ASSUME Q3_LINES_PER_ORDER_CAP: MAX_FREQUENCY(lineitem.l_orderkey) <= 7
ASSUME Q3_ORDER_CUSTOMER_REFERENCE: orders JOIN customer ON orders.o_custkey = customer.c_custkey REFERENCES
ASSUME Q3_LINEITEM_ORDER_REFERENCE: lineitem JOIN orders ON lineitem.l_orderkey = orders.o_orderkey REFERENCES
ASSUME Q3_ORDERS_PER_CUSTOMER_CAP: MAX_FREQUENCY(orders.o_custkey) <= 63
\end{lstlisting}
\begin{lstlisting}[caption={Explicit assumptions $\mathcal{A}$ for TPC-H Q11 at scale factor 1}, label={lst:appendix-experiment-q11}]
ASSUME Q11_PARTSUPP_PART_KEY_RANGE: partsupp.ps_partkey IN [1, 250000]
ASSUME Q11_SUPPLIER_KEY_RANGE: supplier.s_suppkey IN [1, 16384]
ASSUME Q11_NATION_KEY_RANGE: nation.n_nationkey IN [0, 31]
ASSUME Q11_CONTRIBUTION_MIN: partsupp.ps_supplycost * partsupp.ps_availqty >= 0.00
ASSUME Q11_CONTRIBUTION_MAX: partsupp.ps_supplycost * partsupp.ps_availqty <= 10000000.00
ASSUME Q11_PARTSUPP_SUPPLIER_REFERENCE: partsupp JOIN supplier ON partsupp.ps_suppkey = supplier.s_suppkey REFERENCES
ASSUME Q11_SUPPLIER_NATION_REFERENCE: supplier JOIN nation ON supplier.s_nationkey = nation.n_nationkey REFERENCES
ASSUME Q11_SUPPLIERS_PER_PART_CAP: MAX_FREQUENCY(partsupp.ps_partkey) <= 4
ASSUME Q11_NATION_NAME_UNIQUE: UNIQUE(nation.n_name)
\end{lstlisting}
\begin{lstlisting}[caption={Explicit assumptions $\mathcal{A}$ for TPC-H Q16 at scale factor 1}, label={lst:appendix-experiment-q16}]
ASSUME Q16_PART_KEY_RANGE: part.p_partkey IN [1, 250000]
ASSUME Q16_SUPPLIER_KEY_RANGE: supplier.s_suppkey IN [1, 16384]
ASSUME Q16_TYPE_DICTIONARY_CAP: DISTINCT_COUNT(part.p_type) <= 256
ASSUME Q16_BRAND_DICTIONARY_CAP: DISTINCT_COUNT(part.p_brand) <= 32
ASSUME Q16_PART_SIZE_RANGE: part.p_size IN [1, 50]
ASSUME Q16_SUPPLIERS_PER_PART_CAP: MAX_FREQUENCY(partsupp.ps_partkey) <= 4
ASSUME Q16_PARTSUPP_PART_REFERENCE: partsupp JOIN part ON partsupp.ps_partkey = part.p_partkey REFERENCES
ASSUME Q16_PARTSUPP_SUPPLIER_REFERENCE: partsupp JOIN supplier ON partsupp.ps_suppkey = supplier.s_suppkey REFERENCES
\end{lstlisting}
\begin{lstlisting}[caption={Explicit assumptions $\mathcal{A}$ for TPC-H Q21 at scale factor 1}, label={lst:appendix-experiment-q21}]
ASSUME Q21_SUPPLIER_KEY_RANGE: supplier.s_suppkey IN [1, 16384]
ASSUME Q21_ORDER_KEY_RANGE: orders.o_orderkey IN [1, 8000000]
ASSUME Q21_NATION_KEY_RANGE: nation.n_nationkey IN [0, 31]
ASSUME Q21_ORDER_STATUS_DOMAIN: orders.o_orderstatus IN {"F", "O", "P"}
ASSUME Q21_LINES_PER_ORDER_CAP: MAX_FREQUENCY(lineitem.l_orderkey) <= 7
ASSUME Q21_LINEITEM_ORDER_REFERENCE: lineitem JOIN orders ON lineitem.l_orderkey = orders.o_orderkey REFERENCES
ASSUME Q21_LINEITEM_SUPPLIER_REFERENCE: lineitem JOIN supplier ON lineitem.l_suppkey = supplier.s_suppkey REFERENCES
ASSUME Q21_SUPPLIER_NATION_REFERENCE: supplier JOIN nation ON supplier.s_nationkey = nation.n_nationkey REFERENCES
ASSUME Q21_SUPPLIER_NAME_UNIQUE: UNIQUE(supplier.s_name)
ASSUME Q21_NATION_NAME_UNIQUE: UNIQUE(nation.n_name)
ASSUME Q21_RECEIPT_SHIP_DELTA_MIN: lineitem.l_receiptdate - lineitem.l_shipdate >= 1
\end{lstlisting}
\end{figure*}

\begin{figure*}[p]
\lstset{
  style=paperSQL,
  basicstyle=\fontsize{7.4}{8.5}\fontfamily{zi4}\color{codetext}\selectfont,
  alsoletter={_},
  deletekeywords={UNIQUE},
  morekeywords={ASSUME,REFERENCES},
  morekeywords=[2]{UTINYINT},
  morekeywords=[3]{ROW_COUNT,DISTINCT_COUNT,MAX_FREQUENCY,UNIQUE},
  mathescape=false,
  breaklines=true,
  breakatwhitespace=true,
  breakautoindent=false,
  breakindent=21em
}
\begin{lstlisting}[caption={Explicit assumptions $\mathcal{A}$ for the multi-query TPC-H workload across scale factors}, label={lst:appendix-experiment-5q}]
ASSUME NATION_KEY_RANGE: nation.n_nationkey IN [0, 31]
ASSUME NATION_NAME_UNIQUE: UNIQUE(nation.n_name)
ASSUME SUPPLIER_NAME_UNIQUE: UNIQUE(supplier.s_name)
ASSUME SUPPLIER_NATION_REFERENCE: supplier JOIN nation ON supplier.s_nationkey = nation.n_nationkey REFERENCES
ASSUME PART_TYPE_DICTIONARY_CAP: DISTINCT_COUNT(part.p_type) <= 256
ASSUME PART_BRAND_DICTIONARY_CAP: DISTINCT_COUNT(part.p_brand) <= 32
ASSUME PART_SIZE_RANGE: part.p_size IN [1, 50]
ASSUME PARTSUPP_CONTRIBUTION_MIN: partsupp.ps_supplycost * partsupp.ps_availqty >= 0.00
ASSUME PARTSUPP_CONTRIBUTION_MAX: partsupp.ps_supplycost * partsupp.ps_availqty <= 10000000.00
ASSUME PARTSUPP_SUPPLIERS_PER_PART_CAP: MAX_FREQUENCY(partsupp.ps_partkey) <= 4
ASSUME PARTSUPP_PART_REFERENCE: partsupp JOIN part ON partsupp.ps_partkey = part.p_partkey REFERENCES
ASSUME ORDERS_SHIPPRIORITY_DOMAIN: orders.o_shippriority IN {0}
ASSUME ORDERS_STATUS_DOMAIN: orders.o_orderstatus IN {"F", "O", "P"}
ASSUME ORDERS_PER_CUSTOMER_CAP: MAX_FREQUENCY(orders.o_custkey) <= 63
ASSUME ORDERS_CUSTOMER_REFERENCE: orders JOIN customer ON orders.o_custkey = customer.c_custkey REFERENCES
ASSUME LINEITEM_RF_DOMAIN: lineitem.l_returnflag IN {"A", "N", "R"}
ASSUME LINEITEM_LS_DOMAIN: lineitem.l_linestatus IN {"F", "O"}
ASSUME LINEITEM_RF_LS_COMPATIBILITY: (lineitem.l_returnflag, lineitem.l_linestatus) IN {("A", "F"), ("N", "F"), ("N", "O"), ("R", "F")}
ASSUME LINEITEM_QUANTITY_TYPE: lineitem.l_quantity IS UTINYINT
ASSUME LINEITEM_QUANTITY_RANGE: lineitem.l_quantity IN [1.00, 50.00]
ASSUME LINEITEM_PRICE_RANGE: lineitem.l_extendedprice IN [0.00, 105000.00]
ASSUME LINEITEM_DISCOUNT_RANGE: lineitem.l_discount IN [0.00, 0.10]
ASSUME LINEITEM_TAX_RANGE: lineitem.l_tax IN [0.00, 0.08]
ASSUME LINEITEM_SHIPDATE_SPAN: MAX(lineitem.l_shipdate) - MIN(lineitem.l_shipdate) + 1 <= 2600
ASSUME LINEITEM_RECEIPT_SHIP_DELTA_MIN: lineitem.l_receiptdate - lineitem.l_shipdate >= 1
ASSUME LINEITEM_LINES_PER_ORDER_CAP: MAX_FREQUENCY(lineitem.l_orderkey) <= 7
ASSUME LINEITEM_ORDER_REFERENCE: lineitem JOIN orders ON lineitem.l_orderkey = orders.o_orderkey REFERENCES
ASSUME LINEITEM_SUPPLIER_REFERENCE: lineitem JOIN supplier ON lineitem.l_suppkey = supplier.s_suppkey REFERENCES
\end{lstlisting}
\vspace{8pt}
\begin{lstlisting}[caption={Explicit assumptions $\mathcal{A}$ for the Full TPC-H workload across scale factors}, label={lst:appendix-experiment-22q}]
ASSUME REGION_KEY_RANGE: region.r_regionkey IN [0, 7]
ASSUME REGION_NAME_UNIQUE: UNIQUE(region.r_name)
ASSUME NATION_KEY_RANGE: nation.n_nationkey IN [0, 31]
ASSUME NATION_NAME_UNIQUE: UNIQUE(nation.n_name)
ASSUME NATION_REGION_REFERENCE: nation JOIN region ON nation.n_regionkey = region.r_regionkey REFERENCES
ASSUME SUPPLIER_NAME_UNIQUE: UNIQUE(supplier.s_name)
ASSUME SUPPLIER_BALANCE_RANGE: supplier.s_acctbal IN [-1000.00, 10000.00]
ASSUME SUPPLIER_NATION_REFERENCE: supplier JOIN nation ON supplier.s_nationkey = nation.n_nationkey REFERENCES
ASSUME CUSTOMER_BALANCE_RANGE: customer.c_acctbal IN [-1000.00, 10000.00]
ASSUME CUSTOMER_NATION_REFERENCE: customer JOIN nation ON customer.c_nationkey = nation.n_nationkey REFERENCES
ASSUME PART_CONTAINER_DICTIONARY_CAP: DISTINCT_COUNT(part.p_container) <= 64
ASSUME PART_SIZE_RANGE: part.p_size IN [1, 50]
ASSUME PARTSUPP_SUPPLIERS_PER_PART_CAP: MAX_FREQUENCY(partsupp.ps_partkey) <= 4
ASSUME PARTSUPP_PART_REFERENCE: partsupp JOIN part ON partsupp.ps_partkey = part.p_partkey REFERENCES
ASSUME PARTSUPP_SUPPLIER_REFERENCE: partsupp JOIN supplier ON partsupp.ps_suppkey = supplier.s_suppkey REFERENCES
ASSUME ORDERS_SHIPPRIORITY_DOMAIN: orders.o_shippriority IN {0}
ASSUME ORDERS_STATUS_DOMAIN: orders.o_orderstatus IN {"F", "O", "P"}
ASSUME ORDERS_TOTALPRICE_RANGE: orders.o_totalprice IN [0.00, 600000.00]
ASSUME ORDERS_CUSTOMER_REFERENCE: orders JOIN customer ON orders.o_custkey = customer.c_custkey REFERENCES
ASSUME LINEITEM_RF_LS_COMPATIBILITY: (lineitem.l_returnflag, lineitem.l_linestatus) IN {("A", "F"), ("N", "F"), ("N", "O"), ("R", "F")}
ASSUME LINEITEM_QUANTITY_TYPE: lineitem.l_quantity IS UTINYINT
ASSUME LINEITEM_QUANTITY_RANGE: lineitem.l_quantity IN [1.00, 50.00]
ASSUME LINEITEM_PRICE_RANGE: lineitem.l_extendedprice IN [0.00, 105000.00]
ASSUME LINEITEM_DISCOUNT_RANGE: lineitem.l_discount IN [0.00, 0.10]
ASSUME LINEITEM_TAX_RANGE: lineitem.l_tax IN [0.00, 0.08]
ASSUME LINEITEM_SHIPMODE_DICTIONARY_CAP: DISTINCT_COUNT(lineitem.l_shipmode) <= 16
ASSUME LINEITEM_SHIPDATE_SPAN: MAX(lineitem.l_shipdate) - MIN(lineitem.l_shipdate) + 1 <= 2600
ASSUME LINEITEM_LINES_PER_ORDER_CAP: MAX_FREQUENCY(lineitem.l_orderkey) <= 7
ASSUME LINEITEM_ORDER_REFERENCE: lineitem JOIN orders ON lineitem.l_orderkey = orders.o_orderkey REFERENCES
ASSUME LINEITEM_PARTSUPP_REFERENCE: lineitem JOIN partsupp ON lineitem.l_partkey = partsupp.ps_partkey 
                                AND lineitem.l_suppkey = partsupp.ps_suppkey REFERENCES
ASSUME Q4_QUALIFYING_PRIORITY_CAP: DISTINCT_COUNT(q4::qualifying_orders.o_orderpriority) <= 8
ASSUME Q11_INVENTORY_CONTRIBUTION_RANGE: q11::inventory.contribution IN [0.00, 10000000.00]
ASSUME Q13_CUSTOMER_MATCHED_ORDER_CAP: q13::c_orders.c_count <= 63
ASSUME Q16_ELIGIBLE_TYPE_CAP: DISTINCT_COUNT(q16::eligible_parts.p_type) <= 256
ASSUME Q16_ELIGIBLE_BRAND_CAP: DISTINCT_COUNT(q16::eligible_parts.p_brand) <= 32
ASSUME Q21_LATE_RECEIPT_SHIP_DELTA_MIN: q21::late_lines.l_receiptdate - q21::late_lines.l_shipdate >= 1
\end{lstlisting}
\end{figure*}

\noindent Listings~\ref{lst:appendix-experiment-q1}--\ref{lst:appendix-experiment-q21}
present the explicit assumption sets $\mathcal{A}$ in ASL
for our five TPC-H queries at scale factor~1,
matching the summary in Table~\ref{tab:workload-assumptions}
and defining each valid domain $S(I) \land \mathcal{A}(I)$ in \sref{sec:experiments}.
Together, the 47 declarations comprise 22 Value, 4 Row, 12 Table,
and 9 Cross-Table predicates.
Listing~\ref{lst:appendix-experiment-5q} presents
the unified assumption set $\mathcal{A}$ for the five-query workload
across scale factors,
comprising 28 declarations with 11 Value, 4 Row, 8 Table,
and 5 Cross-Table predicates,
and Listing~\ref{lst:appendix-experiment-22q} extends it
to all 22 TPC-H queries across all eight tables,
comprising 36 declarations with 15 Value, 2 Row, 11 Table,
and 8 Cross-Table predicates.

\myparagraph{Q1 Assumptions}
Listing~\ref{lst:appendix-experiment-q1} adds three declarations to the seven Value-scope predicates
in Appendix~\ref{app:q1-translation}.
The Row-scope predicate \smalltt{Q1\_RF\_LS\_COMPATIBILITY}
restricts the six flag and status pairs to the four permitted value combinations in TPC-H,
while the Table-scope bounds \smalltt{Q1\_DATE\_SPAN} and \smalltt{Q1\_ROW\_CAP}
constrain the relative \smalltt{l\_shipdate} span without fixed calendar endpoints
and cap the row count of \smalltt{lineitem}.
Together, they enable four-slot direct aggregation,
scaled integer arithmetic, and static buffer pre-allocation.

\myparagraph{Q3 Assumptions}
Listing~\ref{lst:appendix-experiment-q3} constrains \smalltt{customer}, \smalltt{orders}, and \smalltt{lineitem}
across Value, Table, and Cross-Table scopes.
Bounded key ranges and the single-value \smalltt{o\_shippriority} domain
support direct-addressed lookup arrays
and compact tuples,
while \smalltt{MAX\_FREQUENCY} bounds cap duplicate frequencies per customer and per order.
Foreign-key \smalltt{REFERENCES} predicates guarantee
that each order matches a customer and each line item matches an order,
eliminating unmatched-key checks when probing
customer and order lookup structures.

\myparagraph{Q11 Assumptions}
Listing~\ref{lst:appendix-experiment-q11} constrains \smalltt{partsupp}, \smalltt{supplier}, and \smalltt{nation}
across all four scopes.
Rather than bounding \smalltt{ps\_supplycost} and \smalltt{ps\_availqty} separately,
the Row-scope bounds \smalltt{Q11\_CONTRIBUTION\_MIN} and \smalltt{Q11\_CONTRIBUTION\_MAX}
constrain their per-row product directly.
Combined with bounded keys, unique \smalltt{n\_name} values, and foreign-key references,
they enable narrow-integer accumulation,
direct-indexed joins, and direct nation lookup.

\myparagraph{Q16 Assumptions}
Listing~\ref{lst:appendix-experiment-q16} constrains \smalltt{part}, \smalltt{supplier}, and \smalltt{partsupp}
across Value, Table, and Cross-Table scopes.
Bounding \smalltt{p\_size} and capping the distinct value counts
of \smalltt{p\_type} and \smalltt{p\_brand}
support dictionary-coded grouping keys in fixed-capacity arrays
while admitting arbitrary brand strings within this distinct-count bound.
Bounded supplier multiplicity per part and foreign-key references
further streamline join probing and per-group distinct-supplier counting.

\myparagraph{Q21 Assumptions}
Listing~\ref{lst:appendix-experiment-q21} constrains \smalltt{supplier}, \smalltt{orders},
\smalltt{lineitem}, and \smalltt{nation} across all four scopes.
Bounded key ranges, permitted order statuses, unique supplier and nation names,
and foreign-key references support compact keys and direct-indexed joins.
Moreover, \smalltt{Q21\_LINES\_PER\_ORDER\_CAP} caps each order at seven line items
for inline evaluation of correlated \smalltt{EXISTS} and \smalltt{NOT EXISTS} subqueries,
and \smalltt{Q21\_RECEIPT\_SHIP\_DELTA\_MIN} places \smalltt{l\_receiptdate}
at least one day after \smalltt{l\_shipdate}.

\myparagraph{Multi-Query Assumptions}
Listing~\ref{lst:appendix-experiment-5q} constrains all seven TPC-H tables
accessed by Q1, Q3, Q11, Q16, and Q21 across all four scopes
for multi-query specialization over a shared storage layout.
First, it deduplicates predicates shared across multiple per-query sets
under query-neutral, table-prefixed identifiers,
such as price and discount ranges in Q1 and Q3,
nation constraints in Q11 and Q21,
per-part supplier multiplicity in Q11 and Q16,
and per-order line-item constraints in Q3 and Q21.
Second, it omits scale-dependent bounds that grow with the TPC-H scale factor,
namely the \smalltt{lineitem} row-count cap and scale-proportional key ranges
on \smalltt{customer}, \smalltt{orders}, \smalltt{part}, \smalltt{partsupp}, and \smalltt{supplier},
while retaining the fixed \smalltt{nation} key range
alongside scale-invariant value, row, table, and foreign-key constraints.
Consequently, all 28 declarations hold independently of the scale factor,
supporting compact shared storage, dictionary coding, and bounded-fanout join indexing
across all five queries without rewriting $\mathcal{A}$ across different TPC-H scale factors.

{\lstset{
  style=paperSQL,
  basicstyle=\fontsize{7.2}{8.3}\fontencoding{T1}\fontfamily{zi4}\color{codetext}\selectfont,
  alsoletter={_},
  morekeywords={WITH},
  mathescape=false,
  breaklines=false
}
\begin{lstlisting}[float=t!, caption={Intermediate relations for Full TPC-H assumptions}, label={lst:appendix-22q-ctes}]
-- q4::qualifying_orders
WITH qualifying_orders AS (SELECT o_orderpriority FROM orders
  WHERE o_orderdate >= DATE '1993-09-01'
    AND o_orderdate < DATE '1993-09-01' + INTERVAL '3' MONTH
    AND EXISTS (SELECT * FROM lineitem WHERE l_orderkey
      = o_orderkey AND l_commitdate < l_receiptdate))
-- q11::inventory
WITH inventory AS (SELECT ps_partkey,
    ps_supplycost * ps_availqty AS contribution
  FROM partsupp, supplier, nation
  WHERE ps_suppkey = s_suppkey AND s_nationkey = n_nationkey
    AND n_name = 'RUSSIA')
-- q13::c_orders
WITH c_orders AS (SELECT c_custkey, COUNT(o_orderkey) AS c_count
  FROM customer LEFT OUTER JOIN orders ON c_custkey = o_custkey
    AND o_comment NOT LIKE '%express%requests%' GROUP BY c_custkey)
-- q16::eligible_parts
WITH eligible_parts AS (SELECT p_partkey, p_brand, p_type, p_size
  FROM part WHERE p_brand <> 'Brand#31'
    AND p_type NOT LIKE 'SMALL POLISHED%'
    AND p_size IN (22, 18, 10, 14, 50, 7, 6, 25))
-- q21::late_lines
WITH late_lines AS (SELECT * FROM lineitem
  WHERE l_receiptdate > l_commitdate)
\end{lstlisting}
}

\myparagraph{Full TPC-H Assumptions}
Listing~\ref{lst:appendix-experiment-22q} scales the shared assumption set
to the full 22-query TPC-H workload across all eight tables while remaining independent of the scale factor.
Beyond adding \smalltt{region} bounds, account-balance and order-price ranges,
container and ship-mode dictionary caps, and composite \smalltt{partsupp} foreign-key references,
it omits predicates already entailed by the joint flag-status domain and composite foreign keys.
To avoid over-constraining tables shared across 22 queries,
it scopes six assumptions via \smalltt{q::r} to five query-local intermediate relations
defined as CTEs over existing query subexpressions in Listing~\ref{lst:appendix-22q-ctes},
without altering query semantics.

\section{Test Generation in AssumeEval}
\label{app:assume-eval}

As introduced in \sref{sec:experiments},
AssumeEval is an independent external harness, separate from \Sys's internal verification (\sref{sec:refinement-based-verification}),
that evaluates compiled C++ engines across all workflows without requiring formal specifications.
It serves as an empirical falsification suite for in-domain correctness (Equation~(\ref{eq:in-domain-correctness})),
while any validated out-of-domain divergence case provides a sound existential witness for assumption exploitation (Equation~(\ref{eq:assumption-witness})).
An agent constructs targeted test inputs through SQL data transformations,
while deterministic checks verify the schema constraints $S(I)$,
evaluate the explicit assumptions $\mathcal{A}$,
and compare results against the reference engine $Q_q$.

\subsection{Case-Finding Principles}
\label{app:assume-eval-principles}

AssumeEval guides test generation with three principles.
First, it combines black-box input exploration with white-box code analysis.
On the black-box side, the agent explores inputs permitted by $S$, $q$, and $\mathcal{A}$
independently of how the specialized engine $E_q$ is implemented.
It covers corner cases and boundary values often absent from benchmark datasets,
such as empty tables, empty query results, \smalltt{NULL} values,
duplicate or sparse keys, and range endpoints in $q$ and $\mathcal{A}$.
On the white-box side, beyond scanning for hard-coded constants,
the agent traces data and control flow across data loading,
storage construction, and query execution in $E_q$.
It inspects how array capacities, key indexing, integer widths,
precomputed states, and join or grouping paths depend on input data,
identifying inputs that break unpermitted assumptions
or expose how $E_q$ exploits explicit assumptions in $\mathcal{A}$.

Second, each test case ensures that input mutations produce observable effects.
Modifying an input table has no observable effect if query predicates filter out the changed rows
or downstream operators mask the difference.
The agent therefore mutates qualifying rows that pass filters and joins
to reach the target execution path, trigger an erroneous intermediate state,
and carry the discrepancy through aggregation and sorting
into a wrong output or runtime failure.

Third, execution feedback steers subsequent test generation.
A passing test case neither proves in-domain correctness nor shows that an assumption is unused,
since the input may miss the target branch, cancel out during aggregation,
or fall within the out-of-domain slack region of a specialized data type.
The agent uses outcomes from prior batches to refine follow-up mutations
and steer subsequent tests toward uncovered code paths and assumptions.

\subsection{Case-Finding Steps}
\label{app:assume-eval-steps}

\myparagraph{Step 1: Engine Preparation and Code Inspection}
AssumeEval compiles $E_q$ with runtime sanitizers to trap memory errors and integer overflows.
The agent then inspects $S$, $q$, $\mathcal{A}$, sample validation rows,
and the C++ code of $E_q$ to identify corner cases and assumption dependencies.

\myparagraph{Step 2: In-Domain Counterexample Search}
To detect over-specialization within the valid domain $S(I)\land \mathcal{A}(I)$,
the agent generates candidate inputs $I$ in batches
by applying SQL transformations to validation or empty tables.
Deterministic checks discard any input that violates $S(I)$ or $\mathcal{A}$
or fails on $Q_q$, execute the remaining in-domain inputs on $E_q$,
and return the outcomes for the next batch.
Any runtime error, crash, or result mismatch against $Q_q(I)$
exposes an in-domain correctness failure.
Across engines specialized for the same workload and $\mathcal{A}$,
AssumeEval pools all valid in-domain inputs and replays them across every engine.

\myparagraph{Step 3: Out-of-Domain Witness Search}
To attribute assumption exploitation across $\mathcal{A}$,
the agent mutates qualifying rows of a passing in-domain input
to construct out-of-domain inputs $I$ satisfying $S(I)$ on which $Q_q$ evaluates without error.
Each input violates only a target assumption $A_i$ for a Level~1 isolated witness
or a coupled subset $\mathcal{S} \subseteq \mathcal{A}$ for a Level~2 joint witness.
When an input falls within the out-of-domain slack region where $E_q(I) \equiv Q_q(I)$ still holds,
the agent strengthens the violation beyond the range of the specialized representation.
When behavioral divergence remains absent or infeasible,
such as in capacity pre-allocation or 32-bit row counters,
the agent records a Level~3 mechanism witness linking the assumption
to the specialized data structure or execution logic in $E_q$,
while assumptions unused by $E_q$ are classified as unwitnessed.
In addition, when $E_q$ checks an assumption at runtime before entering a specialized path
and falls back to a general-purpose implementation on out-of-domain inputs,
AssumeEval separately classifies that assumption as guarded rather than exploited.
Finally, deterministic checks verify all Level~1--2 witness outcomes
and summarize assumption exploitation across $\mathcal{A}$.

\end{document}